\documentclass[acmsmall,screen,nonacm]{acmart}
\AtBeginDocument{%
  }

\usepackage{graphicx}
\usepackage{array}
\usepackage{comment}
\usepackage{color,soul}
\usepackage{xcolor,colortbl}
\definecolor{lavender}{rgb}{0.9, 0.9, 0.98}
\usepackage{tabulary}
\usepackage{float}
\usepackage{multirow, multicol}
\usepackage{booktabs}
\usepackage{adjustbox}
\usepackage{lscape}
\usepackage{fancyhdr}
\usepackage{tabularx}
\usepackage{makecell}
\usepackage{ragged2e}
\usepackage{longtable}
\usepackage{ltablex}
\keepXColumns
\usepackage{rotating} 
\usepackage{pdflscape}
\usepackage{placeins}
\usepackage{microtype}
\usepackage{tablefootnote}
\usepackage{graphicx}
\usepackage{subcaption}
\usepackage{dblfloatfix} 

\begin{document}

\title{Federated Digital Twin Ecosystems: A Systematic Literature Review}



\author{Christian Vergara-Marcillo}
\orcid{0009-0008-2691-5491}
\affiliation{%
    \institution{Department of Computer Science and Engineering,  Southern University of Science and Technology}
    \city{Shenzhen}
    \country{China}
}
\affiliation{%
    \institution{School of Computer Science, University of Birmingham}
    \city{Birmingham}
    \country{UK}
}
\email{cxv220@student.bham.ac.uk}

\author{Rami Bahsoon}
\orcid{0000-0002-1139-5795}
\affiliation{%
    \institution{School of Computer Science, University of Birmingham}
  \city{Birmingham}
  \country{UK}
}
\email{r.bahsoon@bham.ac.uk}

\author{Nikos Tziritas}
\orcid{0000-0002-2091-2037}
\affiliation{%
    \institution{Department of Informatics and Telecommunications, University of Thessaly}
  \city{Lamia}
  \country{Greece} 
}
\email{nitzirt@uth.gr}

\author{Wendy Yánez-Pazmino}
\orcid{0000-0002-5057-3945} 
\affiliation{%
    \institution{School of Computer Science, University of Birmingham}
  \city{Birmingham}
  \country{UK}
}
\email{w.yanez@bham.ac.uk}

\author{Georgios Theodoropoulos}
\orcid{0000-0002-7448-5886}
\affiliation{%
    \institution{Research Institute for Trustworthy Autonomous Systems and Department of Computer Science and Engineering,  Southern University of Science and Technology}
  \city{Shenzhen}
  \country{China}
}
\email{theogeorgios@gmail.com}

\author{Nan Zhang}
\orcid{0000-0002-5728-0440}
\affiliation{%
    \institution{Department of Computer Science and Engineering, Southern University of Science and Technology}
  \city{Shenzhen}
  \country{China}
}
\email{zhangn3@sustech.edu.cn}

\renewcommand{\shortauthors}{Vergara-Marcillo et al.}
\begin{abstract}

As a cornerstone of digital transformation, Digital Twins (DTs) optimise processes and inform decision-making for physical assets through simulations, predictive algorithms, and data analytics. Although \textit{stand-alone} DTs have demonstrated clear benefits, realising their full potential requires expanding the vision from isolated systems to interconnected structures. However, existing integration efforts remain fragmented and domain-specific. The absence of a unified framework that synthesises these disparate approaches hinders the development of truly interoperable Federated Digital Twin Ecosystems. To address this gap, this paper presents a Systematic Literature Review (SLR) that synthesises findings from explicitly federated structures with related contributions from \textit{composite}, \textit{distributed}, and \textit{collaborative} DT ecosystems that often embody federation principles of autonomy, heterogeneity, and distribution. Drawing on System-of-Systems (SoS) engineering, the review examines principles, governance models, architectural design, and enabling technologies that underpin their development. Insights from Digital Platform Ecosystems are also considered to inform governance and collaborative strategies. Finally, the review identifies application domains where these systems are being developed and applied, as well as open challenges and research directions to guide the advancement of robust federated DT platform ecosystems.
\end{abstract}


\acmArticleType{Review}





\maketitle

\section{Introduction}
Over the past few years, Digital Twins (DTs) have played a crucial role in digital transformation, accelerated by the emergence of Industry 4.0. As dynamic virtual representations of physical assets throughout their lifecycle \cite{grieves2017digital}, DTs are positioned at the convergence of data-driven technologies, enabling real-time monitoring, predictive analytics, simulations, and learning models for decision- and policy-making \cite{tao2018digital}. Their rapid development has been promoted by advancements in the Internet of Things (IoT), Edge and Cloud Computing, high-speed networking, and Artificial Intelligence \cite{hu2021digital}. As a result, a substantial body of literature, including numerous surveys \cite{dt_ibm_syst, liu2022state}, dedicated books \cite{crespi2023digital, fitzgerald2024engineering}, and ongoing standardisation efforts \cite{hakiri2024comprehensive}, has expanded our understanding of Digital Twinning methodologies, underscoring their classification by abstraction level and sophistication, ranging from \textit{stand-alone} virtual representations to complex hierarchical and composite models \cite{jia2022simple}.  

DT applications now extend far beyond traditional industrial systems, yielding benefits through advanced services across multidisciplinary domains such as smart cities \cite{utku2023digital}, healthcare \cite{tang2024roadmap}, or smart agriculture \cite{purcell2023digital}. Furthermore, large-scale initiatives such as Destination Earth \cite{nativi2021digital} and the UK's National DT Programme (NDTP) \cite{dt_ndtp_cbb} are catalysing innovation and cooperation at scale, harnessing sophisticated platforms and high-performance computing. At the same time, market forecasts indicate that DTs will reach USD 110.1 billion by 2028 \cite{consortium_report}, emphasising their business impact, which can be evidenced in a growing set of commercial DT platforms, including Microsoft Azure DT \cite{microsoftDTs}, NVIDIA Omniverse \cite{dt_case_nvidia} or Amazon TwinMaker \cite{amazonDT}, which are gaining adoption. 

Nevertheless, stand-alone DTs remain limited in addressing large-scale, complex scenarios. These scenarios require a \textit{System-of-Systems} (SoS) perspective, where the integration of multiple autonomous, heterogeneous, and distributed DTs is necessary to enable cross-organisational collaboration and the utilisation of shared resources for collective optimisation \cite{kuruppuarachchi2023trusted}. \textbf{Federated Digital Twin Ecosystems} represent the highest level of integration, promising to unlock transformative capabilities by addressing the intricacies of real-world infrastructures \cite{bennett2023towards, marah2024re}. By interconnecting autonomous, heterogeneous DTs from distinct stakeholders \cite{10305745, 10.1145/3615979.3662152} across domains like smart cities \cite{utku2023digital}, vehicle networks \cite{gupta2023integration, gupta2025digital}, and precision medicine \cite{wu2025real}, federations enable advanced analytics, large-scale simulations, and system-wide optimisations essential for complex collective decision-making \cite{yu2024internet, jeong2022digital}. However, the landscape for collaborative DT ecosystems remains fragmented. Overlapping terms such as \textit{composite, collaborative, or hierarchical Digital Twins} persist. Clarifying this landscape is essential, as realising the full potential of federations depends on grounding their design in foundational principles from SoS engineering and \textit{Federation of Systems} (e.g., autonomy, heterogeneity, distribution), which remain critically understudied.

This fundamental gap is not addressed by existing surveys, which, while valuable, offer only partial perspectives. Reviews focusing on networking aspects, conceptualising \textit{DT Networks} \cite{wu2021digital, pan2025survey} or the \textit{Internet of DTs} \cite{wang2023survey, li2025federated}, have made key contributions to communication modes and decentralised DT ecosystems. However, they often extrapolate from stand-alone twins to build large-scale systems, emphasising cooperation and knowledge sharing across distributed networks but overlooking complex integration challenges posed by pre-existing \textit{autonomous} DTs. Similarly, surveys on Federated Learning that exploit distributed DT capabilities \cite{RAMU2022103663} focus narrowly on constructing collaborative machine learning models for privacy preservation, rather than on the systemic architectures and governance of the federation itself. While existing works acknowledged a SoS perspective \cite{olsson2023systems}, they often lack concrete architectural analysis and remain at an abstract level. 

Furthermore, beyond technical integration challenges, a crucial socio-technical success factor for federated DT ecosystems is the selection of appropriate governance models. As federations involve a dynamic cross-organisational network joining multiple stakeholders from academia, governments and industry \cite{bennett2023towards}, they demand robust governance to establish trust as a driver for cooperation based on shared objectives, while ensuring fairness and transparent decision-making  \cite{jeong2022digital, 10305745}. Governance, therefore, must account for well-defined data-sharing policies, standardised interfaces, and the clarification of the roles of all federated constituents. However, this essential aspect remains largely unaddressed in the current literature on DT ecosystems and federated approaches. 

To address these gaps, this paper conducts a Systematic Literature Review (SLR) of federated DT frameworks and related concepts from DT ecosystems. We include these associated approaches as they often embody core federation principles and address similar large-scale integration goals, thus providing critical insights for a unified framework. This review synthesises contributions across various stages of development, highlighting foundational principles and practical integration paradigms for governance models, architectural designs, enabling technologies, and real-world applications. By analysing the broad spectrum of both federated and non-federated approaches, this survey clarifies the DT ecosystem landscape and lays a foundation for advancing federated DT research. Our analysis is guided by a theoretical background in SoS engineering and complemented by insights from \textit{Digital Platform Ecosystems}, which are well-suited to inform future research on governance models for federated DT frameworks. Accordingly, our analysis is guided by the following five research questions, which were formulated and addressed using systematic methodologies \cite{kitchenham2013systematic, wohlin2014guidelines} to ensure a comprehensive study that informs the development of robust federated DT ecosystems.

\begin{itemize}
    \item \textbf{RQ1:} What fundamental characteristics, including governance models, define a federated DT ecosystem?
    \item \textbf{RQ2:} What software architectures and federation patterns enable federated DT integration?
    \item \textbf{RQ3:} What technologies support federated DT ecosystems?    
    \item \textbf{RQ4:} What applications and industries benefit from federated DTs?    
    \item \textbf{RQ5:} What challenges and research directions remain for constructing federated DT ecosystems?
\end{itemize}

This review is organised as follows: Section \ref{preliminaries} introduces the background of System-of-Systems (SoS) engineering, Federated systems, and Digital Platform Ecosystems, which are considered for studying federated DTs in this paper. Section \ref{methods} outlines the methodology adopted for this SLR. Sections \ref{rq1_fdt}–\ref{section:open_challenges_research} address the five proposed research questions, covering principles, characteristics, software architectures, integration mechanisms, enabling technologies, applications, challenges and research opportunities. Finally, Section \ref{conclusions} discusses the findings and concludes the paper, emphasising opportunities for designing and implementing federated DT ecosystems.

\section{Background}
\label{preliminaries}

This survey adopts a perspective grounded in System-of-Systems (SoS) engineering, focusing on Federation of Systems \cite{sage2001systems}. The body of SoS literature offers a rich source of definitions and classifications, suitable to address the engineering of complex ecosystems and contemporary technologies. Federation of Systems, as a distinct category of Collaborative SoS \cite{maier1998architecting}, has served as a foundational paradigm for engineering federated systems in computer science. Together, these concepts provide the essential theoretical lens and foundation for defining, analysing and constructing robust federated DT ecosystems, which is the focus of this review.

\subsection{System-of-Systems (SoS)}

Modern systems engineering involves designing and managing complex, interconnected systems that extend beyond traditional monolithic methods to achieve broader goals. This perspective requires seamless integration of human, organisational, and technological elements across the system lifecycle, requiring coordinated efforts to unify widely distributed systems. SoS engineering addresses the integration challenges of multiple independent systems. A widely accepted definition of an SoS, provided by Maier \cite{maier1998architecting}, is based on two fundamental aspects: \textbf{the managerial and operational independence} of its constituent systems \cite{lluch2019architecting}. This implies that the systems composing an SoS are, in general, under distinct management, have their own purposes, and can fulfil local objectives in isolation. While individual systems deliver functions within clear boundaries, an SoS focuses on integrating multiple systems, which, when combined, provide collaborative capabilities that exceed those of their constituents \cite{krygiel1999behind}. As a result, SoSs exhibit \textit{emergent} properties and \textit{evolve} according to the dynamics of their constituent systems \cite{maier1998architecting}.

In the context of Digital Twins, specialised frameworks have been developed to mirror entire SoSs, providing real-time operational views of complex, distributed systems \cite{dietz2020digital}. Examples include fleet-based platforms, Multi-Agent Systems (MAS) \cite{zhang2022knowledge}, and complex DTs \cite{jia2022simple}. While these approaches ease implementation and centralise management within an \textit{individual} DT, they face limitations when internal constituents are highly autonomous, heterogeneous, and distributed. A federated approach is required to address these constraints by extending SoS principles to support holistic, scalable collaboration, interoperability, and collective optimisation.

\subsection{Federated Systems}
\label{sub:federated_systems}

A Federated System, or Federation of Systems (FoS), is a type of Collaborative SoS \cite{maier1998architecting} characterised by minimal or no central authority, where constituents exhibit greater autonomy, heterogeneity and distribution, while collaborating to achieve broader ecosystemic objectives \cite{sage2001systems}. Federated systems originated in computer science in the 1980s to integrate heterogeneous databases and information systems \cite{sheth1990federated, heimbigner1985federated}. Their conceptualisation has been enriched by parallels with federalist political theory and organisational structures that emphasise distributed governance and local autonomy while fostering cross-organisational cooperation \cite{sage2001systems}. Contemporary federated architectures organise independent systems into loosely coupled structures that enable information exchange across distributed environments, while preserving local control \cite{lluch2019architecting, lee2020nist}. They often present a unified view to users, delivering high-level functionality and ecosystem-based services, supported by shared governance and interoperability mechanisms \cite{sheth1990federated}. Federated systems are defined by five fundamental properties \cite{sage2001systems}, which collectively drive the ecosystem dynamics:

\begin{itemize}
    \item \textit{Operational and managerial independence:} Constituent systems maintain greater autonomy and control over resources and decisions. They can join and leave the federation, driven by localised objectives \cite{lluch2019architecting, sheth1990federated}. 
    
    \item \textit{Heterogeneity:} Constituents often differ in architectures, platforms, and governance. Therefore, federated systems require well-defined interfaces and interoperability mechanisms to collaborate effectively \cite{krygiel1999behind, maier1998architecting}.

    \item \textit{Distribution:} Constituents are often dispersed across organisational and operational domains, managing distributed resources and informational technologies independently \cite{maier1998architecting}. 
    
    \item \textit{Emergent behaviour :} The federation enables higher-order capabilities and collective operations beyond those of any individual constituent. This federated behaviour stems from the contributions and interactions among independent systems \cite{sage2001systems}.
 
    \item \textit{Evolutionary development:} Unlike static monolithic designs, federated systems evolve dynamically. Their functionalities and composition change over time as constituents join, leave, or modify their contributions, and the system experiences continuous use, learning, and adaptation \cite{sage2001systems}. 
    
\end{itemize}

These principles have been evidenced across distinct domains of computer science, addressing diverse objectives through federated systems, as summarised in Table \ref{Table:federated_systems_overview}.

\begin{table}[ht]
\centering
\caption{Overview of characteristics identified in Federated Systems.}
\resizebox{\textwidth}{!}{ 
\begin{tabular}{@{} >{\centering\arraybackslash}m{2.2cm} 
                >{\centering\arraybackslash}m{2.6cm} 
                >{\centering\arraybackslash}m{2.7cm} 
                >{\centering\arraybackslash}m{2.6cm} 
                >{\centering\arraybackslash}m{2.3cm}  
                >{\centering\arraybackslash}m{2.0cm} 
                >{\centering\arraybackslash}m{3.6cm}@{}}

    \toprule
    \textbf{Federated System} & \textbf{Federation Objective} & \textbf{Constituent System Autonomy} & \textbf{Distributed Resources} & \textbf{Governance} & \textbf{Architecture} & \textbf{Constituent Systems Integration} \\ 
    \midrule
    
    \textbf{Federated Database Management}
    \cite{gu2024systematic}  & 
    Unified data access from diverse databases & 
    Each organisation retains autonomy over its database and data source  & 
    Data source distributed across diverse and possibly heterogeneous systems & 
    Data and system governance for coordination, design, and decision-making & 
    Predominantly Centralised & 
    Unified schema, mappings, and semantic technologies. Interfaces/Languages: ODBC, JDBC, SQL, SPARQL \\ \midrule
    
    \textbf{Federated Cloud} \par
    \cite{lee2020nist, assis2016survey}      & 
    Integrate multiple cloud providers and users to facilitate services and infrastructure & 
    Clouds are independent and have autonomy over their own resources offered as services & 
    Services and resources are distributed across different providers & 
    Policies and semantics required for the federation's lifecycle & 
    Centralised, P2P, Hierarchical, Hybrid & 
    A broker translates native APIs of the clouds for other components. Multi-cloud interoperability is often managed by transformation \\ \midrule
    
    \textbf{Federated Simulations}
    \cite{riley2004federated, kewley2008federated}  & 
    Enable large-scale parallel simulations using separate or partitioned models  & 
    Separate systems manage simulation models and computational resources & 
    Simulation models distributed across systems & 
    Governance through IEEE 1516-2010 standard and policies & 
    Distributed systems with communications via centralised RTI & 
    Distributed Interactive Simulation Protocol and High-Level Architecture (IEEE 1516-2010). FOM and RTI \\ \midrule
    
    \textbf{Federated Learning}
    \cite{lee2023decentralized, RAMU2022103663}     & 
    Collaborative ML training across distributed devices; sharing only parameters & 
    Constituents manage local data and training & 
    Data distributed across constituents & 
    Centralised, decentralised models & 
    Centralised, Decentralised, Hierarchical, Regional & 
    Parameter aggregation algorithms (e.g., FedAvg) and model update protocols (e.g., TensorFlow, gRPC )
    \\ \midrule

    \textbf{Federated Identity Management}
    \cite{badirova2023survey}     & 
    Unified authentication and authorisation (SSO). Identity, tokens, policies, sharing & 
    Identity Providers (IDPs) and Service Providers (SPs) manage identities and policies independently & 
    Authentication, trust, and policies distributed across IDPs and SPs & 
    Policy and role-based governance; IDPs manage roles and access & 
    Centralised, Decentralised, Broker-based & 
    SAML (XML), OAuth 2.0, OpenID Connect (OIDC), WS-Federation \\ 
 
    \bottomrule
\end{tabular}
}
\label{Table:federated_systems_overview}
\end{table}


\subsection{Digital Platform Ecosystems}

Digital platforms have been widely recognised as enablers of value co-creation, collaboration, and innovation, and have been studied by multidisciplinary research communities (e.g., information systems, economics, computer science) \cite{mukhopadhyay2019orchestration}. The literature offers two complementary lenses: an economic and a systems engineering perspective \cite{GAWER20141239}, the latter adopted by this SLR. From this technical view, a digital platform is defined as an extensible, software-driven codebase that provides core functionalities shared by interoperating modules and the interfaces through which they interact \cite{tiwana2010research}. This modularity manages complexity and enables specialised innovative labour \cite{GAWER20141239}, often through third-party software subsystems offered as application services \cite{de2018digital}. Building on this technical perspective, an \textit{ecosystemic} view examines how platform leaders coordinate with complementors comprising autonomous firms and individuals \cite{mukhopadhyay2019orchestration}. A digital platform is thus an evolving meta-organisation that requires governance mechanisms to balance control, attract autonomous actors to contribute, and extend the platform while maintaining its integrity \cite{COSTABILE2024100053}. Platforms are therefore socio-technical assemblages that encompass not only software and hardware but also the associated organisational processes for cooperation and value creation \cite{COSTABILE2024100053}. Consequently, the Digital Platform Ecosystems (DPE) literature offers robust and transferable insights for designing governance models \cite{mukhopadhyay2019orchestration, gorwa2019platform}, which are essential for structuring contemporary ecosystems that integrate autonomous, external contributions for value co-creation.

\section{Methods}
\label{methods}
\subsection{Planning}

Motivated by the research questions and adhering to systematic review guidelines \cite{kitchenham2013systematic, keele2007guidelines}, we established the scope and methodology through structured planning. The scope was refined through a preliminary, informal exploration, limiting our focus to federated and non-federated DT ecosystems, related frameworks, and enabling technologies. We prioritised peer-reviewed contributions from computer science databases and selected technical documents, which provided a general overview of the current research landscape.

\subsection{Search and Selection Strategy}

\begin{figure*}[t]
  \centering
  \begin{subfigure}[b]{0.45\textwidth}
    \centering
    \includegraphics[width=\linewidth]{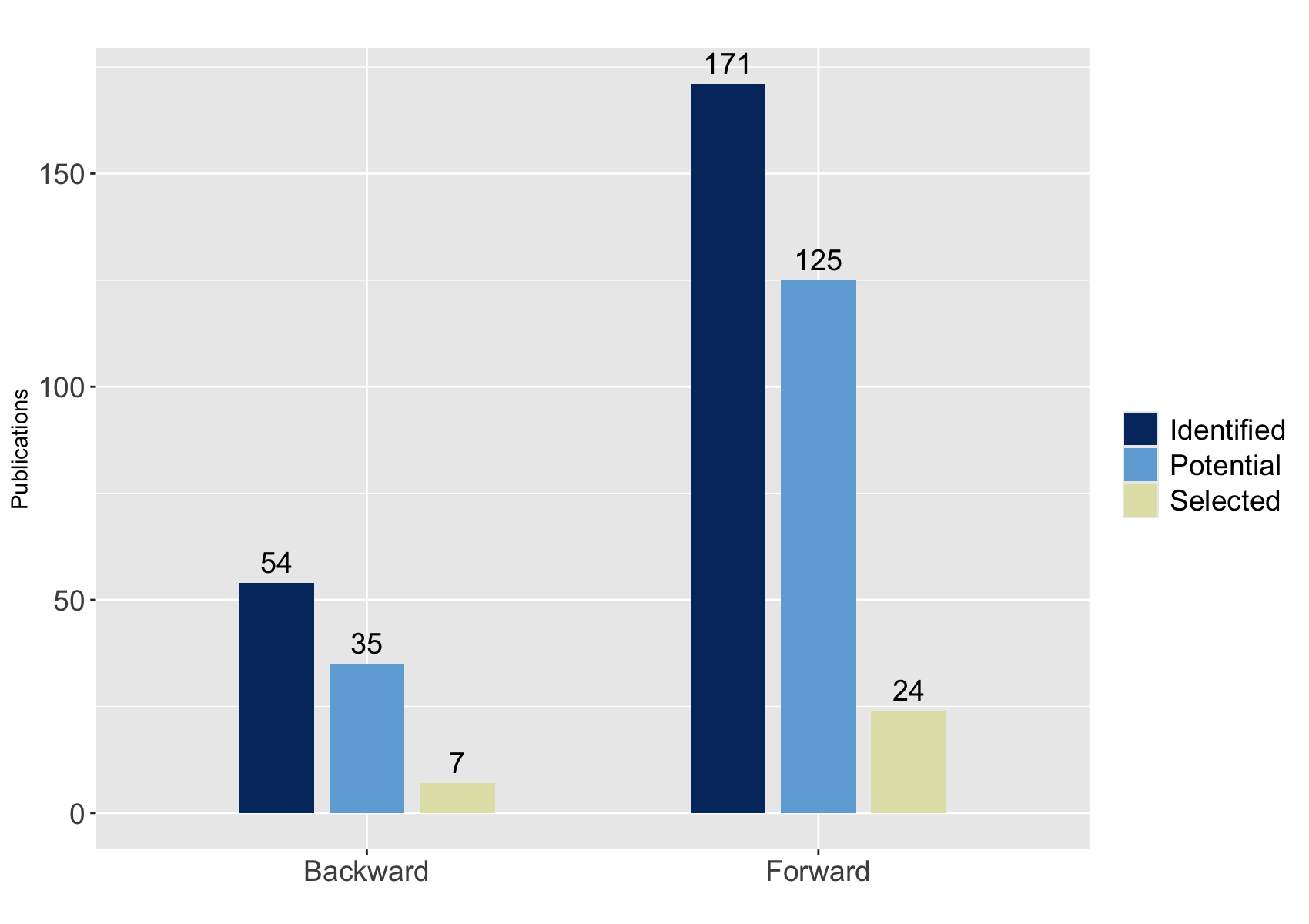}
    \caption{Manual search}
    \label{fig:manual_search}
  \end{subfigure} 
  \begin{subfigure}[b]{0.45\textwidth}
    \centering
    \includegraphics[width=\linewidth]{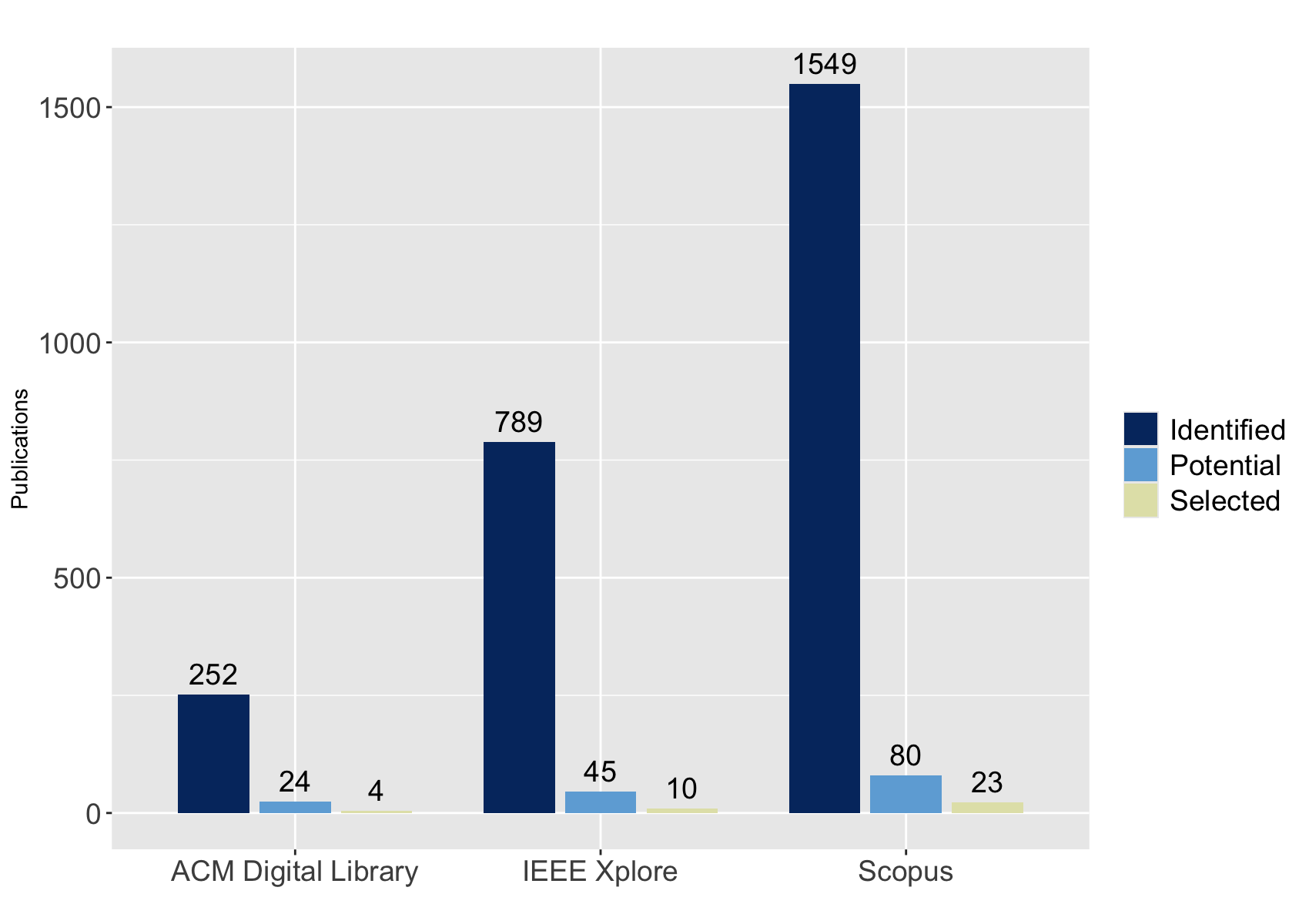}
    \caption{Automated search}
    \label{fig:automated_search}
  \end{subfigure}
 \caption{Overview of the search and selection strategy. \textbf{Identified} papers are initial candidates retrieved from manual snowballing (a) and automated database search (b). \textbf{Potential} publications considered are those based only on title and abstract screening. \textbf{Selected} papers are the final set included after an in-depth review to answer the research questions.} 
  \label{fig:search_selection}
\end{figure*}

The search strategy comprised two stages: a \textit{manual} search with snowballing to identify a pilot set of studies within our scope, and an \textit{automated} search of scientific databases. For both, we performed an initial filtering based on titles and abstracts, identifying a set of potential papers, which, after applying inclusion and exclusion criteria, a finer review, and duplicate removal, resulted in the final set of articles. The methodology is described below:

\begin{itemize}
    \item \textbf{Manual search:} Google Scholar\footnote{\url{https://scholar.google.com/}} was used to identify an initial \textit{pilot set} of \textbf{30} relevant articles. We then applied snowballing (backwards and forward) following Wohlin's guidelines \cite{wohlin2014guidelines}, resulting in \textbf{31} additional articles after a finer screening. 
    
    \item \textbf{Automated search:} An automated search was conducted to identify additional articles, ensuring the inclusion of publications that might have been overlooked during the manual search. We queried ACM Digital Library, IEEE Xplore, and Scopus. Search queries (Table \ref{Table_queries}) combined ``Digital Twins'' with ecosystem-related terms (``Federated'', ``Composite'', ``Interconnected'', etc.). The queries were refined to exclude publications focused on stand-alone DTs. Furthermore, since many publications were identified in the fields of Federated Learning and DTs, the ``learning'' term was excluded because those focused primarily on machine learning methodologies, rather than DT ecosystems, which are outside our scope. 

    \item \textbf{Inclusion and exclusion criteria:} \textit{Inclusion:} Full-text, peer-reviewed papers (conferences, journals, and book chapters) and selected technical documents written in English from 2019 to 2025, directly addressing DT ecosystems. \textit{Exclusion:} Preprints, short papers, comments, consulting reports, or thesis works. 

    \item \textbf{Final selection:} After merging results from both stages, removing duplicates, and conducting a final full-text review, the final set selected to answer the RQs comprised \textbf{98} papers (Fig. \ref{fig:search_selection}).
    
\end{itemize}

\begin{table}[h!]
\centering
\caption{Search queries and scientific computer science databases.}
\resizebox{0.85\textwidth}{!}{%
\begin{tabular}{@{}ll@{}}
\toprule
\textbf{Database} & \textbf{Search query} \\ \midrule
- ACM Digital Library \tablefootnote{\url{https://dl.acm.org/}} & \multirow{2}{*}{\begin{tabular}[c]{@{}l@{}} ( ``Federated'' OR ``Federation'' OR ``Ecosystem'' OR ``Composite'' OR ``Interconnected'') \\ AND ( ``Digital Twin'' OR ``Digital Twins'' ) AND NOT ( ``Learning'' ) \end{tabular}} \\
- IEEE Xplore \tablefootnote{\url{https://ieeexplore.ieee.org/Xplore/home.jsp}} & \\ \midrule
- Scopus \tablefootnote{\url{https://www.scopus.com/}} & \begin{tabular}[c]{@{}l@{}} \textbf{Advanced search:} \\ TITLE-ABS-KEY ( ( ( ``Federat*'' OR ``Ecosystem'' OR ``Composite'' OR ``Interconnect*'' ) \\ AND ( ``Digital Twin'' OR ``Digital Twins'' )) AND NOT ( ``Learn*'' ) ) \end{tabular} \\ \bottomrule
\end{tabular}%
}
\label{Table_queries}
\end{table}

\section{Defining Characteristics of Federated Digital Twin Ecosystems (RQ1)}
\label{rq1_fdt}

This survey examines both federated and non-federated DT ecosystems from two complementary perspectives: (i) the ecosystem level, focusing on objectives and enabling technologies for integration and orchestration, and (ii) the constituent level, addressing attributes and functionalities of individual DTs as building blocks. We first consider ecosystems integrating homogeneous and heterogeneous DTs, which, although not explicitly described as a \textit{federation}, often adopt its principles (to varying degrees). Contributions from open ecosystems are also analysed to extract transferable design decisions, such as composition within hierarchical structures or the use of semantic technologies within decentralised frameworks, which are relevant for complex federated DT Ecosystems. Our analysis also considered assessing the maturity of each contribution using the EU Technology Readiness Level (TRL) framework, following the methodology in \cite{pylianidis2021introducing}, grouping the EU TRL scale \cite{doi/10.2777/577767} into three levels. Level 1 for conceptual designs, Level 2 for working prototypes, and Level 3 for mature ecosystems in production, as detailed in Table \ref{Table_TRL}. Then each DT ecosystem framework was analysed across three complementary dimensions, serving as the structure for our findings in Table \ref{table:fdt_attributes}:

\begin{table}[h!]
\centering
\caption{The EU TRL grouped into three general levels.}
\resizebox{0.7\textwidth}{!}{%
\begin{tabular}{@{}cll@{}}
\toprule
\textbf{Level} & \textbf{Description} & \textbf{European Union Technology Readiness Level} \\ \midrule

1 & Concept & \begin{tabular}[c]{@{}l@{}} 
1. Basic principles observed \\ 
2. Technology concept formulated  
\end{tabular} \\ \midrule

2 & Prototype & \begin{tabular}[c]{@{}l@{}} 
3. Experimental proof of concept \\ 
4. Technology validated in lab \\ 
5. Technology validated in a relevant environment \\ 
6. Technology demonstrated in relevant environment   
\end{tabular} \\ \midrule

3 & Deployment & \begin{tabular}[c]{@{}l@{}} 
7. System prototype demonstration in operational environment \\ 
8. System complete and qualified \\ 
9. Actual system proven in operational environment 
\end{tabular} \\ 

\bottomrule
\end{tabular}%
}

\label{Table_TRL}
\end{table}

\begin{itemize}
    \item \textbf{Ecosystem characteristics:} Describing DT management (DTs Mgmt.) and identifying Distributed (DR) and Shared Resource (SR) alongside the governance models (Gov.), if mentioned.
    \item \textbf{Architectural design and integration:} Architectural styles, interaction patterns, inter-twin synchronisation (Sync.), interoperability, interfaces and data formats. If service-oriented architectures (SOA) are employed, this is indicated.
    \item \textbf{Platform implementation and maturity:} Standards or compliance frameworks, their application domains, and their assessed Technology Readiness Level (TRL).
\end{itemize}

Table \ref{table:fdt_attributes} consolidates these findings and captures key attributes for designing robust federated DT ecosystems. This synthesis draws on federation principles from SoS engineering (Section \ref{preliminaries}) and established software design methodologies (architectures, interoperability, interfaces, standards, etc.) for inter-DT integration.

\subsection{Digital Twin Ecosystems}

 The evolution of interconnected DTs has been explored through diverse frameworks (Table \ref{table:fdt_attributes}). Early contributions envisioned general SoS perspectives for cross-organisational DT cooperation \cite{hamzaoui2022social, olsson2023systems}. Hierarchical structures where higher-level DTs orchestrate subordinates for multi-level aggregation,  prediction and visualisation \cite{dietz2020digital, reiche2021digital, lu2020developing, lippi2023enabling}, particularly in manufacturing, smart cities, and emerging network infrastructures (e.g., 6G) \cite{lippi2023enabling,martinelli2024hierarchical,jia2025hierarchical}. This was extended by \textit{Composite DTs}, which integrate independent twins through containerization and distributed ledgers for modular cross-domain collaboration \cite{kuruppuarachchi2022architecture, kuruppuarachchi2023trusted, gil2023modeling, mahoro2023articulating}. Our review also identified general network-oriented frameworks, including the \textit{Digital Twin Networks} \cite{wu2021digital}, the \textit{Internet of Digital Twins} \cite{wang2023survey}, and the \textit{Web of Digital Twins} \cite{ricci2022web}. Drawing inspiration from the Internet and Web of Things, these frameworks foster decentralised, semantically interoperable ecosystems across a broad network of twins, envisioning AI, blockchain, and knowledge graphs as enablers for intelligent collaboration \cite{liu2025internet, shi2024towards, ricci2021pervasive, burattini2023ecosystem}.

Our review of these frameworks in Table \ref{table:fdt_attributes} confirms the landscape is fragmented, characterised by a plethora of overlapping terminology (e.g., Composite DTs or System of DTs) that describes the common goal of interconnecting diverse twins. Crucially, while these frameworks address technical heterogeneity, they often implicitly assume a single organisational boundary or a dominant central orchestrator, thereby overlooking the primary challenge of managerial independence. This terminological diversity, coupled with a significant maturity gap — the vast majority of these frameworks are conceptual or prototypes (TRL 1, 2) and lack deployed ecosystems (TRL 3) — highlights a critical challenge. The core difficulty lies in establishing a framework that can unify these concepts, leverage dispersed contributions, and effectively manage highly autonomous, cross-organisational DTs. This motivates the need for a formal foundation, which we suggest can be found in the principles of \textbf{federation} (Section \ref{preliminaries}). 

\subsection{Federated Digital Twin Ecosystems}
\label{fdt:federation_principles}

\textit{Federated Digital Twins} represent an advanced paradigm for interconnecting autonomous and heterogeneous DTs into a robust ecosystem \cite{jeong2022digital, saracco2023future}, which we ground in the principles of the Federation of Systems (FoS) \cite{sage2001systems, maier1998architecting}. This FoS approach (Section \ref{sub:federated_systems}) provides a robust foundation for consolidating diverse ecosystem contributions from Table \ref{table:fdt_attributes} and integrating contemporary techniques such as Federated Learning, while suggesting extended federated objectives (Detailed in Section \ref{fdt:modes_objectives}). Prominent initiatives, such as the Gemini Principles \cite{bolton2018gemini} and the UK's National Digital Twin Programme \cite{dt_ndtp_cbb}, emphasise how federations rely on governance, interoperability, and secure data exchange for policy and decision-making at scale \cite{council_lamb_2022_what, kendall_2021, bennett2023towards}. 

At their core, federated DTs interconnect autonomous DTs using diverse architectures (e.g., hierarchical or peer-to-peer) \cite{10305745, yu2024internet, marah2024re} and software methodologies (e.g., model-driven or agent-based modelling) \cite{bucaioni2025multi, 10.1145/3615979.3662152}. They leverage IoT, edge, and cloud infrastructures for low-latency, reliable communications \cite{fonseca2024exploring, calisesi2024federated}. Furthermore, they support advanced collaborative capabilities, such as AI-based and distributed simulations (e.g., via HLA or FMI), for anomaly detection, decentralised decision-making, and multi-fidelity modelling \cite{RAMU2022103663, li2021supporting, longo2022distributed, li2025federated}. Demonstrated across manufacturing, healthcare and vehicular networks \cite{vangala2025secure, edith_project, fonseca2024exploring}, federated DTs provide a cohesive paradigm for cross-domain coordination, resource sharing, and collective decision-making in dynamic environments \cite{marah2024re, yu2024internet}.


\newcolumntype{P}[1]{>{\raggedright\arraybackslash}p{#1\linewidth}}
\begin{landscape}
\scriptsize
\setlength{\tabcolsep}{2pt}
\renewcommand\cellalign{l}
\renewcommand\theadalign{l}

\begin{longtable}{%
P{.08}  
P{.104} 
P{.080} 
P{.06}  
P{.07}  
P{.07}  
P{.10} 
P{.075} 
P{.06} 
P{.06}  
P{.06}  
}
\caption{Surveyed frameworks for Digital Twin Ecosystems.
\label{table:fdt_attributes}}\\

\toprule
\multicolumn{4}{c}{\textbf{Ecosystem characteristics}} &
\multicolumn{4}{c}{\textbf{Architectural design and integration}} &
\multicolumn{3}{c}{\textbf{Platform implementation and maturity}} \\
\cmidrule(l{0pt}r{4pt}){1-4}\cmidrule(l{4pt}r{4pt}){5-8}\cmidrule(l{4pt}r{0pt}){9-11}
\makecell[l]{\textbf{Framework}} &
\makecell[l]{\textbf{DTs Mgmt.}} &
\makecell[l]{\textbf{Resources}} &
\makecell[l]{\textbf{Gov.}} &
\makecell[l]{\textbf{Arch. style}} &
\makecell[l]{\textbf{Sync.}} &
\makecell[l]{\textbf{Interoperability}\\\textbf{(incl. interaction)}} &
\makecell[l]{\textbf{Interfaces \&}\\\textbf{Data formats}} &
\makecell[l]{\textbf{Standards}} &
\makecell[l]{\textbf{Domain}} &
\makecell[l]{\textbf{Development}\\\textbf{(TRL)}} \\
\midrule

\endfirsthead

\toprule
\multicolumn{4}{c}{\textbf{Ecosystem characteristics}} &
\multicolumn{4}{c}{\textbf{Architectural design and integration}} &
\multicolumn{3}{c}{\textbf{Platform implementation and maturity}} \\
\cmidrule(l{0pt}r{4pt}){1-4}\cmidrule(l{4pt}r{4pt}){5-8}\cmidrule(l{4pt}r{0pt}){9-11}
\makecell[l]{\textbf{Framework}} &
\makecell[l]{\textbf{DTs Mgmt.}} &
\makecell[l]{\textbf{Resources}} &
\makecell[l]{\textbf{Gov.}} &
\makecell[l]{\textbf{Arch. style}} &
\makecell[l]{\textbf{Sync.}} &
\makecell[l]{\textbf{Interoperability}\\\textbf{(incl. interaction)}} &
\makecell[l]{\textbf{Interfaces \&}\\\textbf{Data formats}} &
\makecell[l]{\textbf{Standards}} &
\makecell[l]{\textbf{Domain}} &
\makecell[l]{\textbf{Development}\\\textbf{(TRL)}} \\
\midrule
\endhead

\multicolumn{11}{r}{\emph{Continued on next page}}\\ 

\bottomrule
\endfoot

\bottomrule
\endlastfoot


\textbf{Collaborative DTs} \cite{adu2023collaborative} &
Autonomous DTs (Energy). Local decisions, cooperation &
\textbf{DR:} and \textbf{SR}: Data, preferences, decision-making &
Decentralized &
Decentralized; multi-layered &
\textemdash{} &
Functional data-level interoperability &
Shared collaboration layer &
\textemdash{} &
Energy &
Prototype \\
\midrule

\textbf{Composite DTs} \cite{kuruppuarachchi2023trusted} &
Self-contained DTs in a shared collaborative ecosystem &
\textbf{DR:} and \textbf{SR}: operational data. &
Centralised; decentralized; hybrid &
Centralised, Decentralised, multi-tiered, modular &
\textemdash{} &
Syntactic; Semantic (RDF) \emph{Interaction:} Publish–Subscribe. &
DT connector interfacing the CDT network &
ISO 23247-1:2021; GDPR; IIoT &
Manufacturing &
Concept \\
\midrule

\textbf{Distributed DTs (Simulations)} \cite{longo2022distributed} &
Independent DTs manage independent simulations &
\textbf{DR:} computing resources. \textbf{SR:} sim. outputs &
\textemdash{} &
Hierarchical; multi-tiered modular &
HLA synchronisation services &
Simulation outputs are exchanged via HLA services. &
\textemdash{} &
IEEE 1516 High-Level Architecture &
Unmanned Underwater Vehicle &
Prototype \\
\midrule

\textbf{Distributed DTs (Op. data)} \cite{aziz2023distributed} &
DTs as proxies; purpose-oriented composition &
\textbf{DR} and \textbf{SR:} Operational data. &
\textemdash{} &
Orchestrated; service-oriented &
\textemdash{} &
Syntactic; \emph{Interaction:} Request–Response; Publish–Subscribe. &
RESTful APIs; MQTT. JSON-based data. &
RAMI 4.0; OPC-UA; Modbus; MQTT; AAS &
Industrial IoT &
Prototype \\
\midrule

\textbf{DT of a System (city-level)} \cite{lu2020developing} &
Independent sub-DTs form composite systems for cities &
\textbf{DR}: operational data and information. \textbf{SR}: functionalities &
\textemdash{} &
Hierarchical. SOA. Multi-tiered, modular  &
\textemdash{} &
Syntactic and IFC-based Semantics for BIM; \emph{Interaction:} Request–Response. &
RESTful APIs (to cloud). CSV files. &
IFC; RESTful APIs; Building Information Models &
Built Environment &
Prototype \\
\midrule

\textbf{Federated DTs} \cite{calisesi2024federated} &
Operationally independent Edge DTs; decouple complex functionalities &
\textbf{DR:} Data, information, decision-making \textbf{SR:} Real-time state &
\textemdash{} &
Federated architecture with centralised controllers. &
Edge DTs exchange messages; replicated in the cloud. &
Syntactic; \emph{Interaction:} Request–Response; Publish–Subscribe. &
AMQP and TSL (internal agents); MQTT; RESTful APIs. DF: JSON-based. &
SIoV; ETSI/ISO ITS. &
Connected vehicles &
Prototype \\
\midrule

\textbf{Federated DTs} \cite{taheri2024dytwin} &
Multiple datacenters and their DTs operate autonomously for anomaly detection &
\textbf{DR}: local raw data; local models; operational control. &
\textemdash{} &
Federated with a global AI system; modular, multi-level. &
The Management module synchronises predictions across DTs. &
\textemdash{} &
\textemdash{} &
\textemdash{} &
Datacenters &
Prototype \\
\midrule

\textbf{Federated DTs} \cite{marah2024re} &
A re-engineering approach for integrating multiple autonomous DTs within a federated structure &
\textbf{DR} and \textbf{SR:} data and events; life-cycle stages; system abstractions &
\textemdash{} &
Vertical, Horizontal, Hybrid. &
\textemdash{} &
Syntactic; semantic via knowledge graphs and ontologies & 
\textemdash{} &
ISO 23247-1:2021; ISO IEC AWI 30188; ISO IEC JTC 1/SC 41 (IoT/DT) &
Warehousing &
Concept \\
\midrule

\textbf{Federated DTs (MATISSE)} \cite{bucaioni2025multi}&
Independent DTs; Model-driven engineering focus. &
\textbf{DR:} runtime, physical/process datasets. \textbf{SR:} model-based information. &
Federated &
Partially centralised via DT mega-model. Layered; SOA &
Through mega-model and views. &
Shared views and DT mega-model. &
Horizontal interfaces between DMs; vertical between DMs and DSs. &
UML; SysML; FMI &
Industrial systems &
Concept \\
\midrule

\textbf{Hierarchical DTs} \cite{lippi2023enabling, martinelli2024hierarchical} &
Independent DTs aggregated into composite (CDT) structures for industry  &
\textbf{DR} and \textbf{SR:} operational data. &
\textemdash{} &
Hierarchical. Multi-layered. &
Lower levels synchronised with upper levels via aggregation. &
Syntactic \emph{Interaction:} Request–Response Publish–Subscribe. &
MQTT; Modbus. &
\textemdash{} &
Smart manufacturing &
Prototype \\
\midrule

\textbf{Internet of DTs }\cite{wang2023survey} &
Network for decentralised P2P DTs; collaborative missions. &
\textbf{DR} and \textbf{SR:} Physical system data and knowledge. &
Decentralised, peer-to-peer; blockchain-enabled. &
Decentralised P2P. P: Layered &
\textemdash{} &
Semantic: Shared knowledge base; \emph{Interaction:} Publish–Subscribe. &
\textemdash{} &
\textemdash{} &
Vehicles; Drones &
Concept \\
\midrule

\textbf{Internet of FDTs} \cite{yu2024internet} &
Operational, independent DTs relying on hierarchical orchestrations. &
\textbf{DR:} Real-time data and knowledge. \textbf{SR:} Real-time data; AI insights. &
Federated; Decentralized; Hybrid; &
Vertical: hierarchical. Horizontal: same-level DTs. Layered. &
\textemdash{} &
Syntactic; Semantic \emph{Interactions:} horizontal and vertical &
Middleware coordinates data formats and protocols. &
\textemdash{} &
Urban mobility; Society 5.0 &
Prototype \\
\midrule

\textbf{Middleware for DTs} \cite{bellavista2024entanglement, bellavista2023measuring} &
Entanglement-aware middleware orchestrating independent DT deployment &
\textbf{DR:} DT state \textbf{ SR:} DT state, commands, configurations, contextual data &
\textemdash{} &
Centralised orchestrator. P: microservices-based modular. &
Via hierarchical composite DT structure; &
Syntactic via middleware; \emph{Interaction:} Request–Response; event-driven. &
RESTful APIs; MQTT. DF: JSON-based data. &
PURDUE model; RAMI 4.0; IIA &
Industrial systems &
Prototype \\
\midrule

\textbf{National Digital Twin Programme} \cite{bolton2018gemini, dt_ndtp_cbb, council_lamb_2022_how, council_lamb_2022_what, kendall_2021} &
Independent DTs operated by multiple organisations federated &
\textbf{DR} and \textbf{SR:} Generalized as datasets; information; knowledge &
Hybrid multi-level centrally coordinated. &
Centralised, Federated, Distributed. Layered. &
Discovery, service publication; event-driven exchange. &
Syntactic; Semantic; \emph{Interaction:} Request–Response; Publish–Subscribe. &
Information Management Framework; microservices; RDF. &
ISO 15926; OWL; RDF &
Built environment; Smart cities &
Concept/Prototype \\
\midrule

\textbf{System of DTs} \cite{human2023design} &
Independent DT-enabled services; ecosystem-level services. &
\textbf{DR} and \textbf{SR:} operational data. &
\textemdash{} &
Hierarchical; service-oriented. Modular. &
\textemdash{} &
Syntactic \emph{Interaction:} Publish–Subscribe or Request–Response. &
Custom interfaces: JSON for sensing and actuation. &
\textemdash{} &
Renewable energy; Smart city &
Concept \\
\midrule

\textbf{Web of DTs }\cite{ricci2022web} &
Self-contained DTs exposing APIs for query and tracking. &
\textbf{DR:} Operational state. \textbf{SR:} Distributed knowledge graph. &
\textemdash{} &
Decentralised; SOA; Layered, modular. &
Inter-DT events via semantic links. &
Semantic knowledge graph; \emph{Interaction:} Query and tracking (subscriptions). &
Platform digital interfaces, data as RDF for the Knowledge graph. &
Web of Things; RDF; OWL; FHIR. &
Healthcare; Smart cities &
Prototype \\

\end{longtable}
\end{landscape}

What unifies these diverse federated applications is their strong alignment with the FoS principles (Section \ref{preliminaries}). The analysis of federated DTs from Table \ref{table:fdt_attributes} confirms this perspective: these ecosystems exhibit greater constituent autonomy than traditional DT ecosystems. This core focus on \textit{operational and managerial independence}, in which different stakeholders develop constituent DTs that can operate autonomously regardless of their participation in the federation, retaining local sovereignty over their data and operations, is a key aspect of this paradigm. Therefore, this allows complexity decomposition while harnessing distributed resources and computational capabilities across independent twins. 
Consequently, the five core FoS principles (from Section \ref{preliminaries}) are suitable for characterising federated DTs and distinguishing them from other ecosystem approaches. 

Fundamentally, these systems operationalise these principles, which can be translated into concrete implications for DT ecosystems, described as follows:

\begin{itemize}
    \item \textbf{Operational and managerial independence:} DTs retain data, modelling, and operational \textit{autonomy}, with distinct stakeholders managing them (independent ownership). They interoperate across organisational boundaries, while contributing to collective functionalities \cite{borth2019digital}. This guarantees that local DTs can provide curated data for services and aggregation in global systems, often modelling \textit{Composite DTs} \cite{marah2024re, cavalcante2025exploring}. 

    \item \textbf{Heterogeneity:} A defining characteristic, heterogeneity arises from diverse models, functionalities and technical components (e.g., hardware, software, protocols and data formats) \cite{picone2023flexible}, especially in cross-domain environments. While this diversity poses data fragmentation and Big Data challenges, it also enables richer collaborative analytics \cite{lu2020developing}. Heterogeneity, thus, demands suitable architectures, semantic technologies, and standardised interfaces that integrate distributed DTs \cite{ricci2022web}.  
    
    \item \textbf{Distribution:} Federated DTs integrate resources across geographically dispersed assets, where data, models, and knowledge are distributed among independent twins. This supports many-to-many interactions, real-time collaboration, and decentralised decision-making \cite{reiche2021digital, wang2023survey}, often using service-oriented architectures \cite{human2023design} in domains such as transport \cite{khan2023federated, calisesi2024federated} and manufacturing \cite{bucaioni2025multi,vangala2025secure}.

    \item \textbf{Emergent behaviour:} Federating autonomous DTs generates high-order functionalities beyond stand-alone systems, enabling cross-domain and multi-stakeholder collaboration for value co-creation. Examples can be found in \textit{distributed simulations} that decompose complex models across multiple DTs \cite{longo2022distributed}, or in smart cities that integrate transport and healthcare to enhance collective efficiency while preserving local autonomy \cite{utku2023digital, yu2024internet}. 

    \item \textbf{Evolutionary development:} Unlike monolithic systems, federated DTs evolve dynamically with their constituent twins, shaped by technology, policies, and stakeholder needs. This is supported by \textit{modularity} and \textit{vendor independence}, which stimulate competitiveness and co-evolution, manifesting as the flexibility for dynamic creation or disposal of virtual entities \cite{bellavista2024entanglement, ricci2022web, bucaioni2025multi}. This evolutionary flexibility, however, requires robust governance to properly manage the ecosystem operations and lifecycle \cite{nativi2021digital}. 

\end{itemize}

\begin{figure}[h!]
  \centering
  \includegraphics[width=1\columnwidth]{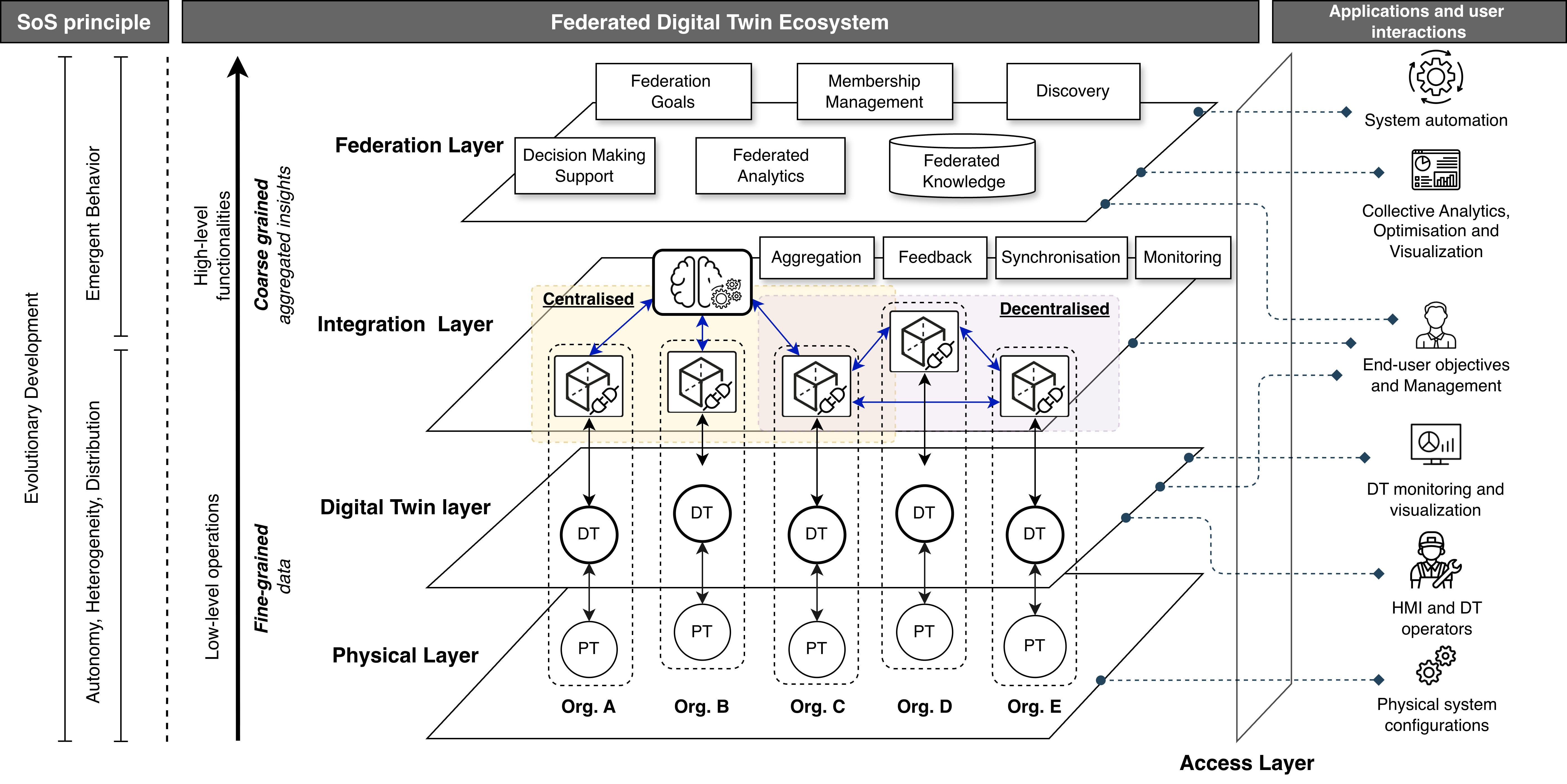} 
  \caption{High-level abstract Federated DT Ecosystem, multi-layer modular architecture, illustrating the SoS principles across layers and two federation styles: Centralised \textit{coordination} (vertical) and Decentralised (Peer-to-Peer) \textit{associations} (horizontal), adapted from \cite{yu2024internet, marah2024re, 10305745}.}
  \label{fig:high_level_federation}
\end{figure}

The Federated DT Ecosystem, therefore, can be modelled at an abstract level (Fig. \ref{fig:high_level_federation}) as a multi-layer, modular approach that leverages two distinct federation patterns: vertical interactions for centralised \textit{coordination}, and horizontal P2P interactions that foster \textit{associations}. A key distinction between traditional DT Ecosystems and federated DTs lies in how the ecosystem enables autonomy and independence of its heterogeneous constituents, facilitating cross-domain, multi-stakeholder cooperation \cite{10305745}. However, this approach often involves inherent challenges related to standardised communication, policy enforcement, and adherence guidelines for the federation, which integration services, adapters, or connectors \cite{kuruppuarachchi2022architecture, giulianelli2024engineering} can frequently address.

\subsection{Federation Modes Based on Scope and Objectives}
\label{fdt:modes_objectives}

An essential design concern in any federated system is defining \textit{what} resources are shared among its constituents. This aspect, encompassing raw or processed data, models, and services operating on local data, as well as computational capacity for simulations, analytics, or decision-making and policy development, is fundamental. It enables the ecosystem to perform high-order functions while maintaining local autonomy within its constituents. These decisions directly impact the required architectural style, governance model, interoperability mechanisms, and technology stacks \cite{yu2024internet, marah2024re}. Accordingly, federation modes are determined by their scope —\textit{what} each DT retains/exposes —and \textit{why}, driven by federation objectives. These modes are not mutually exclusive and can be combined into hybrid configurations to meet specific federation goals. Table \ref{tab:fdt_modes} summarises the identified modes and their corresponding ecosystem objectives.

\begin{table}[h!]
\centering
\caption{Federation modes of Digital Twins based on their scope and objectives.}
\resizebox{\textwidth}{!}{%
\begin{tabular}{@{}lll@{}}
\toprule
\textbf{Mode} & \textbf{Description} & \textbf{Objective} \\ 
\midrule

\textbf{Operational Data} & 
\begin{tabular}[t]{@{}p{10cm}@{}} The most fundamental federation mode leverages distributed multi-source data across connected DTs, which collect and process data from their physical counterparts. Selected information is then exposed (typically through services or interfaces) for aggregation by external DTs, systems, or applications, enabling advanced ecosystem-wide data analytics and predictive modelling \cite{marah2024re}. \end{tabular} & 
\begin{tabular}[t]{@{}p{5cm}@{}}Data visualisation \\ Predictive maintenance \cite{lu2020developing, calisesi2024federated}\end{tabular} \\ 
\midrule

\textbf{Simulation Models} & 
\begin{tabular}[t]{@{}p{10cm}@{}}Supports complex SoS composite \textit{what-if} experimentation by decomposing large simulation models into manageable submodels. These submodels are executed in parallel by independent DTs. Federated and Co-simulation standards (e.g., HLA \cite{5553440} or FMI \cite{fmi_cosim}) provide model-level interfaces for simulation interoperability to integrate heterogeneous DTs, enabling complex, risk-free, and cost-effective experimentation, fostering models' reusability. \end{tabular} & 
\begin{tabular}[t]{@{}p{5cm}@{}}Federated simulations \cite{song2019ieee, longo2022distributed} \\ Co-simulations \cite{li2021supporting}\end{tabular} \\ 
\midrule

\textbf{Decision-Making} & 
\begin{tabular}[t]{@{}p{10cm}@{}}DTs equipped with autonomous or semi-autonomous capabilities (e.g., through human-in-the-loop) use sensed (or simulated) localised data analytics from their environment to reason and act to achieve local goals \cite{mariani2024agents}. Consequently, the federation operates as a Multi-Agent System (MAS) where DTs interact through cooperation or negotiation. This approach enables distributed coordination strategies to solve complex ecosystem problems.\end{tabular} & 
\begin{tabular}[t]{@{}p{5cm}@{}}Collaborative decision-making \cite{mariani2024agents} \\ Simulation models and agents for cooperative decisions \cite{adu2023collaborative} \\ Crop simulations and agents, connectionist-inspired modelling \cite{10.1007/978-3-031-97632-2_5}\end{tabular} \\ 
\midrule

\textbf{Collaborative Learning} & 
\begin{tabular}[t]{@{}p{10cm}@{}}This mode leverages Federated Learning (FL) \cite{kairouz2021advances} to train global machine learning models across multiple DTs. The key aspect is that training is conducted locally on each DT, and only model updates are exchanged centrally (e.g., to a server) or decentralised (e.g., via gossip protocols). This process collaboratively builds a powerful global model while preserving data privacy and autonomy, fostering inter-twin collaboration for knowledge collaboration under privacy constraints.\end{tabular} & 
\begin{tabular}[t]{@{}p{5cm}@{}} Hierarchical, collaborative ML for vehicle networks \cite{gupta2023integration} \\ Anomaly detection for smart agriculture applications \cite{praharaj2023hierarchical} \\ Collaborative ML for precision medicine \cite{lombardo2022digital, wu2025real} \\ Online control and optimization \cite{li2025federated}\end{tabular} \\ 
\bottomrule
\end{tabular}%
}
\label{tab:fdt_modes}
\end{table}

\subsection{Governance Models for Federated DTs}

\begin{figure*}[h!]
  \centering

  \begin{subfigure}[b]{0.24\textwidth}
    \centering
    \includegraphics[width=\linewidth]{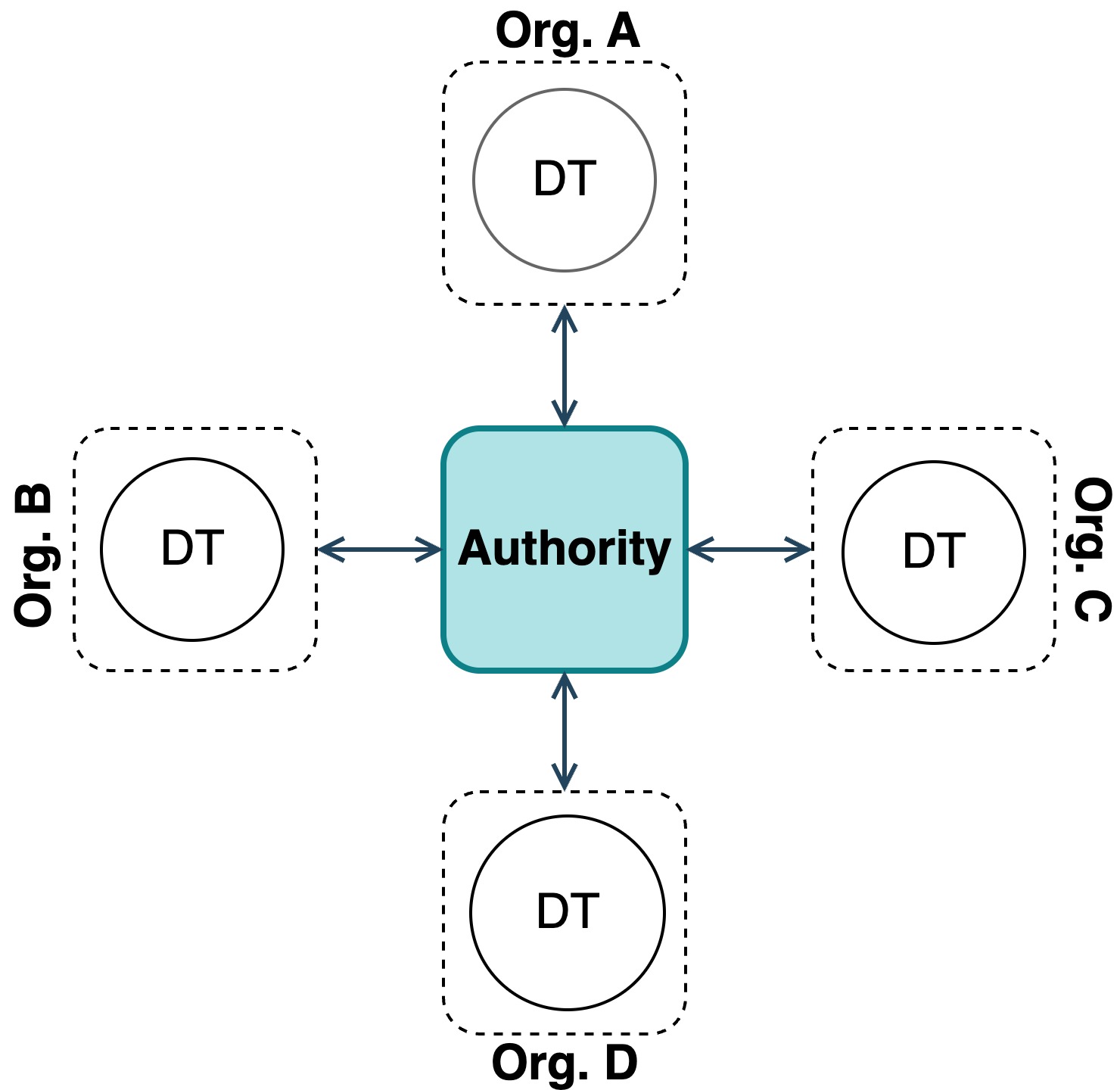}
    \caption{Centralised}
    \label{fig:centralised_governance}
  \end{subfigure}\hfill
  \begin{subfigure}[b]{0.24\textwidth}
    \centering
    \includegraphics[width=\linewidth]{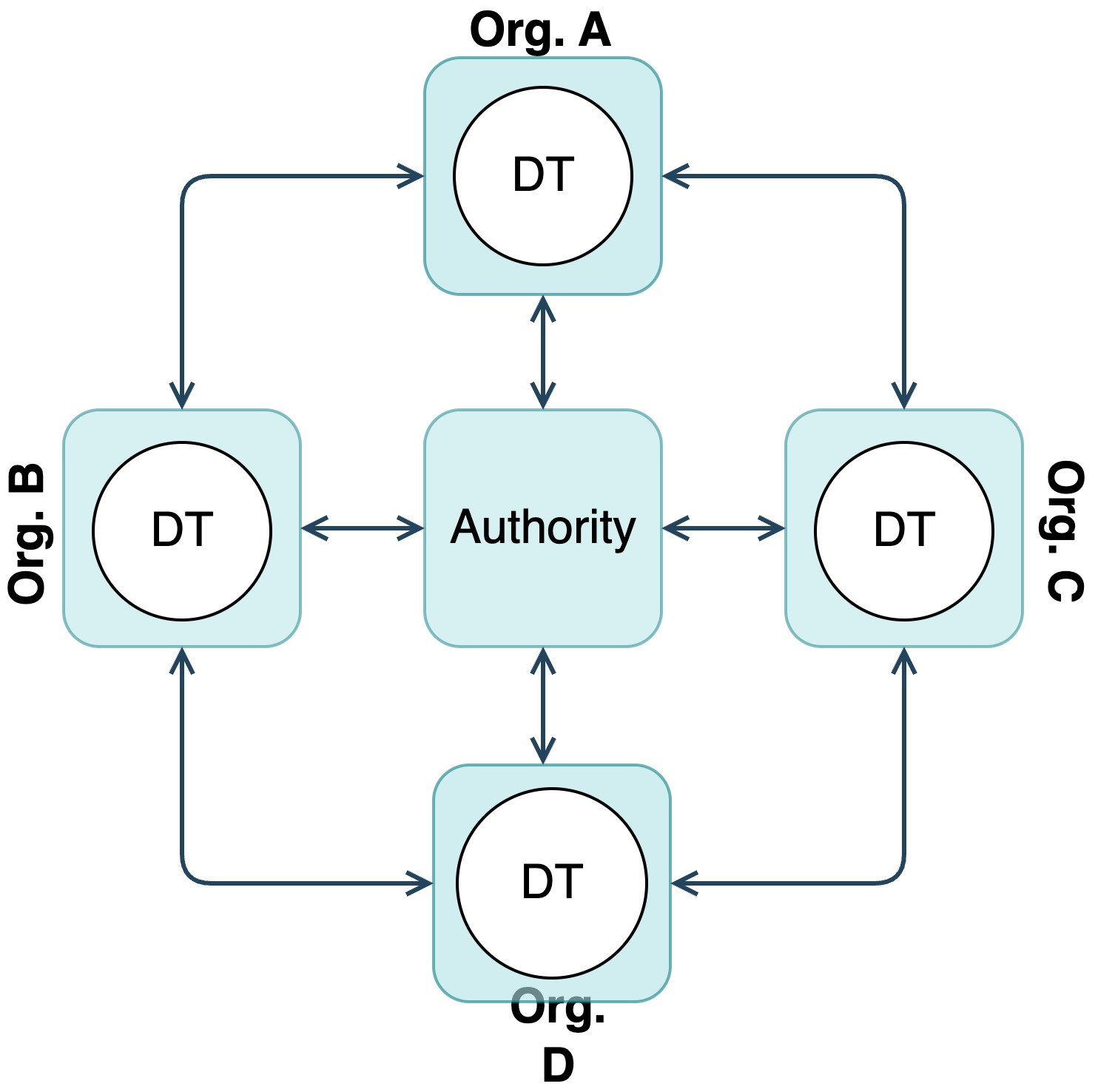}
    \caption{Representative}
    \label{fig:federated_governance}
  \end{subfigure}\hfill
  \begin{subfigure}[b]{0.24\textwidth}
    \centering
    \includegraphics[width=\linewidth]{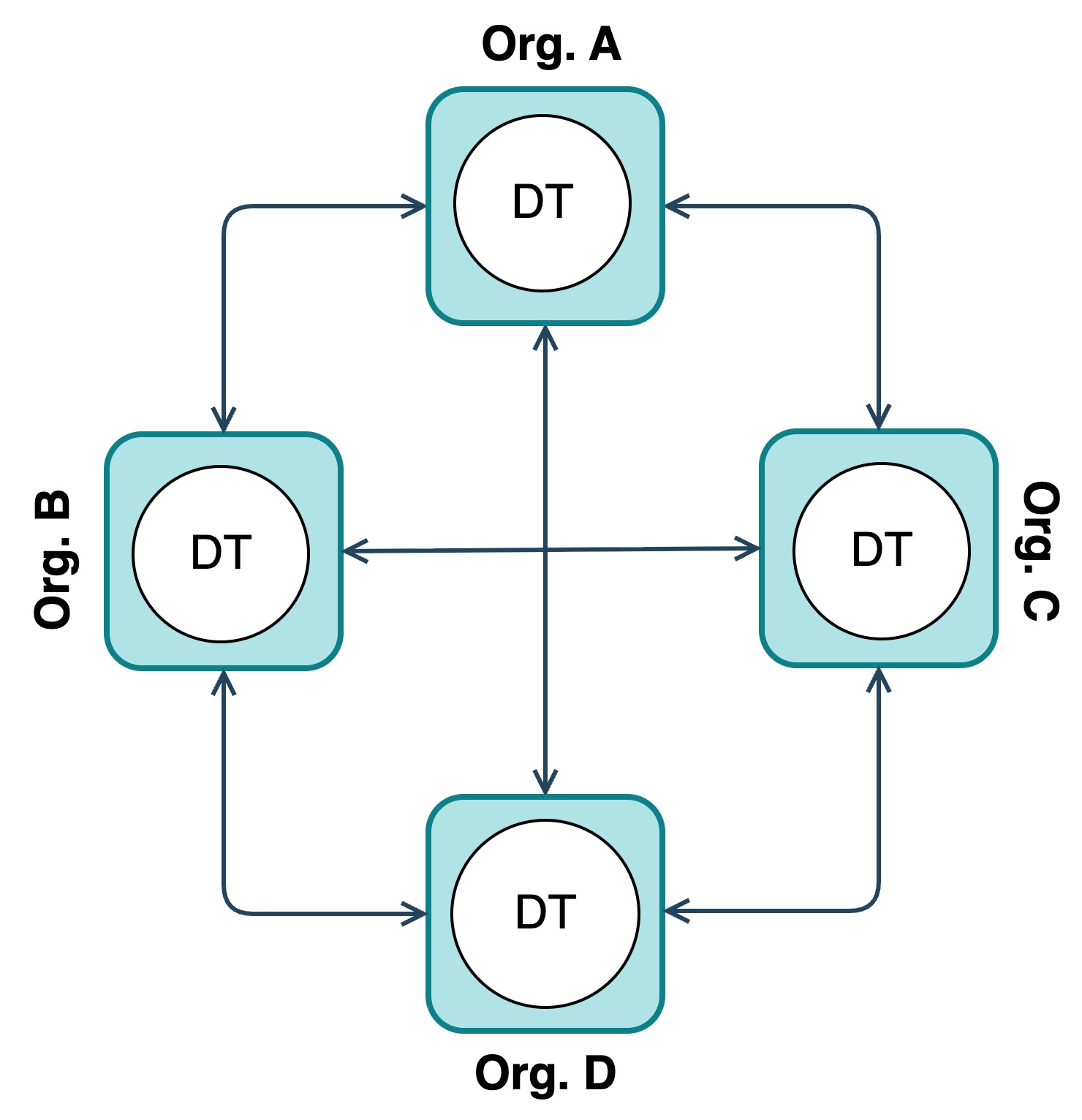}
    \caption{Decentralised}
    \label{fig:decentralised_governance}
  \end{subfigure}\hfill
  \begin{subfigure}[b]{0.24\textwidth}
    \centering
    \includegraphics[width=\linewidth]{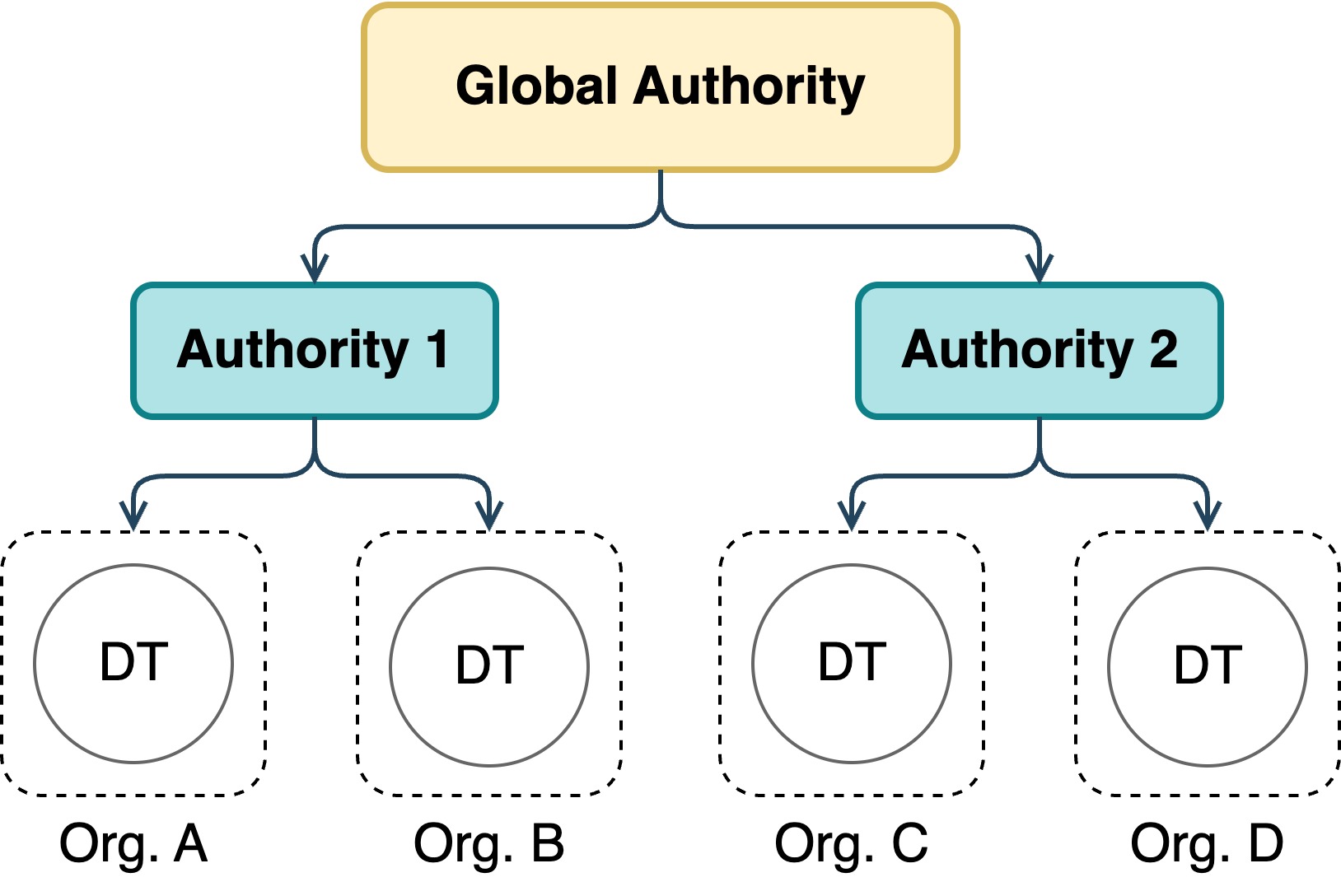}
    \caption{(Hybrid) Multi-tiered}
    \label{fig:hybrid_governance}
  \end{subfigure}

  \caption{Governance models applicable to Federated DT ecosystems.}
  \label{fig:governance_models}
\end{figure*}

As a dynamic, multi-stakeholder ecosystem involving government, industry, and academia, materialised as digital platforms, federated DTs require explicit governance to regulate autonomy, interoperability and accountability \cite{council_lamb_2022_what, damjanovic2020governance, bennett2023towards}. Effective governance builds trust by aligning constituents through transparent decision-making and shared interests \cite{tiwana2010research, hetherington2020pathway, gorwa2019platform}. \textbf{Data governance} is foundational for managing data access, ownership, and interoperability \cite{moretti2023federated, kogut2025digital}, while addressing access rights, encryption, and exchange protocols that foster trust during inter-twin communications \cite{kuruppuarachchi2023trusted}. Governance models must also evolve with regulations and technology, enabling innovation and commercialisation through data regulations supported by modern technologies, ensuring robustness and resilience \cite{van2023interconnected, conde2023collaboration, kogut2025digital}. This SLR identified four main models:

\begin{itemize}
    \item \textbf{Centralised:} A single authority controls infrastructure, participation and decision-making. This model requires constituents’ trust in a dominant organisation, which ensures accountability and rapid decisions but concentrates power, potentially limiting collaboration (Fig. \ref{fig:centralised_governance}). For instance, a single owner in a multiparty manufacturing or supply chain scenario \cite{kuruppuarachchi2023trusted}.
    
    \item \textbf{Representative:} A consortium or steering committee distributes decision rights among multiple stakeholders, ensuring transparency and mutual accountability. In this \textit{federated} model, constituents retain autonomy while a joint body manages access rights, standards, and dispute resolution, avoiding the dominance of any single constituent (Fig. \ref{fig:federated_governance}). Examples include the National Digital Twin Programme \cite{dt_ndtp_cbb}, projects like MATISSE for industrial systems, and the EDITH project for federated DT repositories in healthcare \cite{bucaioni2025multi, edith_project}.

    \item \textbf{Decentralised:} The most distributed model, realised through Decentralised Autonomous Organisations (DAOs), consensus protocols or smart contracts to coordinate decisions, eliminating a central authority. Voting or consensus logic regulates data sharing and access, often using Blockchain-enabled frameworks \cite{lee2023decentralized, gautam2024blockchain} (Fig. \ref{fig:decentralised_governance}), as explored for trust and provenance in the \textit{Internet of DTs} concept \cite{wang2023survey, shi2024towards}.
    
    \item \textbf{Hybrid and multi-tiered:} Combines governance layers such as a central authority for overarching policies and local bodies for domain-specific operations. This multi-level structure is suitable for large-scale, multi-domain federations, where a hybrid structure leverages centralised leadership. At the same time, multiple representative bodies ensure local coordination or decentralised operations (Fig. \ref{fig:hybrid_governance}). The \textit{Internet of Federated DTs} \cite{yu2024internet, wang2024augmented} and \textit{Collaborative DT Networks} \cite{adu2023collaborative} illustrate this approach. 
\end{itemize}

While these governance models (Fig. \ref{fig:governance_models}) provide a high-level classification, developing and implementing them in a practical, comprehensive framework remains a significant challenge. To address this, this survey posits that a mature research landscape in the domain of \textbf{Digital Platform Ecosystems (DPE)} provides a robust, directly applicable foundation. Drawing from the DPE literature we identified five core governance dimensions \cite{mukhopadhyay2019orchestration} transferable to federated DTs governance models development: (i) \textbf{Meta-organisation (Ecosystem design)} defining high-level governance through leadership structures, membership openness, tiering, and centralised versus consortium-based decision-making; (ii) \textbf{Coordination mechanisms}, aligning stakeholder objectives through shared values, rules, protocols or self-regulations while preserving local autonomy; (iii) \textbf{Value co-creation}, enabling from external partners innovation through boundary resources (e.g., APIs, SDKs) that support analytics, simulations, or visualisation tools with guidelines and technical documentation; (iv) \textbf{Fair value appropriation}, ensuring equitable benefit distribution through (revenue, IP, and data rights) to incentivise long-term cooperation; and (v) \textbf{Architectural principles}, using modularity and open interfaces as governance levers for control, coordination, and interoperability.

This section answers RQ1 by analysing the fragmented DT Ecosystem landscape and establishing the need for a unifying paradigm. We conclude that a federated approach, grounded in the Federation of Systems, provides this overarching perspective. The fundamental defining characteristic of a federated DT Ecosystem is the \textit{operational and managerial independence of its constituents}. This core trait allows twins to be independently developed, owned and operated by different stakeholders, which is the primary differentiator from other interconnected DT frameworks. This directly implies the ecosystem's relevant attributes: heterogeneity, distribution, emergent behaviour and evolutionary development. This paradigm also clarifies \textit{what} is federated and \textit{why}, expanding the objectives beyond privacy-preserving FL to include shared analytics, federated simulations and distributed intelligence. Consequently, this multi-stakeholder autonomy makes explicit governance an essential component for trust, data sharing and coordination.

Finally, our analysis confirmed the field's maturity. A critical gap exists between conceptual frameworks and real-world deployments. Therefore, the tangible benefits of federated DTs as mature software platforms are not yet fully realised. A second significant gap is the lack of practical mechanisms for implementing the high-level governance models identified. Future work should deliver robust, scalable solutions for the federation lifecycle, including standards and guidelines, “Membership”, dynamic “Discovery” and enforceable policies for interoperability and data-sharing in these autonomous environments.

\normalsize
\section{Architectures and Patterns for Federated DT Integration (RQ2)}
\label{rq2_architectures}

Software architectures and integration patterns serve as the backbone of any system's design, development, and deployment, making them critical to the robustness and adaptability of the federated DT ecosystem. Our analysis identified that system design for federated DTs requires the following three complementary dimensions: \textit{Federation Patterns}, \textit{Architecture Styles}, and \textit{Integration and Standards}. Crucially, interoperability is key, particularly for high-level organisational alignment required by multi-stakeholder governance. As an overarching approach, federations can also leverage contributions from existing DT ecosystems (surveyed in this paper).

\subsection{Federation Patterns}
\label{subsection:fed_patterns}
Federation patterns describe how DTs interconnect and organise. As highlighted by \cite{marah2024re, yu2024internet}, they are broadly categorised as vertical, horizontal, or hybrid. This classification informs design decisions and concrete architectural styles, as well as the interaction required for collaboration.

\begin{itemize}
    \item \textbf{Vertical federation:} Federated ecosystems structured as a hierarchical SoS, where lower-level DTs provide data upwards to higher-level DTs (composite, global, or SoS DTs) \cite{jia2025hierarchical, gupta2021hierarchical}. The upper-level DTs aggregate and contextualise fine-grained information, while control flows downward. This structure promotes composition and decouples responsibilities, but increases dependence \cite{marah2024re} (Fig. \ref{fig:centralised_FDT} or Fig. \ref{fig:hierarchical_FDT}). 
    
    \item \textbf{Horizontal federation:} DTs at the same level interact directly to exchange data and resources, often via peer-to-peer or middleware-based communications \cite{marah2024re}  (Fig. \ref{fig:decentralised_FDT}). This fosters collaboration, clustering, and coalition among autonomous peers and maintains weak coupling, with DTs remaining operational while external information is complementary. Moreover, disruptions have a limited impact on other DTs.
        
    \item \textbf{Hybrid federations:} Large-scale ecosystems often combine patterns, integrating vertical aggregation for composition with horizontal associations for P2P collaboration. This pattern requires diverse architectural support to manage varying coupling levels and complexity, while ensuring resilience across the diverse set of dependencies (Fig. \ref{fig:hybrid_FDT}). 
\end{itemize}

\subsection{Architectural Styles}

\begin{figure*}[h!]

    \centering
    \captionsetup{skip=4pt} 
    \begin{subfigure}[b]{0.45\textwidth}
        \centering

        \includegraphics[trim=0 10pt 0 10pt, clip, width=0.7\linewidth]{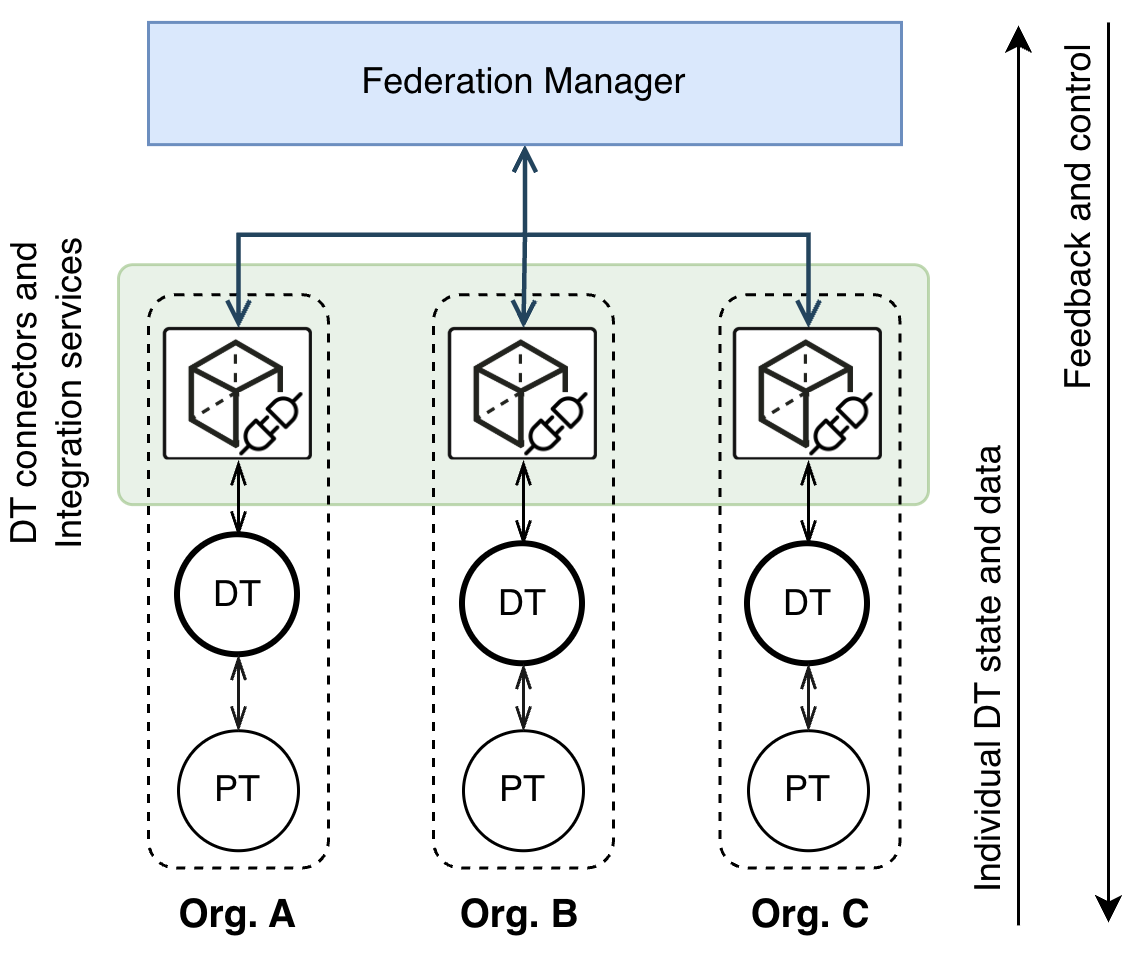}
        \caption{Centralised}
        \label{fig:centralised_FDT}
    \end{subfigure}
    \begin{subfigure}[b]{0.45\textwidth}
        \centering
        \includegraphics[width=\linewidth]{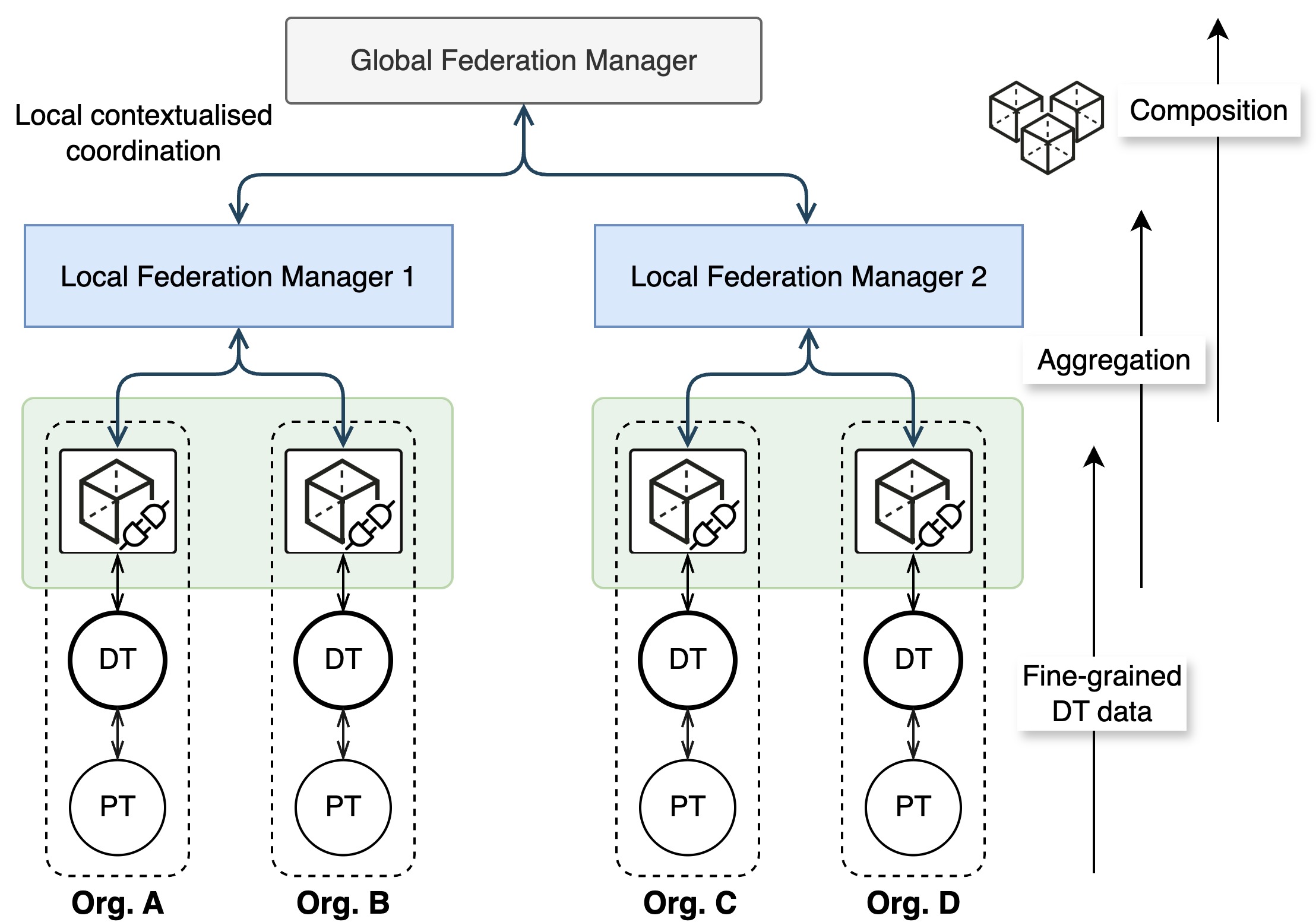}
        \caption{Hierarchical}
        \label{fig:hierarchical_FDT}
    \end{subfigure}
    
    \vspace{1em}
    
    \begin{subfigure}[b]{0.45\textwidth}
        \centering
        \includegraphics[width=0.6\linewidth]{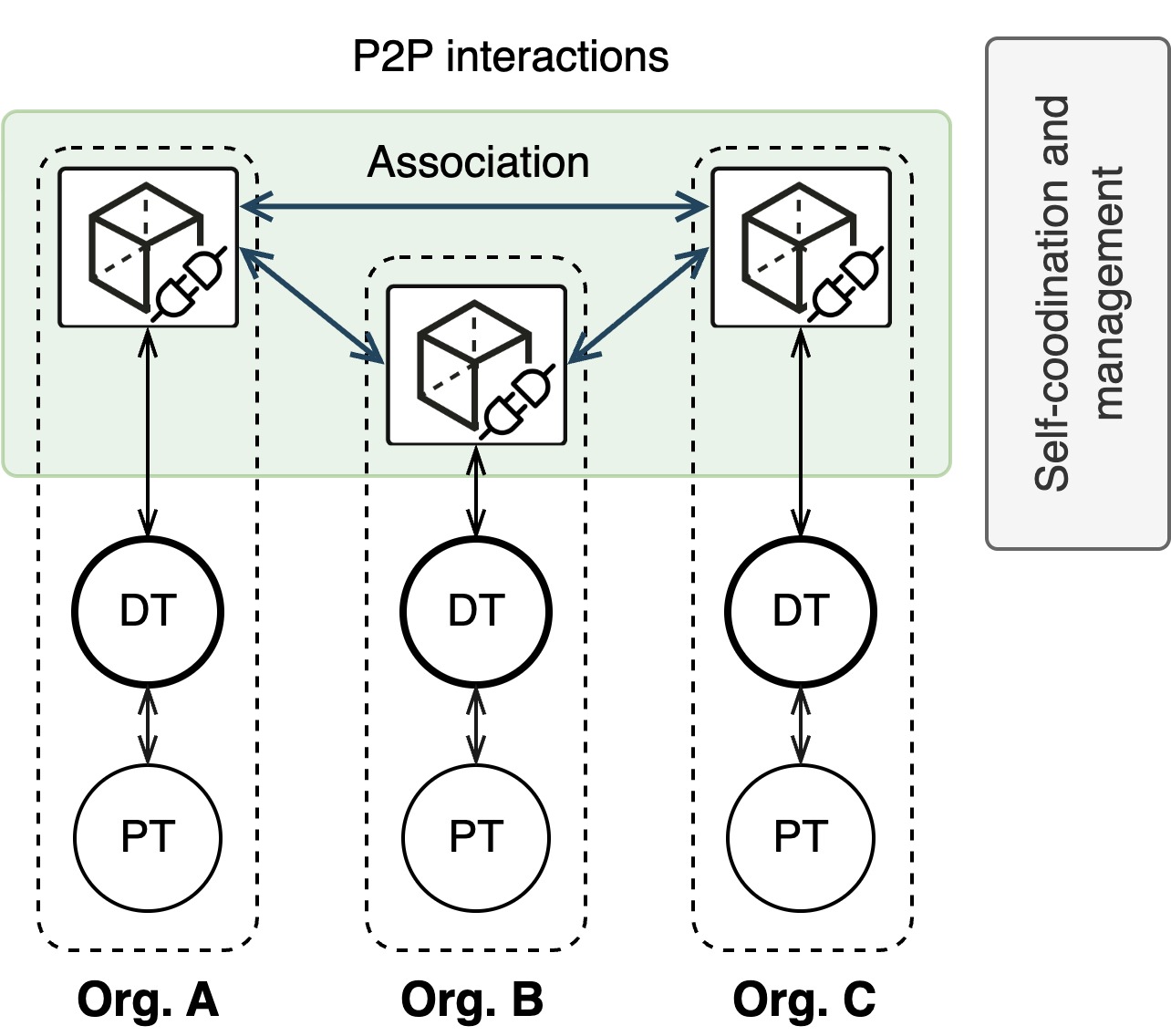}
        \caption{Decentralised}
        \label{fig:decentralised_FDT}
    \end{subfigure}
    \begin{subfigure}[b]{0.45\textwidth}
        \centering
        \includegraphics[width=0.92\linewidth]{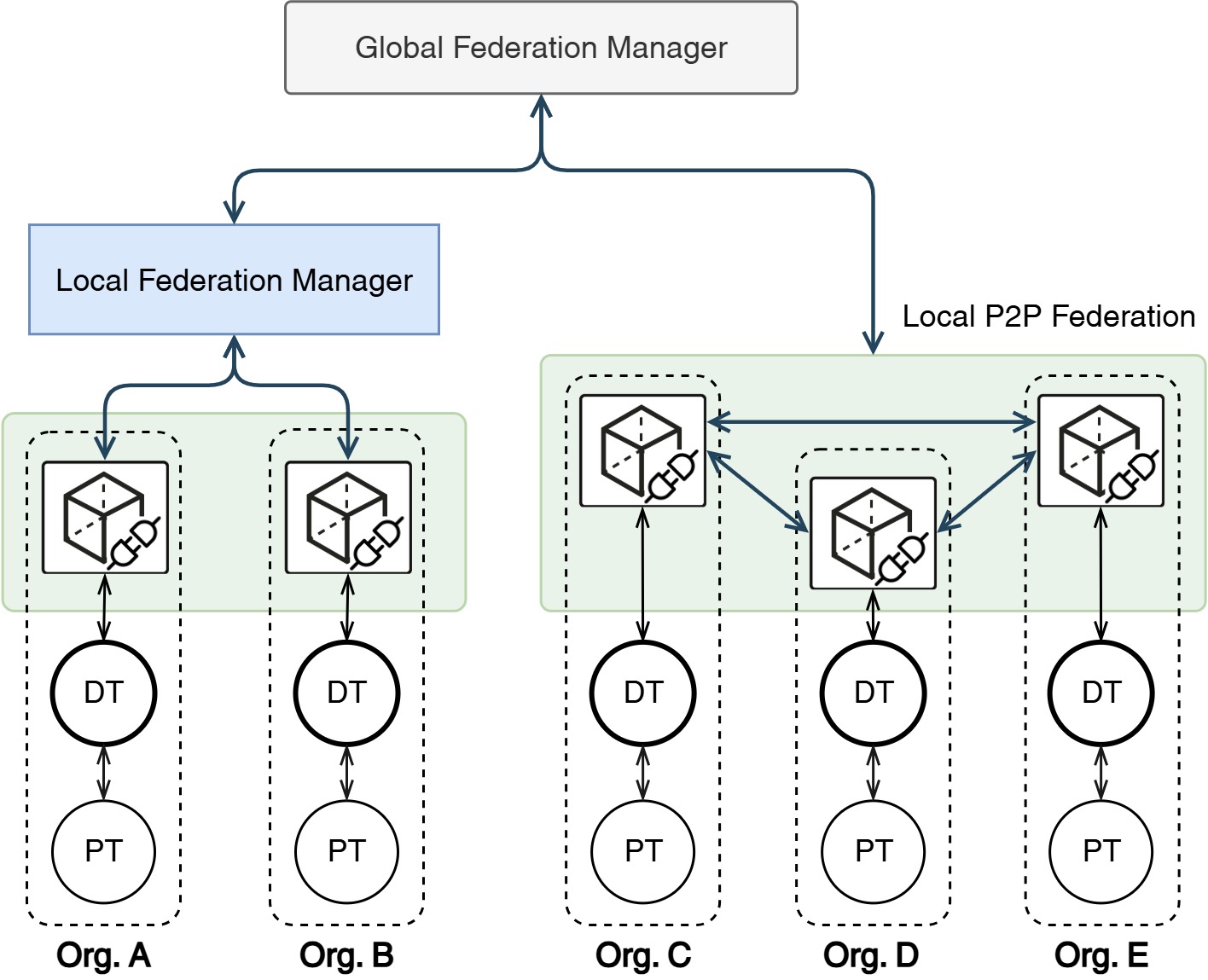}
        \caption{Hybrid}
        \label{fig:hybrid_FDT}
    \end{subfigure}

    \caption{Federated DT Ecosystems architectural styles, which implement the core federation patterns: (a) Centralised and (b) Hierarchical (vertical patterns), (c) Decentralised (horizontal pattern), and (d) Hybrid (mixed patterns).}
    \label{fig:FDT_architecture_styles}

\end{figure*}

Architectural styles define the system's functional capabilities and are strongly influenced by the federation patterns described above and by the federation objectives that underlie their design. They are essential for constructing the platform needed to integrate diverse twins and to enable communication with external services or applications. The surveyed literature revealed several recurring architectural styles described below:

\begin{itemize}
    \item \textbf{Centralised:} While DTs remain distributed, a central orchestrator oversees ecosystem-wide operations, such as knowledge aggregation and model distribution (e.g., for FL \cite{taheri2024dytwin, li2025federated, pang2021collaborative}) while ensuring service delivery (Fig. \ref{fig:centralised_FDT}). Communication is \textit{vertical} \cite{marah2024re}, with DTs reporting to a global orchestrator for coordinating operations, holistic visualisation, or centralised decision-making (e.g., in smart manufacturing \cite{calisesi2024federated, bucaioni2025multi, burattini2025distributing}). This structure simplifies governance and interoperability but introduces a single point of failure that can compromise the ecosystem operations. Composite or global DTs often adopt this style, relying on distributed DTs \cite{kuruppuarachchi2023trusted, bellavista2024entanglement}.
    
    \item \textbf{Decentralised:} Independent DTs interact directly without a central coordinator, often via P2P \cite{yu2024internet} or a middleware approach \cite{franke2025fiware}, enabling \textit{horizontal} associations (Fig. \ref{fig:decentralised_FDT}). This style enhances resilience and avoids single points of failure but increases complexity, demanding security, interoperability, and decentralised governance for collective operations and decision-making. To interface with the broader ecosystem, this style often relies on shared interfaces \cite{marah2024re}, multi-broker architectures \cite{alhazmi2024mqtt} or discovery protocols \cite{liu2025internet}. 
    
    \item \textbf{Hierarchical:} This multi-level style organises DTs into recursive parent-child structures, enabling integration across multiple abstraction levels, with higher-level DTs aggregating fine-grained insights from lower-level DTs \cite{martinelli2024hierarchical, lippi2023enabling} (Fig. \ref{fig:hierarchical_FDT}). It follows a \textit{vertical} pattern \cite{yu2024internet} and is suitable for SoS applications, where independent DTs represent subsystems that contribute to the larger ecosystem \cite{gupta2021hierarchical, praharaj2023hierarchical}.
    
    \item \textbf{Hybrid:} Frameworks often combine elements from centralised, decentralised, and hierarchical styles \cite{kuruppuarachchi2023trusted, kendall_2021}, such as a global coordinator for cross-domain operations, while local DTs interact horizontally (P2P) within their domains \cite{yu2024internet} (Fig. \ref{fig:hybrid_FDT}). This style offers flexibility, but also introduces significant complexity in managing the interplay between diverse architectural patterns, governance models, communication protocols, and interoperability mechanisms.
\end{itemize}

\subsection{Interoperability and Standardisation}
\label{sub_interoperability_standards}
\begin{figure}[ht]
  \centering
    \centerline{\includegraphics[width=1\textwidth]{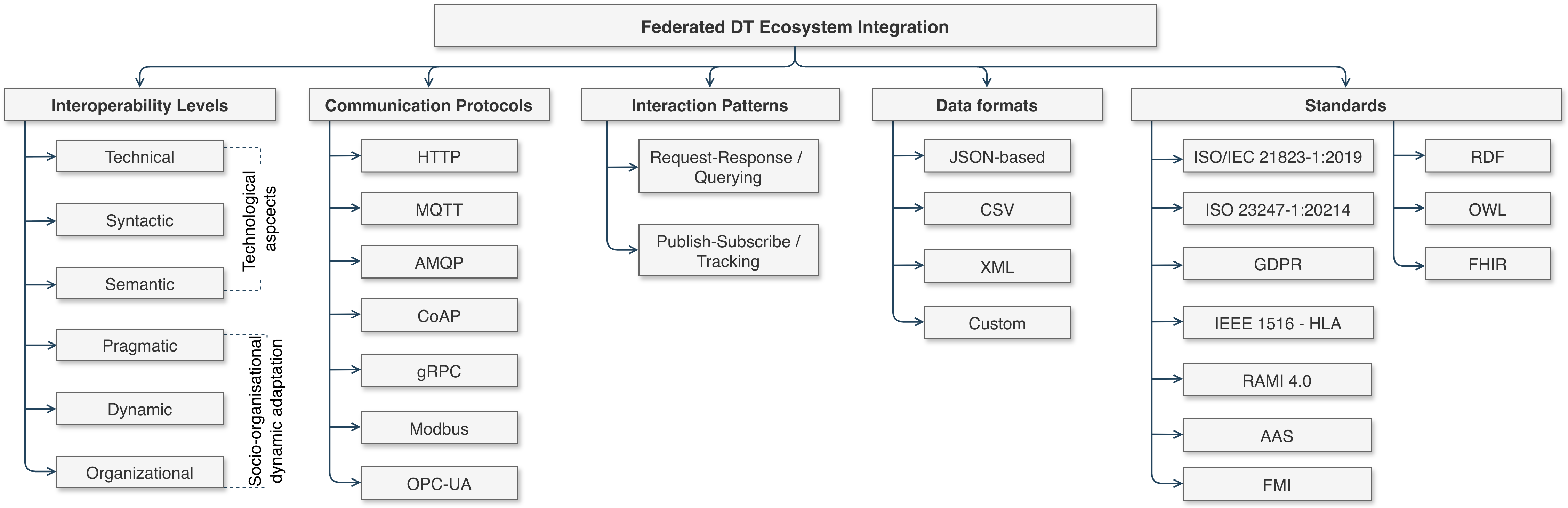}}
    \caption{Integration mechanisms applicable to Federated DT Ecosystems.}
    \label{integration_table}
\end{figure}

Interoperability is essential in any large-scale DT ecosystem, and it becomes a core, defining requirement for a federated approach. This need arises from the compositional nature of DTs, in which distinct models representing specific portions of reality must connect \cite{giulianelli2024engineering}. As defined by ISO/IEC 21823-1:2019, interoperability refers to \textit{``the ability of two or more systems or applications to exchange information and to use the information that has been exchanged mutually''} \cite{international2019iso}. While it is essential for communication between DTs and their physical counterparts \cite{wu2021digital}, its role is amplified in any DT Ecosystem due to the need for inter-twin collaboration \cite{acharya2024interoperability, liu2025internet}. As federations must integrate autonomous, heterogeneous, and cross-organisational systems, interoperability is the prerequisite for all high-level functionalities \cite{klar2023digital, jeong2022digital, 10305745, marah2024re}. Achieving this requires a multifaceted approach. As summarised in Figure \ref{integration_table}, we identify five key interrelated dimensions for realising DT integration within a federated DT ecosystem: interoperability levels, communication protocols, interaction patterns, data formats, and standards. 

\subsubsection{Interoperability Levels}

The literature identifies six levels of DT interoperability \cite{david2024interoperability, acharya2024interoperability} in order of increasing sophistication:

\begin{itemize}
    \item \textbf{Technical:} Refers to the basic ability of multiple DTs to connect and communicate for data exchange through reliable communication using network protocols like TCP/IP, MQTT, 5G or physical links.
    
    \item \textbf{Syntactic:} Ensuring that the exchanged information is readable and processable across systems. Examples include JSON-based formats, such as the Digital Twin Definition Language \cite{dtdl}, as well as CSV or XML files.
    
    \item \textbf{Semantic:} Guaranteeing shared contextualisation and interpretation of data, often achieved through ontologies, vocabularies and knowledge graphs \cite{platenius2019interoperable}. For example, the Resource Description Framework (RDF) and the Web Ontology Language (OWL) employed in \cite{ricci2022web, giulianelli2024engineering} or the \textit{Foundational Data Model} (FDM) and the \textit{Reference Data Library} (RDL) for describing DTs proposed by the NDTP \cite{hetherington2020pathway}.
    
    \item \textbf{Pragmatic:} Aligning exchanged data with system-specific context and processes to ensure its effective use and actionable outcomes across interconnected DTs in complex cyber-physical environments. It expands on the semantics to foster the understanding of the purpose of shared data within an operational framework \cite{acharya2024interoperability}.
    
    \item \textbf{Dynamic:} Enabling adaptivity to evolving operational conditions. It enables adaptive data production and consumption through advanced architectures (e.g. micro-services) and real-time protocols (e.g., OPC-UA, DDS). It is essential for environments that require rapid responsiveness and automatic configuration.
    
    \item \textbf{Organisational:} As the highest socio-technical level, it aligns multiple stakeholders, business processes, and policies to harmonise governance, legal frameworks and business goals, often guided by enterprise frameworks (e.g., TOGAF, ITIL) or legal regulations (e.g., GDPR) that facilitate cross-organisational trust and cooperation. 
    
\end{itemize}

\subsubsection{Integration Enablers: Patterns, Protocols, and Formats}

Achieving these interoperability levels relies on core integration enablers (detailed in Table \ref{table:fdt_attributes}). 

\begin{itemize}

    \item \textbf{Interaction patterns and protocols} Defining how DTs communicate. Common patterns include \textbf{Request-Response} (e.g., typically implemented via protocols such as HTTP) for synchronous queries and service provisioning, and \textbf{Publish-Subscribe} (e.g., via lightweight protocols such as MQTT or AMQP) for asynchronous updates. In industrial domains, protocols like Modbus and OPC-UA are standards.    
    \item \textbf{Data formats} structure the exchanged information. Formats such as JSON (e.g., Digital Twin Definition Language, DTDL \cite{dtdl}), XML, or CSV are widely used and essential for syntactic interoperability and cross-domain cooperation.
    
\end{itemize}

\subsubsection{Standardisation Efforts}

Emerging standards and frameworks are essential for ensuring interoperability. Foundational DT standards include \textbf{ISO 23247-1:2021} for manufacturing DT reference architectures \cite{iso2020dis}, \textbf{ISO/IEC 20924:2024} \cite{dt_iso_iot}, and \textbf{ISO/IEC 30173:2023} \cite{dt_iso_terminology}, which focus on DT and IoT core terminology. Domain-specific standards such as the Reference Architecture Model Industrie 4.0 (RAMI 4.0) or Asset Administration Shell (AAS) have been instrumental for industrial DT ecosystems \cite{bellavista2024entanglement, villani2024digital}, and \textbf{IEEE High-Level Architecture HLA 1516} \cite{5553440} for distributed, federated simulations \cite{longo2022distributed}. Beyond technical specifications, high-level principles guide implementation. The \textbf{Digital Twin Consortium (DTC)} has outlined an interoperability framework based on seven key principles, including system-centric design, a model-based approach, and federated repositories \cite{budiardjo2021digital}. The \textbf{FAIR principles} (Findable, Accessible, Interoperable, Reusable) guide trustworthy data management, enhancing transparency and traceability \cite{klar2023digital}.

The analysis conducted to answer RQ2 concludes that federated DT integration is a multifaceted challenge, requiring a combination of (i) federation patterns (vertical, horizontal, hybrid) \cite{marah2024re, yu2024internet}, (ii) architectural styles (centralised, decentralised, hierarchical), which are often layered and service-oriented \cite{council_lamb_2022_how, human2023design} and (iii) integration mechanisms (interoperability, protocols, data formats and standards). Moreover, surveyed frameworks (Table \ref{table:fdt_attributes}) confirm that the research landscape is dominated by implementations of lower-level interoperability (Technical, Syntactic, and Semantic). In contrast, the higher socio-technical levels (Pragmatic, Dynamic, and Organisational), which have the potential to enhance stakeholder collaboration and dynamic adaptation in advanced, autonomous ecosystems, remain underexplored \cite{acharya2024interoperability}. In addition, this gap extends to architectural designs: while architectures for objectives such as Federated Learning exist \cite{RAMU2022103663}, designs for complex objectives, such as federated intelligence, require novel perspectives. Given our broader survey strategy, we suggest that existing non-federated DT research offers potential transferable solutions for federated DTs, such as distributed knowledge graphs \cite{ricci2022web} for P2P federations, multi-level abstractions \cite{martinelli2024hierarchical} or distributed intelligence \cite{burattini2025distributing}. Finally, mechanisms to manage the federation lifecycle (e.g., dynamic discovery, membership) and the application of formal architectural analysis leveraging software engineering methodologies (e.g., ATAM \cite{kazman2000atam}) remain open opportunities for developing robust federated DT architectures.

\section{Enabling Technologies (RQ3)}
\label{rq3_enabling_technologies}

Materialising the foundations of federated DTs (Sections \ref{rq1_fdt} and \ref{rq2_architectures}) into operational software solutions depends on a convergence of key enabling technologies. These complementary technologies address a wide spectrum of challenges, from essential aspects managed by individual DTs (e.g., IoT, modelling and simulation) to high-level, collective mechanisms that enable the federation itself (e.g., networking, AI, Blockchain). This section outlines a set of key technologies as the essential building blocks of this paradigm.

\subsection{Internet of Things (IoT)}

\begin{figure}[h!]
  \centering
  \includegraphics[width=0.9\columnwidth]{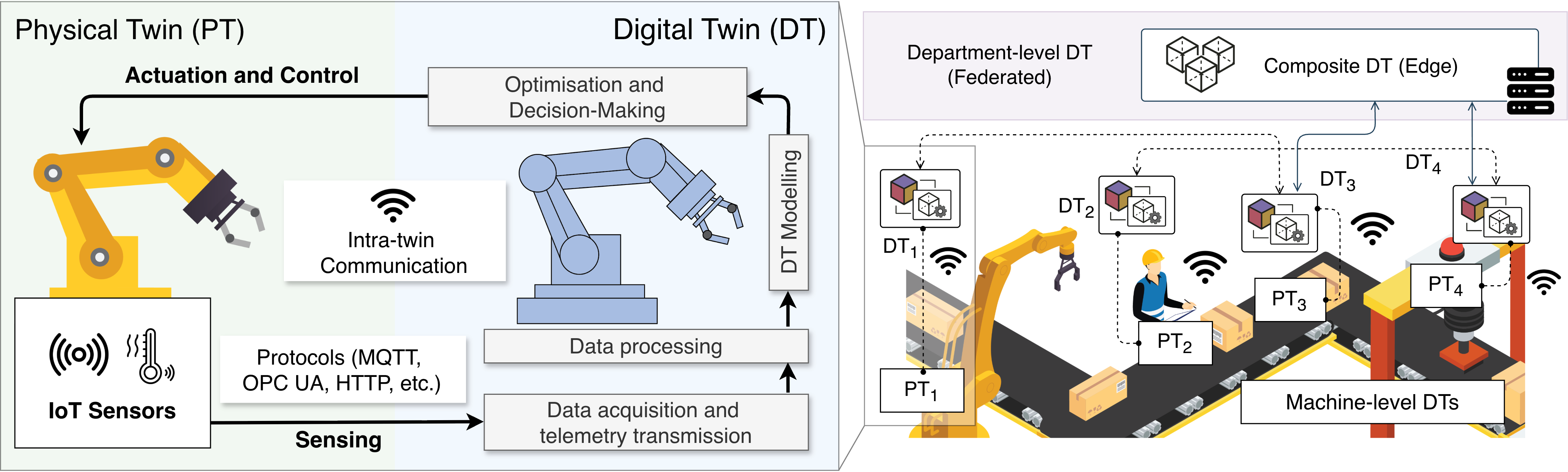} 
  \caption{IoT capabilities in Federated DT Ecosystems in smart manufacturing.}
  \label{fig:IoT_technologies}
\end{figure}

The Internet of Things (IoT) refers to a network of physical assets with sensors, software, and connectivity for monitoring and data exchange, which is foundational to DTs and sustains reliable virtual replicas \cite{ibm_iot}. It ensures synchronisation and facilitates cross-domain collaboration. Core IoT-enabled capabilities, identified in this survey, include:

\begin{itemize}
    \item \textbf{Data acquisition:} IoT devices generate and transmit high-fidelity telemetry and required datasets to sustain virtual models, forming the basis for storage, processing, modelling and analysis \cite{hu2021digital} (Fig. \ref{fig:IoT_technologies}).

    \item \textbf{Interoperability and communication:} IoT relies on standardised protocols (e.g., OPC UA, CoAP, MQTT) \cite{hu2021digital, liu2022state} for data exchange and interoperability, as detailed in Section \ref{sub_interoperability_standards}. Hence, the choice of protocol influences performance: URLLC supports time-sensitive or real-time communications (e.g., healthcare \cite{ahmadi2020digital}, vehicular networks \cite{gupta2023integration}), while less time-sensitive applications use flexible protocols (e.g., MQTT, HTTP) \cite{villani2024digital} 
        
    \item \textbf{Real-time state synchronisation:} IoT infrastructures enable real-time state synchronisation between individual DTs and their physical counterparts. This ensures each DT maintains an up-to-date local state \cite{liu2022state}, which is necessary for collective situational awareness. This local information is then aggregated and exchanged across the federation for system-wide monitoring and decision-making support \cite{lu2020developing}. 
     
    \item \textbf{Distributed decision making:} IoT provides real-time data for local, autonomous decision making (often through software agents), and serves as the communication layer to share these insights or actions with peers. This enables collective ecosystem-level coordination, for example, for production optimisation in smart manufacturing \cite{burattini2025distributing} (Fig. \ref{fig:IoT_technologies}) or adaptive irrigation in smart agriculture \cite{10.1007/978-3-031-97632-2_5}.

    \item \textbf{Actuation and control:} IoT enables bi-directional actuation, allowing decisions made in the DT to enact physical interventions (Figure \ref{fig:IoT_technologies}) \cite{hu2021digital}. Actuation ensures that decisions made locally or collectively in the virtual space have a tangible impact on real-world operations, bridging the cyber and physical domains for tasks such as industrial automation \cite{villani2024digital} or intelligent transportation systems \cite{wang2024augmented}.    
\end{itemize}

\subsection{Networking and Communications}

Networking infrastructure is fundamental, bridging the physical and virtual spaces between DTs and their physical counterparts, and enabling inter-twin communications across the federated ecosystem. Reliable, scalable, and adaptive infrastructures are essential for real-time synchronisation, collaborative decision-making, and seamless interaction in federated DTs. Core enabled capabilities include:

\begin{itemize}
    \item \textbf{Intra-twin communications:} Bidirectional physical-to-virtual and virtual-to-physical data exchange. This link requires ultra-low latency, high reliability and secure transmissions to preserve model fidelity. Wireless IoT, LoRa, and 5G/6G are key enablers for this high-frequency, cost-effective connectivity \cite{wu2021digital, wang2023survey}. 
    
    \item \textbf{Inter-twin communications:} Logical connectivity among DTs for interactions and collaboration across heterogeneous infrastructures \cite{yu2024internet}. It relies on interoperability, standardised interfaces, and computing infrastructure to manage intensive data transmission, potentially leveraging edge and cloud computing \cite{ahmadi2021networked, liu2025internet}.

    \item \textbf{Federated synchronisation and cross-layer networking:} This capability is enabled by advanced networking technologies like \textit{Dynamic network slicing}, which provides adaptive resource allocation for latency-sensitive tasks. This, in turn, enables multi-source data aggregation and event-driven communication, which are essential for real-time analytics and collaborative decision-making \cite{yu2024internet, wang2024augmented}.
                
    \item \textbf{Reliability and scalability:} Emergent 6G networks promise ultra-reliable, high-throughput connectivity for enhanced Quality of Service in critical scenarios and resilient mechanisms for link failures while scaling to accommodate dynamic DT membership \cite{jia2025hierarchical, liu2025internet}.
\end{itemize}

\subsection{Edge and Cloud Computing}

\begin{figure}[h!]
    \centering
    \centerline{\includegraphics[width=0.85\textwidth]{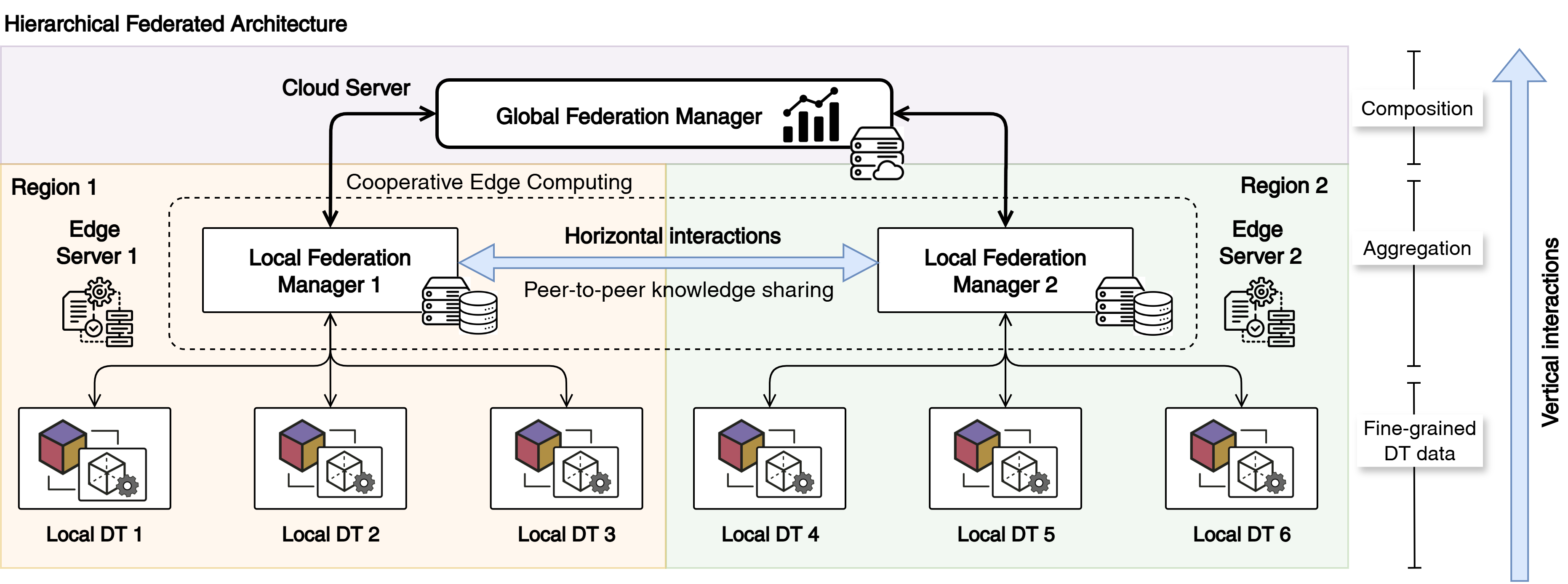}}
    \caption{Federated DT Ecosystem deployed across the edge-cloud following a hierarchical style.}
    \label{fig:ET_Edge_cloud}
\end{figure}

Federated DTs rely on edge and cloud infrastructures for computation and communication resources to process large-scale datasets, enable real-time synchronisation, and orchestrate heterogeneous systems, which are essential in dynamic environments. These technologies enable:

\begin{itemize}
    \item \textbf{Real-time responsiveness:} Edge computing reduces latency by situating computation near DTs. \cite{yu2024internet, picone2024digital}. \textit{Cooperative Edge Computing} distributes tasks across nodes to reduce latency and improve service quality. \textit{Cooperative Cloud-Edge-End Computing} balances real-time AI execution and simulation at the edge, with large-scale data aggregation and processing in the cloud \cite{wu2021digital} (Fig. \ref{fig:ET_Edge_cloud}). Edge computing is essential for UAV-based monitoring \cite{zhou2023federated}, smart mobility with roadside units (RSUs) \cite{calisesi2024federated, picone2021wip} or industrial automation \cite{villani2024digital}.

    \item \textbf{Heterogeneity management:} Edge DTs act as intermediaries between physical assets and cloud-based platforms, unifying asset abstractions, performing local pre-processing and semantic alignment to integrate heterogeneous data, models and services distributed across the ecosystem \cite{picone2023flexible, 10746849, wang2024augmented}.

    \item \textbf{Distributed orchestration:} \textit{Multi-Access Edge (MEC) federations} and \textit{Edge-cloud continuum} architectures interconnect nodes, supporting service continuity, low latency and dynamic DT migration (Fig. \ref{fig:ET_Edge_cloud}). This ensures scalability, resilience, and performance under dynamic workloads, essential for real-time coordination \cite{fonseca2024exploring, bellavista2024entanglement}.
    
    \item \textbf{Enhanced computational performance and scalability:} 
    Cloud infrastructure provides elasticity and high-speed data processing, which are needed for large-scale integration \cite{picone2024digital}. Often, leveraging edge-cloud continuum architecture techniques, such as partition-point optimisation, can balance workloads to improve performance and reduce latency \cite{kim2023efficient}. Commercial platforms such as Microsoft Azure DT \cite{microsoftDTs} or Amazon TwinMaker \cite{amazonDT} can support these requirements, enabling stakeholder collaboration in federated ecosystems.
    
\end{itemize}

\subsection{Artificial Intelligence}

\begin{figure*}[h!]
\centering
  \begin{subfigure}[b]{0.44\textwidth}
    \centering
    \includegraphics[width=0.70\linewidth]{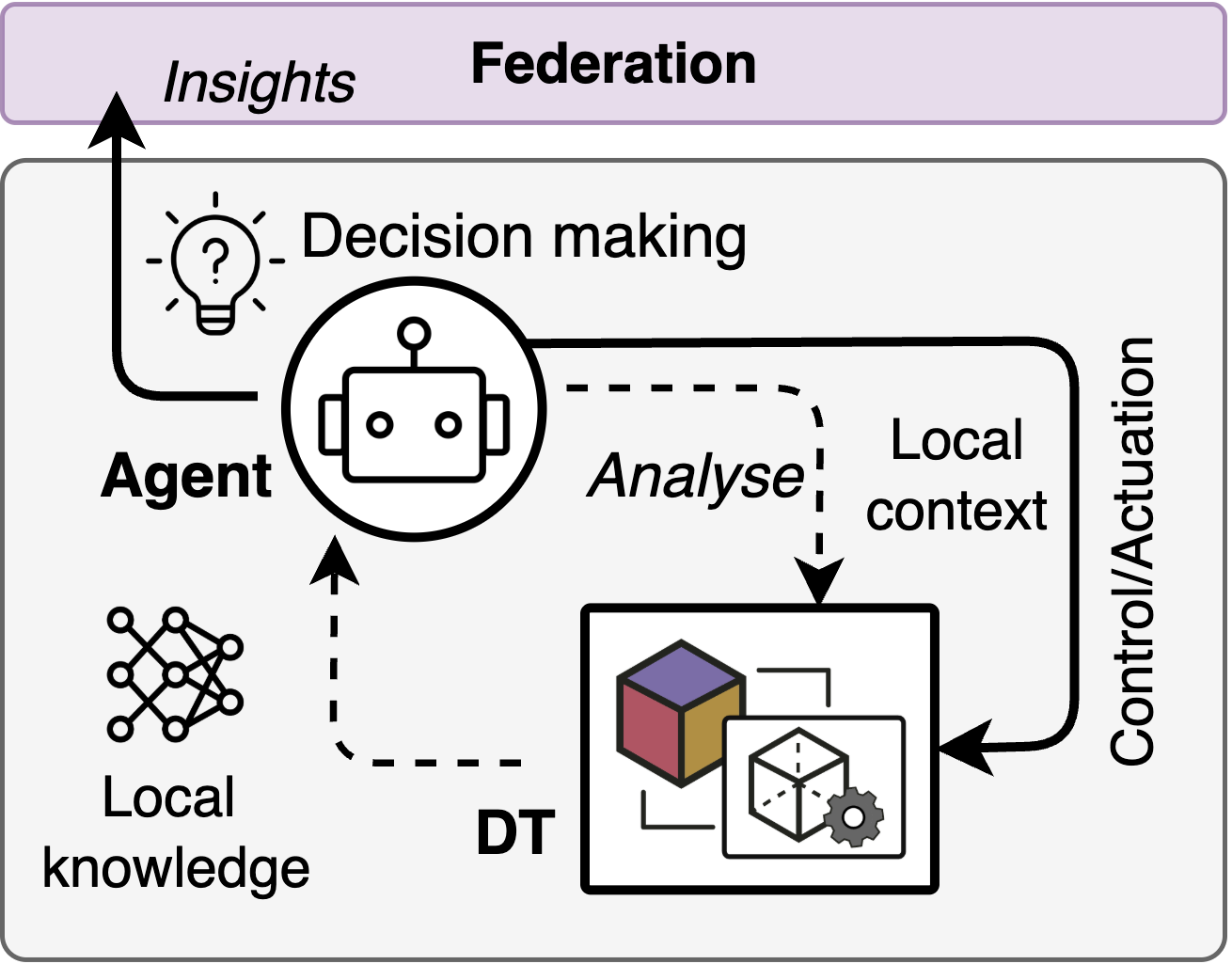}
    \caption{Adaptive decision making (Stand-alone DT)}
    \label{fig:adaptive_decisions}
  \end{subfigure}
  \begin{subfigure}[b]{0.44\textwidth}
    \centering
    \includegraphics[width=0.90\linewidth]{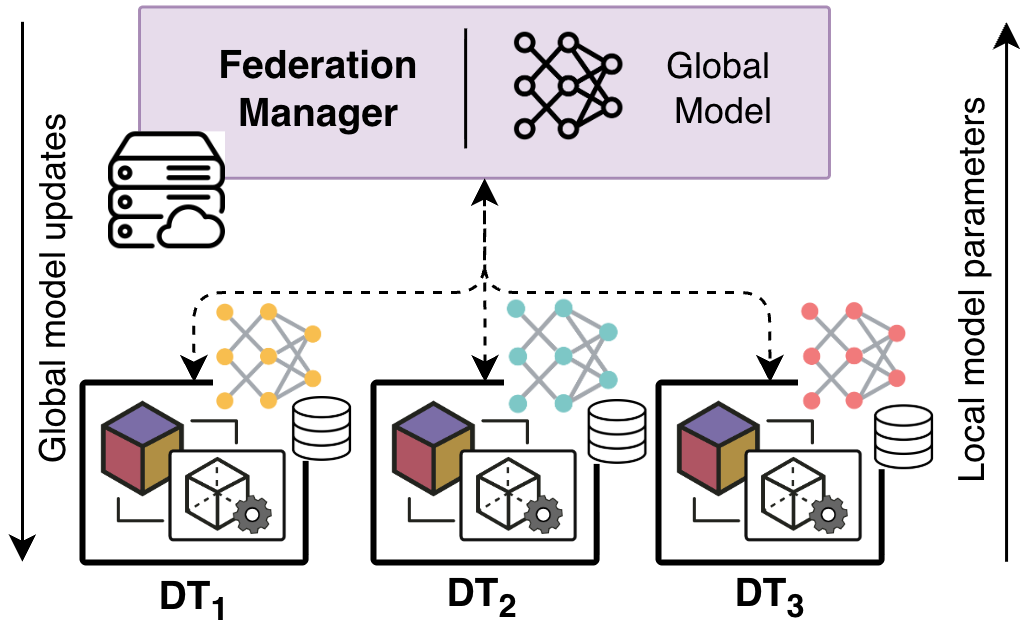}
    \caption{Federated DT for Collaborative Learning}
    \label{fig:federated_learning}
  \end{subfigure}
  \caption{AI-enabled capabilities in Federated DT Ecosystems.}
  \label{fig:ai_enabled_capabilities}
\end{figure*}

Artificial Intelligence (AI) enables intelligent functionalities at two distinct levels within the federation. At the individual DT level, it provides high-fidelity models, predictive capabilities, and autonomous decision-making \cite{mariani2024agents, villani2024digital}. At the ecosystem level, it enables distributed intelligence, providing a mechanism for collaborative problem-solving, complex coordination, and distributed learning \cite{wang2023survey, burattini2025distributing, RAMU2022103663}. Core AI-enabled capabilities include: 

\begin{itemize}
    \item \textbf{State estimation and prediction:} AI models infer missing values and forecast future states based on historical and real-time data, supporting state synchronisation, preventive maintenance \cite{lu2020developing}, and anomaly detection \cite{praharaj2023hierarchical}. Advanced techniques like Graph Neural Networks (GNNs) are suggested to capture complex interrelationships across federations, while Continual learning (CL) enables models to adapt to evolving conditions \cite{yu2024internet}. 
    
    \item \textbf{Adaptive decision making:} Agent-based DTs equipped with AI capabilities can operate as intelligent systems, analysing local context and autonomously deciding actions \cite{adu2023collaborative, mariani2024agents, reinpold2024systematic} (Fig. \ref{fig:adaptive_decisions}). Distributed optimisation aligns local goals with federation-level objectives, balancing autonomy and collective utility \cite{burattini2025distributing}. 

    \item \textbf{Collaboration and coordination:} Multi-agent systems, including multi-agent deep reinforcement learning (MARL) \cite{huadigital}, support cooperative decision-making and resilience in dynamic environments \cite{adu2023collaborative}. Hybrid methods that combine self-learning, neural networks, and Monte Carlo Tree Search (MCTS) in federations enable online control and optimisation in collaborative cyber-physical systems \cite{li2025federated}.
    
    \item \textbf{Federated Learning (FL).} DTs train models locally while sharing updates for global aggregation \cite{khan2023federated, RAMU2022103663, gupta2021hierarchical}, ensuring data privacy while supporting collaborative intelligence, particularly across multi-stakeholder federations (Fig. \ref{fig:federated_learning}). Extensions such as split FL, meta-learning and generative augmentation support real-time responsiveness, optimisation, and training in resource-constrained environments \cite{wu2025real}.

    \item \textbf{Explainability (XAI): } Given the cross-organisational nature of federated DTs, XAI ensures accountability, transparency and trust by tracing local DT contributions to collective decisions, balancing accuracy and interpretability in complex environments. Techniques range from intrinsic to post-hoc interpretability, as well as emerging LLM-based and hybrid data-driven approaches \cite{liu2025survey, zhang2024large}.   
\end{itemize}

\subsection{Distributed Ledger Technology: Blockchain}

\begin{figure}[h!]
  \centering
  \includegraphics[width=0.58\columnwidth]{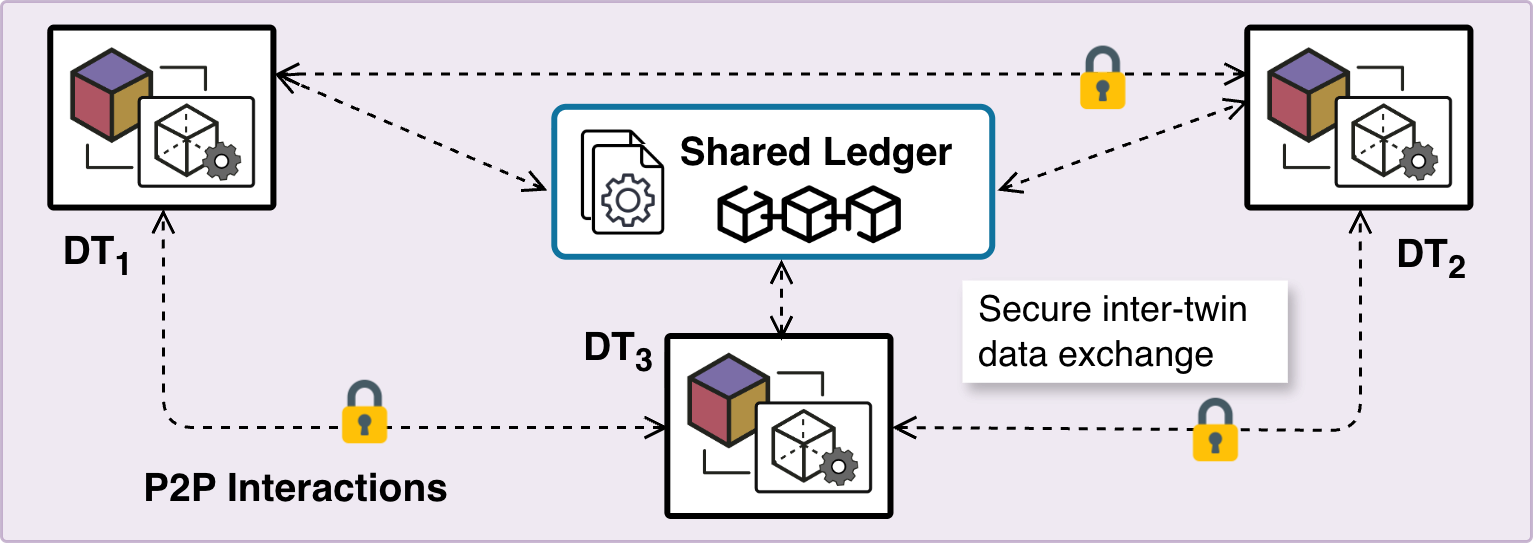} 
  \caption{Blockchain-enabled secure communications in Federated DT Ecosystems.}
  \label{fig:et_blockchain}
\end{figure}

Blockchain is a Distributed Ledger Technology (DLT) that records transactions immutably on a peer-to-peer network, ensuring integrity and authenticity without a central authority \cite{gautam2024blockchain}. Consensus mechanisms validate and append transactions sequentially, making the ledger tamper-resistant. Public (permissionless) blockchains, such as Bitcoin and Ethereum, allow open participation, whereas private (permissioned) blockchains restrict access to authorised members \cite{alom2021dynamic}. Within federated DT ecosystems, blockchain enables:

\begin{itemize}
    \item \textbf{Secure identity management:} Authentication frameworks support secure intra- and inter-twin communications through decentralised registration, key exchange and verification \cite{gautam2024blockchain}. Public keys stored on-chain and digitally signed transactions enable self-sovereign identity, mitigating impersonation and cyberattacks \cite{tyagi2024distributed}.
    
    \item \textbf{Data integrity and traceability:} Blockchain ensures immutability and accountability for trust-free interactions across distributed DTs, enabling reliable multi-stakeholder cooperation (Fig. \ref{fig:et_blockchain}). Smart contracts enforce provenance and access control, while integration with Distributed Hash Tables (DHT) and Attribute-Based Encryption (ABE) enhances scalability, confidentiality, traceability and reliable verification \cite{shi2024towards,liu2025internet}.
    
    \item \textbf{Trust and reliability:} Blockchain fosters a trust-free environment based on cryptographic validation rather than a central authority \cite{wang2023survey}, ensuring \textit{non-repudiation} and preventing falsification or data manipulation. This verifiability is critical for multi-stakeholder transparency and collaboration in cross-domain federations \cite{kuruppuarachchi2023trusted}.
    
    \item \textbf{Decentralised governance:} Blockchain mitigates single points of failure by replacing centralised control with peer-to-peer consensus protocols such as Proof of Work (PoW), Proof of Stake (PoS) or Practical Byzantine Fault Tolerance (PBFT), enhancing resilience \cite{tyagi2024distributed}. Smart contracts automate governance, enabling auditable, transparent decision-making across domains such as smart cities or healthcare \cite{kanawade2024blockchain}.   
\end{itemize}

\subsection{Modelling and Simulation}
Modelling and Simulation is core to representing the state, behaviour, and dynamics of physical assets, often using physics-based, data-driven, visual models or discrete-event simulation (DES) within individual DTs \cite{hakiri2024comprehensive}. In federated DTs, interconnecting heterogeneous models for coordinated behaviour is crucial. This technology enables:

\begin{itemize}

    \item \textbf{Co-simulation and model composition:} Co-simulation couples heterogeneous, self-contained DT models for synchronous execution \cite{Abbiati2024}. Standards like the Functional Mock-up Interface (FMI) \cite{fmi_cosim} enable this by encapsulating models and enabling composite, multi-domain simulations \cite{gil2024architecture, david2024interoperability}. 

    \item \textbf{Federated simulations:} This is a paradigm for distributed, SoS simulations \cite{longo2022distributed, kewley2008federated}. Standards like the High-Level Architecture (HLA) provide the runtime infrastructure, shared object models, and interoperability services \cite{song2019ieee, li2021supporting}. By encapsulating DTs as \textit{federates}, this SoS view enables large-scale multi-level DT orchestration across distributed platforms \cite{longo2022distributed}.
    
    \item \textbf{What-if scenario analysis:} By leveraging co-simulations and model composition, federated DTs can perform cost-effective ``what-if'' experimentation across interconnected, multi-domain systems \cite{gil2024architecture}. This allows stakeholders to safely explore \textit{emergent} complex scenarios beyond the scope of any individual DT. 
    
    \item \textbf{Distributed parallel execution:} Distributing simulations across multiple DTs enables concurrent execution, accelerating large model runs, with orchestration platforms ensuring consistency under shared constraints \cite{frasheri2025towards}. 

    \item \textbf{Cross-domain integration:} Federated simulations allow stakeholders to integrate heterogeneous DTs without exposing internal models \cite{longo2022distributed}. This autonomy is critical in smart mobility and aerial systems, where diverse models (e.g., physics-based, data-driven) can interoperate through a unified simulation environment \cite{turco2024study}.

\end{itemize}

To answer RQ3, this section confirms that materialising federated DT ecosystems requires more than a single technology; instead, it demands the convergence of complementary capabilities. Fundamentally, IoT and advanced networking provide the data acquisition and connectivity. Edge and Cloud computing provide a scalable computational backbone for orchestration and low-latency response. Upon this, AI enables both local autonomy and distributed collective intelligence (e.g., through FL and MARL), while Blockchain adds a key layer for decentralised trust, security, and governance. Finally, modelling and simulation leverage these technologies to deliver federated and co-simulations, supporting risk-free ``what-if'' experimentation across independent models. The specific integration of these technologies represents design choices that developers must make when designing real-world federated DT solutions. 

\section{Applications and Industries (RQ4)}

Federated DT ecosystems offer transformative benefits across diverse domains. In this section, five key application domains identified in this SLR are described to illustrate how a federated vision can be realised, including the benefits it delivers and to answer RQ4. We provide an overview of how federations are being designed and implemented, from conceptual designs and small-scale prototypes to the vision for large-scale initiatives. Crucially, our analysis includes advanced DT ecosystem frameworks that, although not explicitly described as “federated”, address core federation challenges. This approach allows a comprehensive overview of how federated DT ecosystems support autonomy, cross-organisational interoperability, and collective decision-making.

\label{rq4_applicatios}
\subsection{Industrial Systems and Manufacturing}

In industrial systems, DTs have become core enablers of Industry 4.0 and Industrial IoT (IIoT), supporting product lifecycle management, interoperability and resilience across heterogeneous factory environments involving multiple users and operators \cite{platenius2019interoperable, tao2018digital}. \textit{Interconnected DTs} will drive digital manufacturing through cross-organisational resource exchange, performance optimisation supported by data spaces and common standards \cite{van2023interconnected}. Research examples include Composite DT ecosystems for smartphone manufacturing \cite{kuruppuarachchi2022architecture}, AAS-based palletising units modelled as DT ecosystems fostering standardised interfaces \cite{reiche2021digital}, robot DTs integrated through DT-as-a-Service in flex manufacturing \cite{larsen2024towards}, and agent-based DTs for resource optimisation based on RAMI 4.0 \cite{melo2022alignment}. 

Beyond integration, federated DTs are catalysing advancements for scalability and trust by enabling decentralised analysis and data sovereignty across stakeholders. Model-driven frameworks such as MATISSE \cite{bucaioni2025multi} and hierarchical structures that aggregate machine-level DTs for performance monitoring \cite{martinelli2024hierarchical} support this idea. Emerging dimensions include security, such as PRESIF encryption schemes for secure information exchange across federated smart factories \cite{vangala2025secure}, and human-centric Industry 5.0 innovations, featuring AI-enhanced safety for human-robot collaboration (aligned with ISO/TS 15066) \cite{choi2025ai}, and AAS extensions for intelligent orchestration in a (potentially federated) cyber-physical ecosystem for industrial automation \cite{villani2024digital}. In summary, federated DT ecosystems are key enablers for collaboration and cross-vendor asset orchestration within industrial and automation systems, leveraging legacy standards, IIoT, RAMI 4.0, and the Asset Administration Shell as a common framework for seamless data exchange.

\subsection{Urban DTs and Smart Cities}
Cities are dynamic ecosystems where transport, energy, healthcare, and governance must interact seamlessly to ensure resilience, efficiency, and a high quality of life. DT-enabled and potential federations in smart cities address this vision through real-time data and predictive capabilities for crisis response \cite{utku2023digital, lehtola2022digital}, often modelled as hierarchical SoS that connect asset-level twins (e.g., buildings, roads) into urban DTs (UDTs) \cite{wu2024advancing}. Relevant examples include the UK's NDTP \cite{dt_ndtp_cbb}, Virtual Singapore \cite{virtual_singapore}, Europe's CitiVerse project and the prototype five-layer city DT architecture \cite{lu2020developing}. Recent research emphasises interoperability, governance and cross-domain integration. This includes city DTs as ecosystems of micro-solutions for managing heterogeneous systems and large data streams \cite{quek2023conundrum}. This integration is often achieved through shared ontologies and knowledge graphs, which support context-rich representations and scalable interoperability for applications like flood risk and energy management \cite{giulianelli2024engineering, tan2025beyond, lu2020developing}. Federated data spaces and autonomous control in urban DTs emphasise the need for data support, sovereignty, and economy \cite{gil2024redefining, martella2023identifying}. Collectively, these efforts frame UDTs as federated ecosystems that capture urban complexity through multi-layered infrastructures, unlocking new services and data-driven decision-making for sustainable development and improved living conditions for citizens.

\FloatBarrier 
\subsection{Precision Medicine and Healthcare}

In healthcare, federated DTs enable privacy-preserving collaboration from fine-grained organ-level to large-scale public health infrastructures. At the patient and organ scale, Federated Learning (FL) is a primary mechanism for modelling complex pathophysiological interactions while protecting sensitive data and orchestrating treatment decisions \cite{lombardo2022digital}. This approach is extended by combining FL, split learning and Age of Information (AoI) to optimise diagnostic timeliness in critical care, where specialised models trained on distinct body parts are collaboratively fine-tuned for improved diagnostics \cite{wu2025real}. The Human Body DTs roadmap also emphasises AI integration and multi-level modelling for federated medical applications \cite{tang2024roadmap}, exemplified by the European EDITH project \cite{edith_project}, which is developing a federated cloud repository of DTs to support healthcare simulation platforms.

At the system level, federated DTs can enable collaborative healthcare infrastructures for disease prevention, personalised treatment, and crisis response \cite{ahmadi2020digital}. Federated approaches such as city-level DTs that use encrypted FL have been proposed for pandemic monitoring across health infrastructures \cite{pang2021collaborative}. Other research has focused on building the foundational interconnected DT ecosystems necessary for federation. Examples include trauma management using semantic standards \cite{ricci2021pervasive, ricci2022web} and operating room management via medical staff and equipment DTs \cite{burattini2023ecosystem}, which exhibit a certain degree of autonomy and heterogeneity (among their DTs) that would allow them to be federated to coordinate complex decision-making in real-world scenarios. Together, these studies demonstrate how healthcare DTs are transitioning from isolated models to interconnected ecosystems that enhance decision support, optimise resources, and enable next-generation precision medicine.

\FloatBarrier 
\subsection{Connected and Intelligent Transportation Systems}

In smart mobility, large-scale DT ecosystems built on vehicular DT networks and surrounding systems are foundational for intelligent transportation systems. DT-based applications often build Vehicular Ad-hoc Networks (VANETs), encompassing vehicle-to-vehicle (V2V), vehicle-to-infrastructure (V2I), and vehicle-to-everything (V2X) communications \cite{gupta2023integration}. These DT ecosystems often leverage 5G Multi-access Edge Computing (MEC) for low-latency communication between vehicles, roadside units, and external services (e.g., municipalities, weather stations) to support anomaly detection and mobility optimisation \cite{picone2021wip, fonseca2024exploring}. Blockchain-based frameworks are used to support security and trust in intra- and inter-twin communications \cite{gautam2024blockchain, wang2024secure}. Similarly, multi-layer edge-cloud DTs leveraging reinforcement learning enhance perception and route optimisation in autonomous driving. From a federated perspective, vehicular IoT ecosystems (V-IoT) benefit from hierarchical FL for privacy, safety, and anomaly detection \cite{gupta2023integration}, while federated DT architectures allow distributed collaboration to refine autonomous driving strategies and promote shared knowledge \cite{gupta2023integration, li2025federated}. These efforts demonstrate how federated vehicular DTs evolve beyond traditional VANETs and V2X into secure, adaptive, intelligent ecosystems for next-generation mobility.

\FloatBarrier 
\subsection{Sustainability, Energy and Agriculture}
Federated DTs are emerging as key enablers for sustainability by integrating heterogeneous DTs into systems-of-systems for predictive modelling across key domains. For example, in energy, DT ecosystems range from power plant compositions (e.g., wind turbines interacting with supply chains) \cite{dietz2020digital} to (potentially federated) distributed Internet of Twins using knowledge graphs for semantic orchestration of renewable systems \cite{10746849}. Hierarchical approaches also support efficiency from the device level to virtual power plants, optimising energy usage \cite{hadjidimitriou2025data, adu2023collaborative}, while Multi-Agent Reinforcement Learning optimises vehicle-to-grid management \cite{huadigital}. Similarly, in agriculture, federated DTs use hierarchical FL for secure data exchange and anomaly detection in cooperative farming \cite{praharaj2023hierarchical}, while connectionist-inspired federations combine crop simulations and agent-based models for collaborative farming ecosystems \cite{10.1007/978-3-031-97632-2_5}. At a broader scale, the Destination Earth project \cite{destinE} aims to build a dynamic, data-intensive replica of Earth, providing a shared platform for DT integration and supporting the European Green Deal and the UN Sustainable Development Goals \cite{nativi2021digital}. Collectively, these studies highlight the potential of federated DTs to provide a foundation for resilient, interconnected infrastructures that advance sustainability across food, energy and environmental systems, addressing global challenges.


\section{Open Challenges and Research Directions (RQ5)}
\label{section:open_challenges_research}

Having defined the core characteristics, architectures, enabling technologies, and applications of the federated DT ecosystem, this section addresses \textbf{RQ5}. To answer this question, our analysis synthesises the primary ecosystem-wide challenges and key research opportunities identified in the literature. It is worth noting that specific gaps related to \textbf{RQ1} (maturity and governance) and \textbf{RQ2} (architectural design and lifecycle mechanisms) have already been addressed in sections \ref{rq1_fdt} and \ref{rq2_architectures}, respectively. This section focuses on the most significant \textit{Open Challenges} that hinder large-scale real-world deployment, followed by an outline of \textit{Research Directions and Opportunities} to guide and advance the development of federated DT Ecosystems.

\subsection{Open Challenges}
\subsubsection{Federated Data Management}

Managing and integrating massive, heterogeneous, real-time data streams from diverse sources represents a significant challenge, requiring standardised communication protocols, data formats, and secure integration. While big data techniques and multi-source fusion address analytics and integrity within DT ecosystems \cite{lu2020developing, wang2023survey}, trusted data exchange, potentially leveraging Blockchain \cite{gautam2024blockchain}, introduces an additional complexity within federations. Beyond technical issues, cross-organisational collaboration requires robust governance frameworks to address sovereignty, ownership, and transparency, balancing data sharing with the protection of proprietary assets and sensitive information, while ensuring liability, IP rights, regulations, and accountability.

\subsubsection{Interoperability and Standards}

The DT landscape remains fragmented by siloed solutions and a lack of technological agreements and standardised interfaces, hindering cross-organisational integration and interoperability. Addressing this requires uniform abstraction layers, compatibility mechanisms, and standards for data access and service provisioning \cite{wang2023survey, giulianelli2024engineering}. This challenge is amplified in real-time AI contexts, where the lack of a common data representation across non-standardised data streams fails to meet AI model requirements, preventing the generation of insights from interoperating heterogeneous data sources \cite{david2024interoperability}. Furthermore, horizontal and vertical patterns require reconciling heterogeneous models, services, and levels of abstraction across DTs with incompatible lifecycles and governance \cite{10.1145/3528229.3529384, marah2024re}. Emerging integration frameworks must leverage semantic technologies, including shared ontologies and knowledge graphs, to enable multi-level composition and cross-domain collaborative decision-making.

\subsubsection{Communication and Networking}

Federated DTs depend on robust, low-latency, and adaptive communication infrastructures, posing a significant challenge, particularly for real-time intra-twin synchronisation, as this is critical in safety-sensitive domains such as intelligent transportation and emergency response. Advanced networking, including 5G/6G, software-defined networking (SDN) with dynamic slicing, and on-demand resource allocation, is a promising enabler \cite{yu2024internet}. This challenge is intensified in mobile federations (e.g., autonomous vehicles \cite{alhazmi2024mqtt} and Unmanned Aerial Vehicles (UAVs) \cite{zhou2023federated}), which introduce highly dynamic network topologies and unpredictable traffic patterns. Therefore, a significant research gap remains in developing innovative methods, including game-theoretic coordination \cite{hui2022collaboration} or AI-driven deep reinforcement learning, to manage this mobility and guarantee adaptive networking \cite{zhou2023federated}.

\subsubsection{Inter-twin Synchronisation}

Ensuring independent DTs align their states through inter-twin communications to maintain validity across distributed environments remains challenging in federated DT ecosystems. Unlike intra-twin synchronisation (physical asset with its DT), inter-twin synchronisation must harmonise timing, frequency, and consistent data exchange \cite{wu2021digital, yu2024internet}, a challenge that is amplified in large-scale federations. A key research gap is the development of suitable architectures, next-generation networking, and edge-cloud orchestration that can effectively balance data quality against computational and communication costs \cite{yu2024internet, lu2020developing}. This also requires leveraging multi-layer coordination middleware and new metrics, such as the Overall Digital Twin Entanglement (ODTE) \cite{bellavista2023measuring, picone2024degree}, to quantify synchronisation quality and guide these strategies to maintain coherence, responsiveness and performance.

\subsection{Research Directions and Opportunities}
\subsubsection{Theoretical Foundation}

The convergence of multiple digital platforms within a federated DT ecosystem, where diverse stakeholders co-create value, requires a strong theoretical foundation to guide lifecycle management, architectures, governance, and sustainable evolution. Building on Digital Platform Ecosystem literature \cite{tiwana2010research}, the UK National DT Programme \cite{dt_ndtp_cbb,council_lamb_2022_how}, and cognitive neuroscience \cite{10.1007/978-3-031-97632-2_5, medler1998brief}, we highlight five complementary theoretical perspectives that inform foundational architectures, governance, and emergent dynamics, opening new research directions.

\begin{enumerate}
    \item \textit{Bounded rationality theory:} The complexity of large-scale DT ecosystems often exceeds the cognitive capacity of any single developer, stakeholder or organisation. Bounded rationality posits that decision-making is inherently constrained by limited information and processing ability \cite{simon1990bounded}. Monolithic systems often overlook these cognitive limits, leading to suboptimal design decisions. This theory offers a suitable perspective for a federated architecture by decomposing the ecosystem into manageable, specialised modules, thereby distributing cognitive and coordination burdens \cite{tiwana2010research}. This allows local stakeholders to make well-informed decisions, replacing the unmanageable demand for global optimisation with practical localised effectiveness. 

    \item \textit{Modular system theory:} Given that federated ecosystems must integrate heterogeneous, multi-stakeholder DTs, this theory is indispensable for understanding the dynamic forces governing such ecosystems. It posits that  \textit{heterogeneity} and \textit{technological change} force systems to adapt through modularity \cite{schilling2000toward}. In consequence, modularity becomes a critical design principle, defining how independent components (DTs) interoperate through \textit{standardised interfaces}, while encapsulating complexity \cite{tiwana2010research}. This decouples parallel evolution and preserves DTs ' autonomy by substituting for overt coordination, ensuring long-term adaptability. 

    \item \textit{Federalism theory:} Originating from political science, federalism provides principles for governing systems where power is shared between a central authority and constituent units. In SoS engineering, it models the balance between individual autonomy and collective purpose \cite{sage2001systems}. A federated DT ecosystem can be conceptualised as a \textit{digital federation}, comprising autonomous DTs (states) that cede limited authority to a central body (federation) to achieve shared goals. This model emphasises \textit{subsidiarity}, in which decisions are made at the most local level possible \cite{handy1992balancing}, providing a theoretical lens for designing governance, standards and coordination mechanisms.
       
    \item \textit{Theory of change:} Federated DT ecosystems are complex initiatives for achieving large-scale goals (e.g., operational efficiency or reduced emissions). The theory of change provides a strategic framework for connecting system development to real-world impact. It articulates the \textit{causal pathway}, the intermediate outcomes that link interventions to desired long-term impact \cite{council_lamb_2022_how}. Applying this theory allows stakeholders to build a shared understanding of how technological outputs drive systemic change, ensuring alignment and value co-creation.
    
    \item \textit{Connectionism theory:} From cognitive neuroscience, connectionism posits that complex intelligence and behaviour \textit{emerge} from interactions within a network of simple, interconnected units \cite{medler1998brief}. This provides a powerful paradigm for a federated DT ecosystem conceptualised as a large-scale, distributed, \textit{connectionist} network \cite{10.1007/978-3-031-97632-2_5}. Individual DTs (particularly agent-based) act as \textit{processing units}. Emergent intelligence thus arises from collective interactions rather than a central controller. Connectionism offers models and algorithms that enable federations to collectively learn and adapt in dynamic scenarios.
    
\end{enumerate}

\subsubsection{Knowledge Enrichment and Distributed Intelligence}

A federation of DTs enables information exchange, enriches local and global knowledge, and enhances collective intelligence. A key research opportunity to achieve this is to model the federated ecosystem as a Multi-Agent System (MAS). In this paradigm, individual DTs are endowed with agent-based capabilities (e.g., prediction and planning). Agents can thus monitor and control physical counterparts via encapsulated reasoning using a perception-action feedback loop to achieve local goals \cite{mariani2024agents}. The true potential, however, lies in the \textit{Distributed Intelligence} that emerges from their interactions, enriching collective knowledge and enabling collaborative problem-solving \cite{burattini2025distributing, yu2024internet}. Therefore, a potential research direction is developing new software architectures and governance models that support these federations, especially by embracing emerging AI paradigms.

\subsubsection{Agentic AI and LLM-empowered Federated DT Ecosystems}

Despite their rapid adoption, most DTs remain limited in autonomy and reasoning. Earlier efforts partially addressed these gaps through agent-based cognitive DTs \cite{9283357}. Generative AI, particularly Large Language Models (LLMs) \cite{liu2025survey}, introduces a new paradigm for enhancing DTs as intelligent agents in federated environments. These advancements reduce reliance on domain experts and support dynamic simulations. LLMs combined with systems like Dynamic Data-Driven Applications Systems (DDDAS) can offer explainable reasoning and contextual decision support by integrating domain knowledge, improving operations in complex domains \cite{zhang2024large}. By expanding the cognitive DT spectrum (perception, reasoning, decision-making) using techniques such as Retrieval Augmented Generation (RAG) and Chain-of-Thought \cite{liu2025survey}, this integration positions DTs as proactive, \textit{agentic} entities, opening research directions in AI-driven federated collaboration.

\subsubsection{Technology-Enabled and Emerging Governance Models}
As established in Section \ref{rq1_fdt}, the lack of practical mechanisms for implementing governance is a significant barrier to the deployment of federated DT ecosystems. In addition to drawing on Digital Platform Ecosystems, future research must also explore technology-driven and socio-technical perspectives. Promising directions envision AI-enabled monitoring to detect threats, while leveraging blockchain for automated enforcement, transparency, and trust via smart contracts \cite{wang2023survey, kanawade2024blockchain}. Additionally, to mitigate disputes and vulnerabilities inherent in multi-stakeholder systems, investigating the impact of socio-technical influences on modelling governance frameworks is a potential research direction. This includes exploring perspectives for self-governance, external governance, and co-governance applied to federated DTs for complex multi-stakeholder interactions \cite{gorwa2019platform, mukhopadhyay2019orchestration}.

\subsubsection{Collaborative Strategies and Business Models}

Collaborative strategies in federated DTs enhance competitiveness by integrating diverse stakeholders (manufacturers, suppliers, and customers) in cross-domain federations (e.g., supply chains, smart cities), accelerated by AI, edge computing, and blockchain \cite{tripathi2024stakeholders, council_lamb_2022_how}. However, obstacles such as technological dependence and data uncertainty must be mitigated through effective stakeholder communication, transparent data sharing, incentive models, and servitization strategies \cite{reim2023enabling}. Aligned with this, Federated DTs also envision novel business models (e.g., Business-to-Consumer (B2C), DT-as-a-service, Virtual Economy) by augmenting cyber-physical services for end users \cite{larsen2024engineering, Schmitt2023}. This vision of translating technological potential into economic realisation points to a future where collaboration drives innovation, standards, and sustainability, guiding policymakers and industry \cite{bennett2023towards}.

\section{Discussion and Conclusions}
\label{conclusions}

This Systematic Literature Review navigated the fragmented and complex research landscape of interconnected DT Ecosystems, a field characterised by a plethora of often overlapping terminology. Our primary objective was to understand and clarify the specific characteristics of federated DT Ecosystems, which we posit as a powerful, potentially transformative paradigm capable of integrating diverse contributions from DT ecosystem frameworks. To achieve this, our methodology first involved a broad survey of the DT Ecosystem landscape to understand the current state, followed by a focus on the unique properties of federations. To formally ground this distinction, we adopted the principles of Federation of Systems (FoS) from SoS engineering, which provided a clear, unifying lens for our analysis. For this reason, we structured the survey around five key research questions. 

Based on our analysis to answer \textbf{RQ1}, we concluded that a federated DT Ecosystem is a multifaceted, socio-technical arrangement; its primary distinctive characteristic relative to traditional interconnected DT Ecosystems lies in the \textit{operational and managerial independence} of its constituent twins. This core trait is a key differentiator (as evidenced in conventional federated systems, Section \ref{sub:federated_systems}) and confirms that federation denotes a broad design space, extending beyond FL to encompass sophisticated functionalities such as federated simulations and distributed decision-making. Crucially, this stakeholder autonomy makes explicit the essential role of governance. This SLR confirmed that, while distinct governance models were identified, leveraging insights from Digital Platform Ecosystems is suggested to establish a robust framework for addressing the socio-technical challenges associated with their practical implementation.

Once the key federated DT characteristics were identified, \textbf{RQ2} and \textbf{RQ3} explored how these foundations can be materialised. Our analysis for RQ2 revealed that, while a diversity of federated patterns and architectural styles has been conceptualised, significant gaps persist between these conceptual designs and scalable, real-world architectures required to address complex, dynamic peer-to-peer and hybrid federations. This gap extends to interoperability levels: while lower-level (Technical, Syntactic, Semantic) solutions dominate research, higher levels (Pragmatic, Dynamic, and Organisational), essential for advanced autonomous and socio-technical ecosystems, remain underexplored. In this context, given our broad survey strategy, we suggest that existing modular architectures from the broader DT Ecosystem landscape can inform these advances in federated designs. However, more research is needed to assess the feasibility across application domains and constrained environments. Similarly, our analysis for \textbf{RQ3} determined that no single technology is used for the implementation of a federated DT; instead, it implies a convergence of complementary stacks, leveraging IoT and networking as foundational layers, edge and cloud as a computational backbone, AI or MAS as enablers for distributed intelligence and Blockchain as a critical layer for decentralised trust and security.

In \textbf{RQ4}, we underscored the value of federated DTs by surveying applications across diverse domains, including manufacturing, smart cities, healthcare, and transportation. These examples illustrate the primary benefits of a federated approach: the ability to create high-value \textit{emergent} capabilities by combining heterogeneous, cross-organisational DTs while ensuring their autonomy. Finally, \textbf{RQ5} synthesised the overarching challenges and future directions. Our analysis confirms that the field is in its early stages, with most contributions still at the conceptual design (TRL 1) or prototype (TRL 2) stage and a few initiatives envisaging federated approaches at scale for real-world solutions. This highlights that the most significant barrier to federated DT ecosystems is not just technical but also socio-technical. Consequently, the future of federated DTs will be defined by research that moves beyond technical integration to establish theoretical foundations that inform design, advance \textit{Distributed Intelligence} with Agentic AI, and, most critically, develop practical mechanisms for multi-stakeholder value co-creation, through robust, diverse governance and sustainable business.

In conclusion, federated DT ecosystems are a sophisticated, multifaceted, socio-technical approach defined by the autonomy of their constituents. While stand-alone DTs provide significant value, this review confirms that a federated approach, enabled by trust, governance and interoperability, can amplify these outcomes by integrating domain expertise and advances in computing, data science, and emerging technologies. The potential future of federated DTs lies not only in ensuring better-connected autonomous DT systems but also in creating a fertile ground for the next generation of collaborative, intelligent, and resilient cyber-physical systems, capable of catalysing innovation to address large-scale global challenges.

\normalsize

\section{Acknowledgments}
This work was supported by the Research Institute of Trustworthy Autonomous Systems (RITAS), the SUSTech-University of Birmingham Joint PhD Programme, and the Guangdong Province Innovative and Entrepreneurial Team Programme (No. 2017ZT07X386). Christian Vergara-Marcillo and Georgios Theodoropoulos are corresponding authors.

\bibliographystyle{ACM-Reference-Format}
\bibliography{references}

@incollection{crespi2023digital,
  title={The Digital Twin: What and Why?},
  author={Crespi, Noel and Drobot, Adam T and Minerva, Roberto},
  booktitle={The Digital Twin},
  pages={3--20},
  year={2023},
  publisher={Springer}
}

@misc{consortium_report,
title = {Digital Twins: a framework that unlocks business value and enables digital transformation at scale}, 
url = {https://www.digitaltwinconsortium.org/2024/04/digital-twins-a-framework-that-unlocks-business-value-and-enables-digital-transformation-at-scale/},
author = {Digital Twin Consortium},
year = {2025},
note = {Accessed: 2025-05-01}}

@article{tang2024roadmap,
  title={A roadmap for the development of human body digital twins},
  author={Tang, Chenyu and Yi, Wentian and Occhipinti, Edoardo and Dai, Yanning and Gao, Shuo and Occhipinti, Luigi G},
  journal={Nature Reviews Electrical Engineering},
  volume={1},
  number={3},
  pages={199--207},
  year={2024},
  publisher={Nature Publishing Group UK London}
}

@article{zhang2022knowledge,
author = {Zhang, Nan and Bahsoon, Rami and Tziritas, Nikos and Theodoropoulos, Georgios},
title = {Knowledge Equivalence in Digital Twins of Intelligent Systems},
year = {2024},
issue_date = {January 2024},
publisher = {Association for Computing Machinery},
address = {New York, NY, USA},
volume = {34},
number = {1},
issn = {1049-3301},
url = {https://doi.org/10.1145/3635306},
doi = {10.1145/3635306},
journal = {ACM Trans. Model. Comput. Simul.},
month = {jan},
articleno = {3},
numpages = {37},
}

@misc{destinE,
title = {Destination Earth},   
url = {https://destination-earth.eu/},   
author = {European Union (EU)},     
note = {Accessed on Feb 15, 2024}}

@article{kitchenham2013systematic,
  title={A systematic review of systematic review process research in software engineering},
  author={Kitchenham, Barbara and Brereton, Pearl},
  journal={Information and software technology},
  volume={55},
  number={12},
  pages={2049--2075},
  year={2013},
  publisher={Elsevier}
}

@inproceedings{wohlin2014guidelines,
  title={Guidelines for snowballing in systematic literature studies and a replication in software engineering},
  author={Wohlin, Claes},
  booktitle={Proceedings of the 18th international conference on evaluation and assessment in software engineering},
  pages={1--10},
  year={2014}
}

@article{wu2021digital,
  title={Digital twin networks: A survey},
  author={Wu, Yiwen and Zhang, Ke and Zhang, Yan},
  journal={IEEE Internet of Things Journal},
  volume={8},
  number={18},
  pages={13789--13804},
  year={2021},
  publisher={IEEE}
}

@article{ricci2022web,
  title={Web of digital twins},
  author={Ricci, Alessandro and Croatti, Angelo and Mariani, Stefano and Montagna, Sara and Picone, Marco},
  journal={ACM Transactions on Internet Technology},
  volume={22},
  number={4},
  pages={1--30},
  year={2022},
  publisher={ACM New York, NY}
}

@article{wang2023survey,
  title={A survey on digital twins: Architecture, enabling technologies, security and privacy, and future prospects},
  author={Wang, Yuntao and Su, Zhou and Guo, Shaolong and Dai, Minghui and Luan, Tom H and Liu, Yiliang},
  journal={IEEE Internet of Things Journal},
  volume={10},
  number={17},
  pages={14965--14987},
  year={2023},
  publisher={IEEE}
}

@inproceedings{reiche2021digital,
  title={The digital twin of a system: A structure for networks of digital twins},
  author={Reiche, Leif-Thore and Gundlach, Claas Steffen and Mewes, Gian Frederik and Fay, Alexander},
  booktitle={2021 26th IEEE International Conference on Emerging Technologies and Factory Automation (ETFA)},
  pages={1--8},
  year={2021},
  organization={IEEE}
}

@inproceedings{kuruppuarachchi2022architecture,
  title={An architecture for composite digital twin enabling collaborative digital ecosystems},
  author={Kuruppuarachchi, Pasindu and Rea, Susan and McGibney, Alan},
  booktitle={2022 IEEE 25th International Conference on Computer Supported Cooperative Work in Design (CSCWD)},
  pages={980--985},
  year={2022},
  organization={IEEE}
}

@article{kuruppuarachchi2023trusted,
  title={Trusted and secure composite digital twin architecture for collaborative ecosystems},
  author={Kuruppuarachchi, Pasindu Manisha and Rea, Susan and McGibney, Alan},
  journal={IET Collaborative Intelligent Manufacturing},
  volume={5},
  number={1},
  pages={e12070},
  year={2023},
  publisher={Wiley Online Library}
}

@article{jia2022simple,
  title={From simple digital twin to complex digital twin Part I: A novel modeling method for multi-scale and multi-scenario digital twin},
  author={Jia, Wenjie and Wang, Wei and Zhang, Zhenzu},
  journal={Advanced Engineering Informatics},
  volume={53},
  pages={101706},
  year={2022},
  publisher={Elsevier}
}

@article{pang2021collaborative,
  title={Collaborative city digital twin for the COVID-19 pandemic: A federated learning solution},
  author={Pang, Junjie and Huang, Yan and Xie, Zhenzhen and Li, Jianbo and Cai, Zhipeng},
  journal={Tsinghua science and technology},
  volume={26},
  number={5},
  pages={759--771},
  year={2021},
  publisher={TUP}
}

@article{hui2022collaboration,
  title={Collaboration as a Service: Digital-Twin-Enabled Collaborative and Distributed Autonomous Driving},
  author={Hui, Yilong and Ma, Xiaoqing and Su, Zhou and Cheng, Nan and Yin, Zhisheng and Luan, Tom H and Chen, Ye},
  journal={IEEE Internet of Things Journal},
  volume={9},
  number={19},
  pages={18607--18619},
  year={2022},
  publisher={IEEE}
}

@article{jeong2022digital,
  title={Digital Twin: Technology evolution stages and implementation layers with technology elements},
  author={Jeong, Deuk-Young and Baek, Myung-Sun and Lim, Tae-Beom and Kim, Yong-Woon and Kim, Se-Han and Lee, Yong-Tae and Jung, Woo-Sug and Lee, In-Bok},
  journal={IEEE Access},
  volume={10},
  pages={52609--52620},
  year={2022},
  publisher={IEEE}
}

@inproceedings{song2019ieee,
  title={IEEE 1451 smart sensor digital twin federation for IoT/CPS research},
  author={Song, Eugene Y and Burns, Martin and Pandey, Abhinav and Roth, Thomas},
  booktitle={2019 IEEE sensors applications symposium (SAS)},
  pages={1--6},
  year={2019},
  organization={IEEE}
}

@inproceedings{lombardo2022digital,
  title={Digital twins federation for remote medical care of de-hospitalized patients},
  author={Lombardo, Alfio and Ricci, Carmelo},
  booktitle={2022 IEEE International Conference on Pervasive Computing and Communications Workshops and other Affiliated Events (PerCom Workshops)},
  pages={718--723},
  year={2022},
  organization={IEEE}
}

@article{dietz2020digital,
  title={Digital Twin: Empowering Enterprises Towards a System-of-Systems Approach: M. Dietz and G. Pernul},
  author={Dietz, Marietheres and Pernul, G{\"u}nther},
  journal={Business \& Information Systems Engineering},
  volume={62},
  number={2},
  pages={179--184},
  year={2020},
  publisher={Springer}
}

@article{bennett2023towards,
  title={Towards ecosystems of connected digital twins to address global challenges},
  author={Bennett, Hayley and Birkin, Mark and Ding, Jennifer and Duncan, Andrew and Engin, Zeynep},
  year={2023},
  publisher={Zenodo},
doi = {10.5281/zenodo.7840266}
}

@article{klar2023digital,
  title={Digital Twins' Maturity: The Need for Interoperability},
  author={Klar, Robert and Arvidsson, Niklas and Angelakis, Vangelis},
  journal={IEEE Systems Journal},
  year={2023},
  publisher={IEEE}
}

@article{grieves2017digital,
  title={Digital twin: Mitigating unpredictable, undesirable emergent behavior in complex systems},
  author={Grieves, Michael and Vickers, John},
  journal={Transdisciplinary perspectives on complex systems: New findings and approaches},
  pages={85--113},
  year={2017},
  publisher={Springer}
}

@article{tao2018digital,
  title={Digital twin in industry: State-of-the-art},
  author={Tao, Fei and Zhang, He and Liu, Ang and Nee, Andrew YC},
  journal={IEEE Transactions on industrial informatics},
  volume={15},
  number={4},
  pages={2405--2415},
  year={2018},
  publisher={IEEE}
}

@article{nativi2021digital,
  title={Digital ecosystems for developing digital twins of the earth: The destination earth case},
  author={Nativi, Stefano and Mazzetti, Paolo and Craglia, Max},
  journal={Remote Sensing},
  volume={13},
  number={11},
  pages={2119},
  year={2021},
  publisher={MDPI}
}

@article{ricci2021pervasive,
  title={Pervasive and connected digital twins—a vision for digital health},
  author={Ricci, Alessandro and Croatti, Angelo and Montagna, Sara},
  journal={IEEE Internet Computing},
  volume={26},
  number={5},
  pages={26--32},
  year={2021},
  publisher={IEEE}
}

@techreport{keele2007guidelines,
  title={Guidelines for performing systematic literature reviews in software engineering},
  author={Keele, Staffs and others},
  year={2007},
  institution={Technical report, ver. 2.3 ebse technical report. ebse}
}

@article{maier1998architecting,
  title={Architecting principles for systems-of-systems},
  author={Maier, Mark W},
  journal={Systems Engineering: The Journal of the International Council on Systems Engineering},
  volume={1},
  number={4},
  pages={267--284},
  year={1998},
  publisher={Wiley Online Library}
}

@article{lluch2019architecting,
  title={Architecting federations of systems: A framework for capturing synergy},
  author={Lluch, Ignasi and Golkar, Alessandro},
  journal={Systems Engineering},
  volume={22},
  number={4},
  pages={295--312},
  year={2019},
  publisher={Wiley Online Library}
}

@article{sage2001systems,
  title={On the systems engineering and management of systems of systems and federations of systems},
  author={Sage, Andrew P and Cuppan, Christopher D},
  journal={Information knowledge systems management},
  volume={2},
  number={4},
  pages={325--345},
  year={2001},
  publisher={IOS Press}
}

@book{krygiel1999behind,
  title={Behind the wizard's curtain: An integration environment for a system of systems},
  author={Krygiel, Annette J},
  year={1999},
  publisher={National Defense University}
}

@article{handy1992balancing,
  title={Balancing corporate power: A new federalist paper.},
  author={Handy, Charles},
  journal={Harvard business review},
  volume={70},
  number={6},
  pages={59--72},
  year={1992}
}

@article{sheth1990federated,
  title={Federated database systems for managing distributed, heterogeneous, and autonomous databases},
  author={Sheth, Amit P and Larson, James A},
  journal={ACM Computing Surveys (CSUR)},
  volume={22},
  number={3},
  pages={183--236},
  year={1990},
  publisher={ACM New York, NY, USA}
}

@article{lee2020nist,
  title={The NIST cloud federation reference architecture 5},
  author={Lee, Craig A and Bohn, Robert B and Michel, Martial and Delaitre, A and Stivalet, B and Black, PE},
  journal={NIST Special Publication},
  volume={500},
  pages={332},
  year={2020}
}

@article{hakiri2024comprehensive,
  title={A comprehensive survey on digital twin for future networks and emerging Internet of Things industry},
  author={Hakiri, Akram and Gokhale, Aniruddha and Yahia, Sadok Ben and Mellouli, Nedra},
  journal={Computer Networks},
  pages={110350},
  year={2024},
  publisher={Elsevier}
}

@article{khan2023federated,
  title={Federated learning for digital twin-based vehicular networks: Architecture and challenges},
  author={Khan, Latif U and Mustafa, Ehzaz and Shuja, Junaid and Rehman, Faisal and Bilal, Kashif and Han, Zhu and Hong, Choong Seon},
  journal={IEEE Wireless Communications},
  year={2023},
  publisher={IEEE}
}

@inproceedings{gupta2021hierarchical,
  title={Hierarchical federated learning based anomaly detection using digital twins for smart healthcare},
  author={Gupta, Deepti and Kayode, Olumide and Bhatt, Smriti and Gupta, Maanak and Tosun, Ali Saman},
  booktitle={2021 IEEE 7th International Conference on Collaboration and Internet Computing (CIC)},
  pages={16--25},
  year={2021},
  organization={IEEE}
}

@article{kairouz2021advances,
  title={Advances and open problems in federated learning},
  author={Kairouz, Peter and McMahan, H Brendan and Avent, Brendan and Bellet, Aur{\'e}lien and Bennis, Mehdi and Bhagoji, Arjun Nitin and Bonawitz, Kallista and Charles, Zachary and Cormode, Graham and Cummings, Rachel and others},
  journal={Foundations and Trends{\textregistered} in Machine Learning},
  volume={14},
  number={1--2},
  pages={1--210},
  year={2021},
  publisher={Now Publishers, Inc.}
}

@article{riley2004federated,
  title={A federated approach to distributed network simulation},
  author={Riley, George F and Ammar, Mostafa H and Fujimoto, Richard M and Park, Alfred and Perumalla, Kalyan and Xu, Donghua},
  journal={ACM Transactions on Modeling and Computer Simulation (TOMACS)},
  volume={14},
  number={2},
  pages={116--148},
  year={2004},
  publisher={ACM New York, NY, USA}
}

@article{assis2016survey,
  title={A survey on cloud federation architectures: Identifying functional and non-functional properties},
  author={Assis, Marcio RM and Bittencourt, Luiz Fernando},
  journal={Journal of Network and Computer Applications},
  volume={72},
  pages={51--71},
  year={2016},
  publisher={Elsevier}
}

@misc{damjanovic2020governance,
  title={Governance Mechanisms for Federated Digital Platform Ecosystems},
  author={Damjanovic-Behrendt, Violeta and Behrendt, Wernher},
  year={2020}
}

@article{picone2023flexible,
  title={A flexible and modular architecture for edge digital twin: Implementation and evaluation},
  author={Picone, Marco and Mamei, Marco and Zambonelli, Franco},
  journal={ACM Transactions on Internet of Things},
  volume={4},
  number={1},
  pages={1--32},
  year={2023},
  publisher={ACM New York, NY}
}

@article{mariani2024agents,
  title={Agents and digital twins for the engineering of cyber-physical systems: opportunities, and challenges},
  author={Mariani, Stefano and Picone, Marco and Ricci, Alessandro},
  journal={Annals of Mathematics and Artificial Intelligence},
  volume={92},
  number={4},
  pages={953--974},
  year={2024},
  publisher={Springer}
}

@article{reinpold2024systematic,
  title={Systematic comparison of software agents and Digital Twins: differences, similarities, and synergies in industrial production},
  author={Reinpold, Lasse M and Wagner, Lukas P and Gehlhoff, Felix and Ramonat, Malte and Kilthau, Maximilian and Gill, Milapji S and Reif, Jonathan T and Henkel, Vincent and Scholz, Lena and Fay, Alexander},
  journal={Journal of Intelligent Manufacturing},
  pages={1--36},
  year={2024},
  publisher={Springer}
}

@inproceedings{borth2019digital,
  title={Digital twin strategies for SoS 4 challenges and 4 architecture setups for digital twins of SoS},
  author={Borth, Michael and Verriet, Jacques and Muller, Gerrit},
  booktitle={2019 14th annual conference system of systems engineering (SoSE)},
  pages={164--169},
  year={2019},
  organization={IEEE}
}

@article{yu2024internet,
  title={Internet of Federated Digital Twins: Connecting Twins Beyond Borders for Society 5.0},
  author={Yu, Tao and Li, Zongdian and Hashash, Omar and Sakaguchi, Kei and Saad, Walid and Debbah, Merouane},
  journal={IEEE Internet of Things Magazine},
  year={2024},
  publisher={IEEE}
}

@article{lu2020developing,
  title={Developing a digital twin at building and city levels: Case study of West Cambridge campus},
  author={Lu, Qiuchen and Parlikad, Ajith Kumar and Woodall, Philip and Don Ranasinghe, Gishan and Xie, Xiang and Liang, Zhenglin and Konstantinou, Eirini and Heaton, James and Schooling, Jennifer},
  journal={Journal of Management in Engineering},
  volume={36},
  number={3},
  pages={05020004},
  year={2020},
  publisher={American Society of Civil Engineers}
}

@article{aziz2023distributed,
  title={Distributed Digital Twins as Proxies-Unlocking Composability \& Flexibility for Purpose-Oriented Digital Twins},
  author={Aziz, Abdullah and Chouhan, Shailesh Singh and Schel{\'e}n, Olov and Bodin, Ulf},
  journal={IEEE Access},
  year={2023},
  publisher={IEEE}
}

@incollection{utku2023digital,
  title={Digital twin applications for smart and connected cities},
  author={Utku, Durdu Hakan and Catak, Ferhat Ozgur and Kuzlu, Murat and Sarp, Salih and Jovanovic, Vukica and Cali, Umit and Zohrabi, Nasibeh},
  booktitle={Digital twin driven intelligent systems and emerging metaverse},
  pages={141--154},
  year={2023},
  publisher={Springer}
}

@inproceedings{longo2022distributed,
  title={Distributed Simulation for Digital Twins: an Application to Support the Autonomous Robotics for the Extended Ship},
  author={Longo, Francesco and Padovano, Antonio and Caputi, Lorenzo and Gatti, Gianluca and Fragiacomo, Petronilla and D’Augusta, Virginia and Talarico, Simone},
  booktitle={2022 IEEE/ACM 26th International Symposium on Distributed Simulation and Real Time Applications (DS-RT)},
  pages={179--186},
  year={2022},
  organization={IEEE}
}

@article{adu2023collaborative,
  title={Collaborative Digital Twins: The Case of the Energy Communities},
  author={Adu-Kankam, Kankam O and Camarinha-Matos, Lu{\'\i}s M},
  journal={SN Computer Science},
  volume={4},
  number={5},
  pages={664},
  year={2023},
  publisher={Springer}
}

@article{reim2023enabling,
  title={Enabling collaboration on digital platforms: a study of digital twins},
  author={Reim, Wiebke and Andersson, Ebba and Eckerwall, Kajsa},
  journal={International Journal of Production Research},
  volume={61},
  number={12},
  pages={3926--3942},
  year={2023},
  publisher={Taylor \& Francis}
}

@article{tripathi2024stakeholders,
  title={Stakeholders collaborations, challenges and emerging concepts in digital twin ecosystems},
  author={Tripathi, Nirnaya and Hietala, Heidi and Xu, Yueqiang and Liyanage, Reshani},
  journal={Information and Software Technology},
  pages={107424},
  year={2024},
  publisher={Elsevier}
}

@article{van2023interconnected,
  title={Interconnected digital twins and the future of digital manufacturing: Insights from a Delphi study},
  author={Van Dyck, Marc and L{\"u}ttgens, Dirk and Piller, Frank T and Brenk, Sebastian},
  journal={Journal of Product Innovation Management},
  volume={40},
  number={4},
  pages={475--505},
  year={2023},
  publisher={Wiley Online Library}
}

@article{mukhopadhyay2019orchestration,
  title={Orchestration and governance in digital platform ecosystems: a literature review and trends},
  author={Mukhopadhyay, Sandip and Bouwman, Harry},
  journal={Digital Policy, Regulation and Governance},
  volume={21},
  number={4},
  pages={329--351},
  year={2019},
  publisher={Emerald Publishing Limited}
}

@article{de2018digital,
  title={The digital platform: a research agenda},
  author={De Reuver, Mark and S{\o}rensen, Carsten and Basole, Rahul C},
  journal={Journal of information technology},
  volume={33},
  number={2},
  pages={124--135},
  year={2018},
  publisher={SAGE Publications Sage UK: London, England}
}

@techreport{budiardjo2021digital,
  title={Digital twin system interoperability framework},
  author={Budiardjo, Anto and Migliori, Doug},
  year={2021},
  institution={Tech. rep. Digital Twin Consortium, East Lansing, Michigan}
}

@article{hetherington2020pathway,
  title={The pathway towards an information management framework-A ‘commons’ for digital built britain},
  author={Hetherington, James and West, Matthew},
  year={2020},
  publisher={CDBB}
}

@article{ahmadi2021networked,
  title={Networked twins and twins of networks: An overview on the relationship between digital twins and 6G},
  author={Ahmadi, Hamed and Nag, Avishek and Khar, Zaheer and Sayrafian, Kamran and Rahardja, Susanto},
  journal={IEEE Communications Standards Magazine},
  volume={5},
  number={4},
  pages={154--160},
  year={2021},
  publisher={IEEE}
}

@article{zhou2023federated,
  title={A federated digital twin framework for uavs-based mobile scenarios},
  author={Zhou, Longyu and Leng, Supeng and Wang, Qing},
  journal={IEEE Transactions on Mobile Computing},
  volume={23},
  number={6},
  pages={7377--7393},
  year={2023},
  publisher={IEEE}
}

@inproceedings{calisesi2024federated,
  title={A Federated Architecture for Digital Twins in Automotive: An Integrated Solution for Vehicles, Drivers and Road Environments},
  author={Calisesi, Elisa and Kaya, Ozlem and Melis, Andrea and Girau, Roberto},
  booktitle={Proceedings of the 2024 International Conference on Information Technology for Social Good},
  pages={181--187},
  year={2024}
}

@article{gautam2024blockchain,
  title={Blockchain Assisted Intra-Twin and Inter-Twin Authentication Scheme for Vehicular Digital Twin System},
  author={Gautam, Deepika and Thakur, Garima and Kumar, Pankaj and Das, Ashok Kumar and Park, Youngho},
  journal={IEEE Transactions on Intelligent Transportation Systems},
  year={2024},
  publisher={IEEE}
}

@inproceedings{burattini2023ecosystem,
  title={An ecosystem of digital twins for operating room management},
  author={Burattini, Samuele and Montagna, Sara and Croatti, Angelo and Gentili, Nicola and Ricci, Alessandro and Leonardi, Laura and Pandolfini, Serafino and Tosi, Sofia},
  booktitle={2023 IEEE 36th International Symposium on Computer-Based Medical Systems (CBMS)},
  pages={770--775},
  year={2023},
  organization={IEEE}
}

@article{lehtola2022digital,
  title={Digital twin of a city: Review of technology serving city needs},
  author={Lehtola, Ville V and Koeva, Mila and Elberink, Sander Oude and Raposo, Paulo and Virtanen, Juho-Pekka and Vahdatikhaki, Faridaddin and Borsci, Simone},
  journal={International Journal of Applied Earth Observation and Geoinformation},
  volume={114},
  pages={102915},
  year={2022},
  publisher={Elsevier}
}

@article{wu2024advancing,
  title={Advancing Intra and Inter-City Urban Digital Twins: An Updated Review},
  author={Wu, Tim Guangyu and Guan, ChengHe},
  journal={Journal of Planning Education and Research},
  pages={0739456X241260887},
  year={2024},
  publisher={SAGE Publications Sage CA: Los Angeles, CA}
}

@article{human2023design,
  title={A design framework for a system of digital twins and services},
  author={Human, Carlo and Basson, AH and Kruger, Karel},
  journal={Computers in Industry},
  volume={144},
  pages={103796},
  year={2023},
  publisher={Elsevier}
}

@article{lippi2023enabling,
  title={Enabling causality learning in smart factories with hierarchical digital twins},
  author={Lippi, Marco and Martinelli, Matteo and Picone, Marco and Zambonelli, Franco},
  journal={Computers in Industry},
  volume={148},
  pages={103892},
  year={2023},
  publisher={Elsevier}
}

@article{villani2024digital,
  title={A digital twin driven human-centric ecosystem for industry 5.0},
  author={Villani, Valeria and Picone, Marco and Mamei, Marco and Sabattini, Lorenzo},
  journal={IEEE Transactions on Automation Science and Engineering},
  volume={22},
  pages={11291--11303},
  year={2024},
  publisher={IEEE}
}

@inproceedings{alom2021dynamic,
  title={Dynamic management of identity federations using blockchain},
  author={Alom, Ifteher and Eshita, Romana Mahjabin and Harun, Anam Ibna and Ferdous, Md Sadek and Shuhan, Mirza Kamrul Bashar and Chowdhury, Mohammad Jabed M and Rahman, Mohammad Shahidur},
  booktitle={2021 IEEE International Conference on Blockchain and Cryptocurrency (ICBC)},
  pages={1--9},
  year={2021},
  organization={IEEE}
}

@inproceedings{platenius2019interoperable,
  title={Interoperable digital twins in IIoT systems by transformation of information models: A case study with asset administration shell},
  author={Platenius-Mohr, Marie and Malakuti, Somayeh and Gr{\"u}ner, Sten and Goldschmidt, Thomas},
  booktitle={Proceedings of the 9th International Conference on the Internet of Things},
  pages={1--8},
  year={2019}
}

@misc{dt_ndtp_cbb,
title = {National Digital Twin Programme}, 
url = {https://digitaltwinhub.co.uk/ndtp/},
author = {Digital Twin Hub},
year = {2025},
note = {Accessed: 2025-05-01}}

@article{gu2024systematic,
  title={A systematic overview of data federation systems},
  author={Gu, Zhenzhen and Corcoglioniti, Francesco and Lanti, Davide and Mosca, Alessandro and Xiao, Guohui and Xiong, Jing and Calvanese, Diego},
  journal={Semantic Web},
  volume={15},
  number={1},
  pages={107--165},
  year={2024},
  publisher={SAGE Publications, Sage UK: London, England}
}

@inproceedings{kewley2008federated,
  title={Federated simulations for systems of systems integration},
  author={Kewley, Robert and Cook, James and Goerger, Niki and Henderson, Dale and Teague, Edward},
  booktitle={2008 Winter Simulation Conference},
  pages={1121--1129},
  year={2008},
  organization={IEEE}
}

@article{international2019iso,
  title={ISO/IEC 21823-1: 2019 Internet of Things (IoT)-Interoperability for IoT Systems-Part 1: Framework’},
  author={International Electrotechnical Commission and others},
  journal={International Standards Organization. https://www. iso. org/standard/71885. html},
  year={2019}
}

@article{liu2022state,
  title={State-of-the-art survey on digital twin implementations},
  author={Liu, YK and Ong, SK and Nee, AYC},
  journal={Advances in Manufacturing},
  volume={10},
  number={1},
  pages={1--23},
  year={2022},
  publisher={Springer}
}

@article{hu2021digital,
  title={Digital twin: A state-of-the-art review of its enabling technologies, applications and challenges},
  author={Hu, Weifei and Zhang, Tongzhou and Deng, Xiaoyu and Liu, Zhenyu and Tan, Jianrong},
  journal={Journal of Intelligent Manufacturing and Special Equipment},
  volume={2},
  number={1},
  pages={1--34},
  year={2021},
  publisher={Emerald Publishing Limited}
}

@misc{ibm_iot,
  author       = {{IBM}},
  title        = {What is the {Internet of Things (IoT)}?},
  howpublished = {\url{https://www.ibm.com/think/topics/internet-of-things}},
  year         = {2024},
  note         = {Accessed: May. 22, 2025}
}

@standard{iso2020dis,
  title        = {{Automation Systems and Integration --- Digital Twin Framework for Manufacturing --- Part 1: Overview and General Principles}},
  organization = {{ISO}},
  type         = {International Standard},
  number       = {23247-1:2021},
  address      = {Geneva, Switzerland},
  month        = oct,
  year         = {2021},
  url          = {https://www.iso.org/standard/75066.html}
}

@ARTICLE{5553440,
  author={},
  journal={IEEE Std 1516-2010 (Revision of IEEE Std 1516-2000)}, 
  title={IEEE Standard for Modeling and Simulation (M\&S) High Level Architecture (HLA)-- Framework and Rules}, 
  year={2010},
  volume={},
  number={},
  pages={1-38},
  doi={10.1109/IEEESTD.2010.5553440}}

@article{badirova2023survey,
  title={A survey on identity and access management for cross-domain dynamic users: issues, solutions, and challenges},
  author={Badirova, Aytaj and Dabbaghi, Shirin and Moghaddam, Faraz Fatemi and Wieder, Philipp and Yahyapour, Ramin},
  journal={IEEE Access},
  volume={11},
  pages={61660--61679},
  year={2023},
  publisher={IEEE}
}

@article{lee2023decentralized,
  title={Decentralized governance and artificial intelligence policy with blockchain-based voting in federated learning},
  author={Lee, C Alisdair and Chow, KM and Chan, H Anthony and Lun, Daniel Pak-Kong},
  journal={Frontiers in Research Metrics and Analytics},
  volume={8},
  pages={1035123},
  year={2023},
  publisher={Frontiers Media SA}
}

@article{purcell2023digital,
  title={Digital Twins in agriculture: challenges and opportunities for environmental sustainability},
  author={Purcell, Warren and Neubauer, Thomas and Mallinger, Kevin},
  journal={Current Opinion in Environmental Sustainability},
  volume={61},
  pages={101252},
  year={2023},
  publisher={Elsevier}
}

@inproceedings{bucaioni2025multi,
  title={Multi-Partner Project: A Model-Driven Engineering Framework for Federated Digital Twins of Industrial Systems (MATISSE)},
  author={Bucaioni, Alessio and Eramo, Romina and Berardinelli, Luca and Bruneliere, Hugo and Combemale, Beno{\^\i}t and Khelladi, Djamel Eddine and Muttillo, Vittoriano and Sadovykh, Andrey and Wimmer, Manuel},
  booktitle={Design, Automation and Test in Europe Conference (DATE 2025)},
  year={2025}
}

@inproceedings{10.1145/3615979.3662152,
author = {Vergara, Christian Roberto and Theodoropoulos, Georgios and Bahsoon, Rami and Yanez, Wendy and Tziritas, Nikos},
title = {Federated Digital Twins as an Enabling Technology for Collaborative Decision-Making},
year = {2024},
isbn = {9798400703638},
publisher = {Association for Computing Machinery},
address = {New York, NY, USA},
url = {https://doi.org/10.1145/3615979.3662152},
doi = {10.1145/3615979.3662152},
booktitle = {Proceedings of the 38th ACM SIGSIM Conference on Principles of Advanced Discrete Simulation},
pages = {67–68},
numpages = {2},
location = {Atlanta, GA, USA},
series = {SIGSIM-PADS '24}
}

@INPROCEEDINGS{10305745,
  author={Vergara, Christian and Bahsoon, Rami and Theodoropoulos, Georgios and Yanez, Wendy and Tziritas, Nikos},
  booktitle={2023 IEEE/ACM 27th International Symposium on Distributed Simulation and Real Time Applications (DS-RT)}, 
  title={Federated Digital Twin}, 
  year={2023},
  volume={},
  number={},
  pages={115-116},
  doi={10.1109/DS-RT58998.2023.00027}}

@article{heimbigner1985federated,
  title={A federated architecture for information management},
  author={Heimbigner, Dennis and McLeod, Dennis},
  journal={ACM Transactions on Information Systems (TOIS)},
  volume={3},
  number={3},
  pages={253--278},
  year={1985},
  publisher={ACM New York, NY, USA}
}

@inproceedings{giulianelli2024engineering,
  title={Engineering Interoperable Ecosystems of Digital Twins: A Web-based Approach},
  author={Giulianelli, Andrea and Burattini, Samuele and Ciortea, Andrei and Ricci, Alessandro},
  booktitle={Proceedings of the ACM/IEEE 27th International Conference on Model Driven Engineering Languages and Systems},
  pages={476--485},
  year={2024}
}

@article{bellavista2024entanglement,
  title={An entanglement-aware middleware for digital twins},
  author={Bellavista, Paolo and Bicocchi, Nicola and Fogli, Mattia and Giannelli, Carlo and Mamei, Marco and Picone, Marco},
  journal={ACM Transactions on Internet of Things},
  volume={5},
  number={4},
  pages={1--25},
  year={2024},
  publisher={ACM New York, NY}
}

@article{bolton2018gemini,
  title={Gemini principles},
  author={Bolton, Alexandra and Butler, Lorraine and Dabson, Ian and Enzer, Mark and Evans, Matthew and Fenemore, Tim and Harradence, Fergus and Keaney, Emily and Kemp, Anne and Luck, Alexandra and others},
  year={2018},
  publisher={CDBB}
}

@INPROCEEDINGS{9283357,
  author={Zhang, Nan and Bahsoon, Rami and Theodoropoulos, Georgios},
  booktitle={2020 IEEE International Conference on Systems, Man, and Cybernetics (SMC)}, 
  title={Towards Engineering Cognitive Digital Twins with Self-Awareness}, 
  year={2020},
  volume={},
  number={},
  pages={3891-3891},
  doi={10.1109/SMC42975.2020.9283357}}

@techreport{kazman2000atam,
  title={ATAM: Method for architecture evaluation},
  author={Kazman, Rick and Klein, Mark and Clements, Paul},
  year={2000},
  institution={Carnegie-Mellon Univ Pittsburgh PA Software Engineering Inst}
}

@article{medler1998brief,
  title={A brief history of connectionism},
  author={Medler, David A},
  journal={Neural computing surveys},
  volume={1},
  pages={18--72},
  year={1998},
  publisher={Citeseer}
}

@misc{virtual_singapore,
  author       = {Walker, Andy},
  title        = {{Singapore}'s digital twin -- from science fiction to hi-tech reality},
  howpublished = {Infrastructure Global. \url{https://infra.global/singapores-digital-twin-from-science-fiction-to-hi-tech-reality/}},
  month        = may,
  year         = {2023},
  note         = {Accessed: Jun. 10, 2025}
}

@misc{dtdl,
  author       = {{Microsoft}},
  title        = {{Digital Twins Definition Language (DTDL)}},
  howpublished = {GitHub repository. \url{https://github.com/Azure/opendigitaltwins-dtdl}},
  year         = {2024},
  note         = {Version 4 specification. Accessed: May. 22, 2025}
}

@inproceedings{praharaj2023hierarchical,
  title={Hierarchical Federated Transfer learning and Digital Twin Enhanced Secure Cooperative Smart Farming},
  author={Praharaj, Lopamudra and Gupta, Maanak and Gupta, Deepti},
  booktitle={2023 IEEE International Conference on Big Data (BigData)},
  pages={3304--3313},
  year={2023},
  organization={IEEE}
}

@inproceedings{zhang2024large,
  title={Large Language Models for Explainable Decisions in Dynamic Digital Twins},
  author={Zhang, Nan and Vergara-Marcillo, Christian and Diamantopoulos, Georgios and Shen, Jingran and Tziritas, Nikos and Bahsoon, Rami and Theodoropoulos, Georgios},
  booktitle={Dynamic Data Driven Applications Systems - 5th International Conference, {DDDAS} 2024},
  doi={10.1007/978-3-031-94895-4_8},
  year={2024},
  month=nov,
  address={New Brunswick, NJ, USA}
}

@misc{amazonDT,
title = {AWS IoT TwinMaker},   
url = {https://aws.amazon.com/iot-twinmaker/},   
author = {Amazon},
year = {2025},
note = {Accessed: 2025-05-01}}

@misc{edith_project,
  author       = {{EDITH Consortium}},
  title        = {{European Virtual Human Twin}},
  howpublished = {\url{https://www.edith-csa.eu/}},
  year         = {2025},
  note         = {European Commission Digital Europe Programme, Grant Agreement No. 101083771. Accessed: May 1, 2025}
}

@misc{dt_case_nvidia,
title = {Paving the Future of Factories with NVIDIA Omniverse Enterprise}, 
url = {https://www.nvidia.com/en-us/case-studies/paving-the-future-of-factories-with-nvidia-omniverse-enterprise/},
author = {NVIDIA},
year = {2025},
note = {Accessed: 2025-05-01}}

@standard{dt_iso_terminology,
  title        = {{Digital Twin --- Concepts and Terminology}},
  organization = {{ISO/IEC}},
  type         = {International Standard},
  number       = {30173:2023},
  address      = {Geneva, Switzerland},
  month        = nov,
  year         = {2023},
  url          = {https://www.iso.org/standard/81442.html}
}

@misc{microsoftDTs,
  author       = {{Microsoft}},
  title        = {{Azure Digital Twins} documentation},
  howpublished = {Microsoft Learn. \url{https://learn.microsoft.com/en-us/azure/digital-twins/}},
  year         = {2025},
  note         = {Accessed: May 1, 2025}
}

@article{pylianidis2021introducing,
  title={Introducing digital twins to agriculture},
  author={Pylianidis, Christos and Osinga, Sjoukje and Athanasiadis, Ioannis N},
  journal={Computers and Electronics in Agriculture},
  volume={184},
  pages={105942},
  year={2021},
  publisher={Elsevier}
}

@article{gorwa2019platform,
  title={What is platform governance?},
  author={Gorwa, Robert},
  journal={Information, communication \& society},
  volume={22},
  number={6},
  pages={854--871},
  year={2019},
  publisher={Taylor \& Francis}
}

@article{moretti2023federated,
  title={Federated data modeling for built environment digital twins},
  author={Moretti, Nicola and Xie, Xiang and Merino Garcia, Jorge and Chang, Janet and Kumar Parlikad, Ajith},
  journal={Journal of Computing in Civil Engineering},
  volume={37},
  number={4},
  pages={04023013},
  year={2023},
  publisher={American Society of Civil Engineers}
}

@article{conde2023collaboration,
  title={Collaboration of digital twins through linked open data: Architecture with fiware as enabling technology},
  author={Conde, Javier and Munoz-Arcentales, Andres and Alonso, {\'A}lvaro and Huecas, Gabriel and Salvach{\'u}a, Joaqu{\'\i}n},
  journal={IT Professional},
  volume={24},
  number={6},
  pages={41--46},
  year={2023},
  publisher={IEEE}
}

@incollection{kogut2025digital,
  title={Digital Twins for Urban Governance: General Desires, Expectations, Challenges},
  author={Kogut, Pavel and van der Heijden, Roland},
  booktitle={Decide Better: Open and Interoperable Local Digital Twins},
  pages={9--31},
  year={2025},
  publisher={Springer Nature Switzerland Cham}
}

@book{doi/10.2777/577767,
author = {European Commission and Directorate-General for Research and Innovation and Strazza, C. and Olivieri, N. and De Rose, A. and Stevens, T. and Peeters, L. and Tawil-Jamault, D. and Buna, M.},
title = {Technology readiness level – Guidance principles for renewable energy technologies – Final report},
publisher = {Publications Office},
year = {2017},
doi = {doi/10.2777/577767}}

@book{fitzgerald2024engineering,
  title={The engineering of digital twins},
  author={Fitzgerald, John and Gomes, Cl{\'a}udio and Larsen, Peter Gorm},
  year={2024},
  publisher={Springer}
}

@article{wang2024augmented,
  title={Augmented Intelligence in Smart Intersections: Local Digital Twins-Assisted Hybrid Autonomous Driving},
  author={Wang, Kui and Nonomura, Kazuma and Li, Zongdian and Yu, Tao and Sakaguchi, Kei and Hashash, Omar and Saad, Walid and She, Changyang and Li, Yonghui},
  journal={IEEE Transactions on Intelligent Vehicles},
  year={2024},
  publisher={IEEE}
}

@inproceedings{cavalcante2025exploring,
  title={Exploring Synergies and Challenges of System-of-Systems Digital Twins},
  author={Cavalcante, Everton and Batista, Thais and Oquendo, Flavio},
  booktitle={2025 IEEE 22nd International Conference on Software Architecture Companion (ICSA-C)},
  pages={190--196},
  year={2025},
  organization={IEEE}
}

@inproceedings{marah2024re,
  title={(Re-) Engineering Digital Twins Towards Federation: Vision and Roadmap},
  author={Marah, Hussein and Challenger, Moharram},
  booktitle={International Symposium on Leveraging Applications of Formal Methods},
  pages={60--81},
  year={2024},
  organization={Springer}
}

@inproceedings{gil2023modeling,
  title={A modeling approach for composed digital twins in cooperative systems},
  author={Gil, Santiago and Mikkelsen, Peter H and Tola, Daniella and Schou, Casper and Larsen, Peter G},
  booktitle={2023 IEEE 28th International Conference on Emerging Technologies and Factory Automation (ETFA)},
  pages={1--8},
  year={2023},
  organization={IEEE}
}

@inproceedings{mahoro2023articulating,
  title={Articulating data and control planes for the composition and synchronization of digital twins},
  author={Mahoro, Dan Freeman and Ledoux, Thomas and Hassan, Thomas and Coupaye, Thierry},
  booktitle={Proceedings of the 1st international workshop on middleware for digital twin},
  pages={13--18},
  year={2023}
}

@inproceedings{martinelli2024hierarchical,
  title={Hierarchical Digital Twin Ecosystem for Industrial Manufacturing Scenarios},
  author={Martinelli, Matteo and Zhang, Jingxi and Splettsto{\ss}er, Ann-Kathrin and Picone, Marco and Lippi, Marco and Wortmann, Andreas},
  booktitle={2024 50th Euromicro Conference on Software Engineering and Advanced Applications (SEAA)},
  pages={56--63},
  year={2024},
  organization={IEEE}
}

@inproceedings{fonseca2024exploring,
  title={Exploring Multi-access Edge Computing Federation for V2X scenarios in the Route 25 project},
  author={Fonseca, Jo{\~a}o and Santos, David and Vieira, Emanuel and Silva, Jo{\~a}o and Escaleira, Pedro and Rodriguez, Ricardo and Almeida, Jo{\~a}o and Quevedo, Jos{\'e} and Rito, Pedro and Parreira, Bruno and others},
  booktitle={2024 IEEE 22nd Mediterranean Electrotechnical Conference (MELECON)},
  pages={850--855},
  year={2024},
  organization={IEEE}
}

@inproceedings{bellavista2023measuring,
  title={Measuring digital twin entanglement in industrial internet of things},
  author={Bellavista, Paolo and Bicocchi, Nicola and Fogli, Mattia and Giannelli, Carlo and Mamei, Marco and Picone, Marco},
  booktitle={ICC 2023-IEEE International Conference on Communications},
  pages={5897--5903},
  year={2023},
  organization={IEEE}
}

@inproceedings{shi2024towards,
  title={Towards Scalable and Privacy-Preserving Data Sharing in Internet of Digital Twins},
  author={Shi, Xiangyu and Li, Guanjie and Luan, Tom H and Su, Zhou and Yu, Shui and Wu, Wen},
  booktitle={GLOBECOM 2024-2024 IEEE Global Communications Conference},
  pages={4126--4131},
  year={2024},
  organization={IEEE}
}

@article{liu2025internet,
  title={Internet of Digital Twin: Framework, Applications and Enabling Technologies},
  author={Liu, Ruhan and Luan, Tom H and Qu, Youyang and Xiang, Yong and Gao, Longxiang and Zhao, Dongmei},
  journal={IEEE Communications Surveys \& Tutorials},
  year={2025},
  publisher={IEEE}
}

@book{council_lamb_2022_what, title={Gemini Papers: What are connected digital twins}, url={https://www.repository.cam.ac.uk/handle/1810/335364}, DOI={10.17863/CAM.82194}, institution={Centre for Digital Built Britain}, author={Council, Gemini and Lamb, Kirsten}, year={2022} }

@book{council_lamb_2022_how, title={Gemini Papers: How to enable an ecosystem of connected digital twins}, url={https://www.repository.cam.ac.uk/handle/1810/335365}, DOI={10.17863/CAM.82193}, institution={Centre for Digital Built Britain}, author={Council, Gemini and Lamb, Kirsten}, year={2022} }

@book{kendall_2021, title={National Digital Twin: Integration Architecture Pattern and Principles}, url={https://www.repository.cam.ac.uk/handle/1810/321334}, DOI={10.17863/CAM.68207}, institution={CDBB}, author={Kendall, John}, year={2021} }

@incollection{larsen2024engineering,
  title={Engineering Digital Twins for Cyber-Physical Systems},
  author={Larsen, Peter Gorm and Fitzgerald, John and Gomes, Cl{\'a}udio},
  booktitle={The Engineering of Digital Twins},
  pages={3--17},
  year={2024},
  publisher={Springer}
}

@Inbook{Schmitt2023,
author="Schmitt, Larry
and Copps, David",
editor="Crespi, Noel
and Drobot, Adam T.
and Minerva, Roberto",
title="The Business of Digital Twins",
bookTitle="The Digital Twin",
year="2023",
publisher="Springer International Publishing",
address="Cham",
pages="21--63",
isbn="978-3-031-21343-4",
doi="10.1007/978-3-031-21343-4_2",
url="https://doi.org/10.1007/978-3-031-21343-4_2"
}

@inproceedings{david2024interoperability,
  title={Interoperability of digital twins: Challenges, success factors, and future research directions},
  author={David, Istvan and Shao, Guodong and Gomes, Claudio and Tilbury, Dawn and Zarkout, Bassam},
  booktitle={International Symposium on Leveraging Applications of Formal Methods},
  pages={27--46},
  year={2024},
  organization={Springer}
}

@article{acharya2024interoperability,
  title={Interoperability levels and challenges of digital twins in cyber--physical systems},
  author={Acharya, Sarthak and Khan, Arif Ali and P{\"a}iv{\"a}rinta, Tero},
  journal={Journal of Industrial Information Integration},
  volume={42},
  pages={100714},
  year={2024},
  publisher={Elsevier}
}

@inproceedings{taheri2024dytwin,
  title={DyTwin: Federated Adaptive Digital Twins for Data Centers--Visualization and Anomaly Detection},
  author={Taheri, Ebad and Bruel, Pedro and Prakash, Pavana and Rattihalli, Gourav and Hogade, Ninad and Dhakal, Aditya and Enriquez, Rolando P Hong and Wilde, Torsten and Popokh, Leo and Milojicic, Dejan and others},
  booktitle={SC24-W: Workshops of the International Conference for High Performance Computing, Networking, Storage and Analysis},
  pages={847--852},
  year={2024},
  organization={IEEE}
}

@inproceedings{gupta2023integration,
  title={Integration of digital twin and federated learning for securing vehicular internet of things},
  author={Gupta, Deepti and Moni, Shafika Showkat and Tosun, Ali Saman},
  booktitle={Proceedings of the 2023 International Conference on Research in Adaptive and Convergent Systems},
  pages={1--8},
  year={2023}
}

@article{gupta2025digital,
  title={Digital Twins for a Connected Vehicular Network: A Road Toward a Sustainable Future},
  author={Gupta, Akshita and Bohara, Vivek Ashok and Srivastava, Anand},
  journal={IEEE Systems, Man, and Cybernetics Magazine},
  volume={11},
  number={3},
  pages={4--13},
  year={2025},
  publisher={IEEE}
}

@article{wu2025real,
  title={Real-time intelligent healthcare enabled by federated digital twins with aoi optimization},
  author={Wu, Beining and Huang, Jun and Duan, Qiang},
  journal={IEEE Network},
  year={2025},
  publisher={IEEE}
}

@inproceedings{picone2021wip,
  title={Wip: Preliminary evaluation of digital twins on mec software architecture},
  author={Picone, Marco and Mariani, Stefano and Mamei, Marco and Zambonelli, Franco and Berlier, Mirko},
  booktitle={2021 IEEE 22nd International Symposium on a World of Wireless, Mobile and Multimedia Networks (WoWMoM)},
  pages={256--259},
  year={2021},
  organization={IEEE}
}

@article{li2025federated,
  title={Federated Digital Twin-Empowered Online Control and Optimization for Cyber-Physical Systems},
  author={Li, Yushuai and Li, Tianyi and Xu, Jiachen and Maharjan, Sabita and Pedersen, Torben Bach and Huang, Tingwen and Zhang, Yan},
  journal={IEEE Transactions on Industrial Cyber-Physical Systems},
  year={2025},
  publisher={IEEE}
}

@article{wang2024secure,
  title={Secure and flexible data sharing with dual privacy protection in vehicular digital twin networks},
  author={Wang, Chenhao and Ming, Yang and Liu, Hang and Feng, Jie and Zhang, Ning},
  journal={IEEE Transactions on Intelligent Transportation Systems},
  volume={25},
  number={9},
  pages={12407--12420},
  year={2024},
  publisher={IEEE}
}

@inproceedings{alhazmi2024mqtt,
  title={MQTT Based Data Distribution Framework for Digital Twin Networks},
  author={Alhazmi, Turki and Azzedin, Farag and Hammoudeh, Mohammad},
  booktitle={Proceedings of the 8th International Conference on Future Networks \& Distributed Systems},
  pages={1008--1013},
  year={2024}
}

@ARTICLE{10746849,
  author={Cakir, Lal Verda and Özdem, Mehmet and Ahmadi, Hamed and Duong, Trung Q. and Canberk, Berk},
  journal={IEEE Internet Computing}, 
  title={Internet of Twins Approach: Digital-Twin-as-a-Platform Architecture}, 
  year={2025},
  volume={29},
  number={1},
  pages={65-74},
  doi={10.1109/MIC.2024.3491915}}

@article{hadjidimitriou2025data,
  title={Data-Driven Adaptation of Smart Grids With Hierarchical Digital Twins},
  author={Hadjidimitriou, Natalia Selini and Lippi, Marco and Mamei, Marco and Nastro, Raffaele and Picone, Marco and D’Andreagiovanni, Fabio},
  journal={IEEE Pervasive Computing},
  year={2025},
  publisher={IEEE}
}

@article{liu2025survey,
  title={A survey of cognitive digital twin and the potential use of LLMs},
  author={Liu, Yangyang and Ji, Tang and Guo, Xiangyu and Xu, Xun and Polzer, Jan},
  journal={Manufacturing Letters},
  volume={44},
  pages={1242--1253},
  year={2025},
  publisher={Elsevier}
}

@incollection{larsen2024towards,
  title={Towards the composition of digital twins},
  author={Larsen, Peter Gorm and Talasila, Prasad and Fitzgerald, John},
  booktitle={The application of formal methods: essays dedicated to Jim Woodcock on the occasion of his retirement},
  pages={103--122},
  year={2024},
  publisher={Springer}
}

@inproceedings{melo2022alignment,
  title={Alignment of digital twin systems with the RAMI 4.0 model using multi-agent systems},
  author={Melo, Vict{\'o}ria and de la Prieta, Fernando and Leit{\~a}o, Paulo},
  booktitle={International Workshop on Service Orientation in Holonic and Multi-Agent Manufacturing},
  pages={23--35},
  year={2022},
  organization={Springer}
}

@inproceedings{vangala2025secure,
  title={Secure Data Relay in Federated Digital Twins of IoT-enabled Smart Interconnected Factories},
  author={Vangala, Anusha and Wyeth, Jack and Das, Ashok Kumar and Das, Sajal K},
  booktitle={2025 IEEE International Conference on Pervasive Computing and Communications Workshops and other Affiliated Events (PerCom Workshops)},
  pages={386--391},
  year={2025},
  organization={IEEE Computer Society}
}

@article{choi2025ai,
  title={AI and Digital Twin Federation based Flexible Safety Control for Human-Robot Collaborative Work Cell},
  author={Choi, Ji Dong and Choi, Seung-Hwan and Kim, Min Young and Lee, Inho and Lee, Suwoong and Kim, Byeong Hak},
  journal={IEEE Access},
  year={2025},
  publisher={IEEE}
}

@inproceedings{picone2024degree,
  title={The Degree of Entanglement: Cyber-Physical Awareness in Digital Twin Applications},
  author={Picone, Marco and Mariani, Stefano and Cavicchioli, Roberto and Burgio, Paolo and Cherif, Arslane Hamza},
  booktitle={2024 IEEE 21st Consumer Communications \& Networking Conference (CCNC)},
  pages={736--744},
  year={2024},
  organization={IEEE}
}

@article{gil2024redefining,
  title={Redefining urban digital twins for the federated data spaces ecosystem: A perspective},
  author={Gil, Jorge and Petrova-Antonova, Dessislava and Kemp, Graham JL},
  journal={Environment and Planning B: Urban Analytics and City Science},
  pages={23998083241302578},
  year={2024},
  publisher={SAGE Publications Sage UK: London, England}
}

@article{tan2025beyond,
  title={Beyond connected digital twins--can digital twins really deliver sustainable cities?},
  author={Tan, Yong Ren and Hofmeister, Markus and Phua, Shin Zert and Brownbridge, George and Rustagi, Kushagar and Akroyd, Jethro and Mosbach, Sebastian and Bhave, Amit and Kraft, Markus},
  journal={Sustainable Cities and Society},
  pages={106596},
  year={2025},
  publisher={Elsevier}
}

@inproceedings{martella2023identifying,
  title={Identifying key factors in designing data spaces for urban digital twin platforms: a data driven approach},
  author={Martella, Cristian and Martella, Angelo and Ramadan, Amro Issam Hamed Attia},
  booktitle={2023 IEEE International Conference on Big Data (BigData)},
  pages={3985--3994},
  year={2023},
  organization={IEEE}
}

@incollection{ahmadi2020digital,
  title={Digital twins for precision healthcare},
  author={Ahmadi-Assalemi, Gabriela and Al-Khateeb, Haider and Maple, Carsten and Epiphaniou, Gregory and Alhaboby, Zhraa A and Alkaabi, Sultan and Alhaboby, Doaa},
  booktitle={Cyber defence in the age of AI, Smart societies and augmented humanity},
  pages={133--158},
  year={2020},
  publisher={Springer}
}

@inproceedings{kim2023efficient,
  title={Efficient Federated Digital Twin Synchronization in Edge-Cloud Collaborative System},
  author={Kim, Ji-Wan and Je-Gal, Hong and Lee, Hyun-Suk},
  booktitle={2023 IEEE International Conference on Metaverse Computing, Networking and Applications (MetaCom)},
  pages={714--719},
  year={2023},
  organization={IEEE}
}

@inproceedings{picone2024digital,
  title={Digital twins \& fluid computing in the edge-to-cloud compute continuum},
  author={Picone, Marco and Bedogni, Luca and Pietri, Marcello and Mamei, Marco and Zambonelli, Franco},
  booktitle={2024 IEEE International Conference on Pervasive Computing and Communications Workshops and other Affiliated Events (PerCom Workshops)},
  pages={221--226},
  year={2024},
  organization={IEEE}
}

@standard{dt_iso_iot,
  title        = {{Internet of Things (IoT) and Digital Twin --- Vocabulary}},
  organization = {{ISO/IEC}},
  type         = {International Standard},
  number       = {20924:2024},
  address      = {Geneva, Switzerland},
  month        = feb,
  year         = {2024},
  url          = {https://www.iso.org/standard/88799.html}
}

@article{jia2025hierarchical,
  title={Hierarchical Digital Twin for Efficient 6G Network Orchestration via Adaptive Attribute Selection and Scalable Network Modeling},
  author={Jia, Pengyi and Wang, Xianbin and Shen, Xuemin},
  journal={IEEE Transactions on Communications},
  year={2025},
  publisher={IEEE}
}

@article{hamzaoui2022social,
  title={Social Cyber-Physical Systems and Digital Twins Networks: A perspective about the future digital twin ecosystems},
  author={Hamzaoui, Mohammed Adel and Julien, Nathalie},
  journal={IFAC-PapersOnLine},
  volume={55},
  number={8},
  pages={31--36},
  year={2022},
  publisher={Elsevier}
}

@inproceedings{olsson2023systems,
  title={Systems-of-systems and digital twins: A survey and analysis of the current knowledge},
  author={Olsson, Thomas and Axelsson, Jakob},
  booktitle={2023 18th Annual System of Systems Engineering Conference (SoSe)},
  pages={1--6},
  year={2023},
  organization={IEEE}
}

@article{burattini2025distributing,
  title={Distributing intelligent functionalities in the Internet of Things with agents and Digital Twins},
  author={Burattini, Samuele and Mariani, Stefano and Montagna, Sara and Picone, Marco and Ricci, Alessandro},
  journal={Internet of Things},
  volume={31},
  pages={101560},
  year={2025},
  publisher={Elsevier}
}

@article{tyagi2024distributed,
  title={Distributed Systems and Distributed Ledger Technology-An Introduction},
  author={Tyagi, Amit Kumar and Tiwari, Shrikant and Naithani, Kanchan},
  journal={Artificial Intelligence-Enabled Digital Twin for Smart Manufacturing},
  pages={103--123},
  year={2024},
  publisher={Wiley Online Library}
}

@article{kanawade2024blockchain,
  title={Blockchain-Based Secure Digital Twin Framework for Smart Healthy City},
  author={Kanawade, Sneha and Patil, Suvarna and Gavhane, Shivganga and Jagtap, Nalini S and Bhanushali, Amit},
  journal={Digital Twin and Blockchain for Smart Cities},
  pages={135--158},
  year={2024},
  publisher={Wiley Online Library}
}

@article{gil2024architecture,
  title={An architecture for coupled digital twins with semantic lifting},
  author={Gil, Santiago and Kamburjan, Eduard and Talasila, Prasad and Larsen, Peter Gorm},
  journal={Software and Systems Modeling},
  pages={1--26},
  year={2024},
  publisher={Springer}
}

@Inbook{Abbiati2024,
author="Abbiati, Giuseppe
and Gomes, Cl{\'a}udio
and Sandberg, Michael
and Kazemi, Zahra
and Hansen, Simon Thrane
and Larsen, Peter Gorm",
editor="Fitzgerald, John
and Gomes, Cl{\'a}udio
and Larsen, Peter Gorm",
title="Modelling for Digital Twins",
bookTitle="The Engineering of Digital Twins",
year="2024",
publisher="Springer International Publishing",
address="Cham",
pages="89--127",
isbn="978-3-031-66719-0",
doi="10.1007/978-3-031-66719-0_5",
url="https://doi.org/10.1007/978-3-031-66719-0_5"
}

@inproceedings{li2021supporting,
  title={Supporting digital twin integration using semantic modeling and high-level architecture},
  author={Li, Han and Lu, Jinzhi and Zheng, Xiaochen and Wang, Guoxin and Kiritsis, Dimitris},
  booktitle={IFIP International Conference on Advances in Production Management Systems},
  pages={228--236},
  year={2021},
  organization={Springer}
}

@inproceedings{frasheri2025towards,
  title={Towards multi-fidelity digital twins for dynamic adaption and efficient distributed simulation},
  author={Frasheri, Mirgita and Talasila, Prasad and Larsen, Peter Gorm and Esterle, Lukas},
  booktitle={2025 IEEE International Conference on Pervasive Computing and Communications Workshops and other Affiliated Events (PerCom Workshops)},
  pages={128--133},
  year={2025},
  organization={IEEE Computer Society}
}

@inproceedings{turco2024study,
  title={A study on co-simulation digital twin with MATLAB and AirSim for future advanced air mobility},
  author={Turco, Lorenzo and Zhao, Junjie and Xu, Yan and Tsourdos, Antonios},
  booktitle={2024 IEEE Aerospace Conference},
  pages={1--18},
  year={2024},
  organization={IEEE}
}

@misc{fmi_cosim,
  author       = {{Modelica Association Project FMI}},
  title        = {{Functional Mock-up Interface (FMI) Standard}},
  howpublished = {\url{https://fmi-standard.org/}},
  year         = {2024},
  note         = {Version 3.0.2. Accessed: May. 22, 2024}
}

@inproceedings{10.1145/3528229.3529384,
author = {Michael, Judith and Pfeiffer, J\'{e}r\^{o}me and Rumpe, Bernhard and Wortmann, Andreas},
title = {Integration challenges for digital twin systems-of-systems},
year = {2022},
isbn = {9781450393348},
publisher = {Association for Computing Machinery},
address = {New York, NY, USA},
url = {https://doi.org/10.1145/3528229.3529384},
doi = {10.1145/3528229.3529384},
booktitle = {Proceedings of the 10th IEEE/ACM International Workshop on Software Engineering for Systems-of-Systems and Software Ecosystems},
pages = {9–12},
numpages = {4},
location = {Pittsburgh, Pennsylvania},
series = {SESoS '22}
}

@article{quek2023conundrum,
  title={The conundrum in smart city governance: Interoperability and compatibility in an ever-growing ecosystem of digital twins},
  author={Quek, Hou Yee and Sielker, Franziska and Akroyd, Jethro and Bhave, Amit N and von Richthofen, Aurel and Herthogs, Pieter and van der Laag Yamu, Claudia and Wan, Li and Nochta, Timea and Burgess, Gemma and others},
  journal={Data \& Policy},
  volume={5},
  pages={e6},
  year={2023},
  publisher={Cambridge University Press}
}

@inproceedings{franke2025fiware,
  title={FIWARE as a Scalable Digital Twin Interface for DT Ecosystems: Benchmark and Limitations},
  author={Franke, Kai and Koch, Tobias},
  booktitle={2025 IEEE International Conference on Pervasive Computing and Communications Workshops and other Affiliated Events (PerCom Workshops)},
  pages={134--139},
  year={2025},
  organization={IEEE Computer Society}
}

@incollection{saracco2023future,
  title={Future evolution of Digital Twins},
  author={Saracco, Roberto and Lipka, Michael},
  booktitle={The Digital Twin},
  pages={1137--1166},
  year={2023},
  publisher={Springer}
}

@article{RAMU2022103663,
title = {Federated learning enabled digital twins for smart cities: Concepts, recent advances, and future directions},
journal = {Sustainable Cities and Society},
volume = {79},
pages = {103663},
year = {2022},
issn = {2210-6707},
doi = {https://doi.org/10.1016/j.scs.2021.103663},
url = {https://www.sciencedirect.com/science/article/pii/S2210670721009264},
author = {Swarna Priya Ramu and Parimala Boopalan and Quoc-Viet Pham and Praveen Kumar Reddy Maddikunta and Thien Huynh-The and Mamoun Alazab and Thanh Thi Nguyen and Thippa Reddy Gadekallu}
}

@article{pan2025survey,
  title={A Survey on Digital Twin Networks: Architecture, Technologies, Applications and Open Issues},
  author={Pan, Yidan and Lei, Lei and Shen, Gaoqing and Zhang, Xinting and Cao, Pan},
  journal={IEEE Internet of Things Journal},
  year={2025},
  publisher={IEEE}
}

@incollection{simon1990bounded,
  title={Bounded rationality},
  author={Simon, Herbert A},
  booktitle={Utility and probability},
  pages={15--18},
  year={1990},
  publisher={Springer}
}

@article{schilling2000toward,
  title={Toward a general modular systems theory and its application to interfirm product modularity},
  author={Schilling, Melissa A},
  journal={Academy of management review},
  volume={25},
  number={2},
  pages={312--334},
  year={2000},
  publisher={Academy of Management Briarcliff Manor, NY 10510}
}

@article{tiwana2010research,
 ISSN = {10477047, 15265536},
 URL = {http://www.jstor.org/stable/23015636},
 author = {Amrit Tiwana and Benn Konsynski and Ashley A. Bush},
 journal = {Information Systems Research},
 number = {4},
 pages = {675--687},
 publisher = {INFORMS},
 title = {Research Commentary: Platform Evolution: Coevolution of Platform Architecture, Governance, and Environmental Dynamics},
 urldate = {2025-11-02},
 volume = {21},
 year = {2010}
}

@article{COSTABILE2024100053,
title = {Digital platform ecosystem governance of private companies: Building blocks and a research agenda based on a multidisciplinary, systematic literature review},
journal = {Data and Information Management},
volume = {8},
number = {1},
pages = {100053},
year = {2024},
note = {Systematic Review and Meta-analysis in Information Management Research - Part I},
issn = {2543-9251},
doi = {https://doi.org/10.1016/j.dim.2023.100053},
url = {https://www.sciencedirect.com/science/article/pii/S254392512300027X},
author = {Carolina Costabile}
}

@article{GAWER20141239,
title = {Bridging differing perspectives on technological platforms: Toward an integrative framework},
journal = {Research Policy},
volume = {43},
number = {7},
pages = {1239-1249},
year = {2014},
issn = {0048-7333},
doi = {https://doi.org/10.1016/j.respol.2014.03.006},
url = {https://www.sciencedirect.com/science/article/pii/S0048733314000456},
author = {Annabelle Gawer}
}

@inproceedings{huadigital,
  title={A Digital Twin-based Multi-Agent Reinforcement Learning Framework for Vehicle-to-Grid Coordination},
  author={Hua, Zhengchang and Oikonomou, Panagiotis and Djemame, Karim and Tziritas, Nikos and Theodoropoulos, Georgios},
  booktitle={International Conference on Algorithms and Architectures for Parallel Processing},
  year={2025},
  organization={Springer}
}

@misc{dt_ibm_syst,
  author       = {{IBM}},
  title        = {What is a digital twin?},
  howpublished = {\url{https://www.ibm.com/think/topics/digital-twin}},
  year         = {2025},
  note         = {Updated Aug. 7, 2025. Accessed: May. 22, 2025}
}

@InProceedings{10.1007/978-3-031-97632-2_5,
author="Vergara-Marcillo, Christian
and Bahsoon, Rami
and Tziritas, Nikos
and Theodoropoulos, Georgios",
editor="Lees, Michael H.
and Cai, Wentong
and Cheong, Siew Ann
and Su, Yi
and Abramson, David
and Dongarra, Jack J.
and Sloot, Peter M. A.",
title="A Connectionist Approach to Federated Digital Twins",
booktitle="Computational Science -- ICCS 2025",
year="2025",
publisher="Springer Nature Switzerland",
address="Cham",
pages="60--74",
isbn="978-3-031-97632-2"
}

\end{document}